\documentclass[letterpaper,11pt]{amsart}
\pdfoutput=1
\usepackage{enumitem}
\usepackage{xcolor}
\definecolor{darkblue}{rgb}{0.,0.,0.4}
\definecolor{darkred}{rgb}{0.5,0.,0.}
\definecolor{darkorange}{rgb}{1.0, 0.55, 0.0}
\usepackage[pdftex,colorlinks=true,linkcolor=blue,citecolor=darkred,urlcolor=darkblue]{hyperref}

\usepackage{amsmath,amsthm,amsfonts,amssymb,braket}

\usepackage{tikz}
\usetikzlibrary{arrows.meta, decorations.markings, patterns}
\usetikzlibrary{decorations.pathreplacing, bending}
\usetikzlibrary{calc,decorations.pathreplacing}
\usepackage{tikz-cd}

\usepackage{fullpage}
\usepackage{mathtools}
\usepackage[numbers]{natbib}
\usepackage[normalem]{ulem}
\usepackage{comment}

\numberwithin{equation}{section}

\newtheorem{lemma}[equation]{Lemma}
\newtheorem{theorem}[equation]{Theorem}

\newtheorem{corollary}[equation]{Corollary}

\newtheorem{proposition-definition}[equation]{Proposition-Definition}
\theoremstyle{definition}
\newtheorem{definition}[equation]{Definition}
\newtheorem{notation}[equation]{Notation}
\newtheorem{remark}[equation]{Remark}

\newcommand{\CC}{{\mathbb{C}}}
\newcommand{\RR}{{\mathbb{R}}}
\newcommand{\QQ}{{\mathbb{Q}}}
\newcommand{\ZZ}{{\mathbb{Z}}}

\newcommand{\FF}{{\mathbb{F}}}

\newcommand{\calA}{{\mathcal{A}}}
\newcommand{\calB}{{\mathcal{B}}}
\newcommand{\calC}{{\mathcal{C}}}
\newcommand{\calD}{{\mathcal{D}}}
\newcommand{\calE}{{\mathcal{E}}}
\newcommand{\calF}{{\mathcal{F}}}

\newcommand{\calI}{{\mathcal{I}}}

\newcommand{\calP}{{\mathcal{P}}}

\newcommand{\calR}{{\mathcal{R}}}
\newcommand{\calX}{{\mathcal{X}}}

\newcommand{\calZ}{{\mathcal{Z}}}

\newcommand{\one}{{\mathbf{1}}}

\newcommand{\dd}{{\mathsf{d}}} 

\newcommand{\ii}{{\mathrm{i}}}
\newcommand{\id}{{\mathbf{id}}}

\newcommand{\FermionPlus}[2]{{\mathcal F^+}(#1,#2)}

\newcommand{\FermionMinus}[1]{{\mathcal F^-}(#1)}

\newcommand{\FermiCommutant}[2]{\mathrm{Comm^f}\left({#1}, {#2}\right)}

\DeclareMathOperator*{\im}{{im}}

\DeclareMathOperator*{\diam}{{diam}}
\DeclareMathOperator*{\Supp}{{Supp}}

\DeclareMathOperator*{\Mat}{{\mathsf{Mat}}}
\DeclareMathOperator*{\fMat}{{\mathsf{fMat}}}

\DeclareMathOperator{\End}{{End}}

\DeclareMathOperator{\rad}{{rad}}

\DeclareMathOperator{\Comm}{{Comm}} 

\DeclarePairedDelimiter{\abs}{|}{|}

\usetikzlibrary{calligraphy, positioning} 

\newcommand{\thealpha}{\alpha_{3F}}

\begin{document}

\title{Nontriviality proof of the three-fermion QCA in 3d}

\author{Jeffrey Kwan$^*$}
\author{David M. Long$^*$}
\author{Jeongwan Haah$^{*\dagger}$}
\address{$^*$ Leinweber Institute of Theoretical Physics, Stanford University, Stanford, California, USA}
\address{$^\dagger$ Google Quantum AI, California, USA}

\begin{abstract}
    We prove that
    the QCA on a three-dimensional lattice of qubits
    which disentangles the three-fermion Walker--Wang model
    is \emph{not} a composition of a finite depth unitary circuit and a shift.
    We prove this by showing that the associated boundary algebra on a two-dimensional lattice is
    not bounded-spread isomorphic to a tensor product algebra.
    To this end, we analyze a topologically ordered Hamiltonian
    in the boundary algebra and its emergent anyon theory of three fermions.
    If the algebra were bounded-spread isomorphic to a tensor product algebra,
    then a fermionization gives a state without intrinsic topological order,
    which we show can be disentangled by some fermionic QCA.
    Using the triviality of every fermionic QCA in two dimensions,
    we bosonize the trivialized fermionic state
    and find an emergent boson,
    which did not exist before the disentangling QCA,
    leading to a contradiction.
\end{abstract}

\maketitle
\tableofcontents
\pagebreak
\section{Introduction}

A \emph{quantum cellular automaton} (QCA) is a special automorphism of a local operator algebra on the lattice $\ZZ^\dd$:
A QCA must map a local operator to a nearby local operator, a property called bounded spread.
While there is an axiomatic characterization of local operator algebras~\cite{HaagKastler1964},
a basic construction is to take the infinite tensor product
(the inductive limit of finite tensor products)
of matrix algebras, denoted by~$\Mat(\ZZ^\dd)$ below.
Being automorphisms, QCAs form a group,
of which a subgroup consists of all finite depth unitary circuits.
One of the central questions in the study of QCAs
is to determine the group of all QCA modulo the subgroup of all finite depth unitary circuits.
Algebraically, the circuit group is equal to the commutator subgroup
in the stable setting~\cite{JiYang2026}.%
\footnote{
It is well known that every commutator of QCAs
is a finite depth unitary circuit when stabilized~\cite{FreedmanHastings2019QCA},
and every local unitary is a product of commutators since the projective unitary group is perfect.
Under some homogeneity condition, even the stabilization is unnecessary~\cite{FHH2019}.}
So, studying the group of all QCAs modulo the circuit subgroup amounts to studying its abelianization,
which carries K-theoretic questions.

Physically, the classification problem of QCAs
is closely related to the classification problem
of topological phases of invertible states.
A QCA acting on a product state gives an invertible state
because a QCA tensored with its inverse is a finite depth unitary circuit~\cite{Arrighi2007}.
Hence, we have a map from the group of all QCA into the group of all invertible states
in the same spatial dimension.
Indeed, unitary circuits (or exponentials of local Hamiltonians)
give an equivalence relation in the target,
which gives another motivation for the equivalence relation of QCA
given by finite-depth unitary circuits---it implies a well-defined map
from equivalence classes of QCA to equivalence classes of invertible states.
On the image of this map, we can regard QCAs as (dis)entanglers of the invertible states;
the very QCA that we investigate in this paper
is found as a disentangler of the three-fermion Walker--Wang state in $3+1\dd$~\cite{nta3}.

However, there are many open questions on when and how an invertible state admits a QCA disentangler:
a recent result~\cite{JonesThorngrenSopenko} shows that if the local degrees of freedom
are each an infinite dimensional Hilbert space,
then every invertible state is disentangled by a QCA
and actually the classification problems coincide;
but using finite dimensional local degrees of freedom,
we have concrete examples~\cite{clifqca1,Shirley2022,Chen2021,SPTQCA}
with no general theorem on the scope of invertible states that are disentanglable by QCAs.
This correspondence of QCA and invertible states is
a great motivation for our study,
and our main result (along with~\cite{Yang2026})
indicates that the QCA classification problem
is different from the invertible state classification problem
if the local degrees of freedom are finite dimensional.
We remark that the relationship between approximate QCAs,
which map local operators to quasilocal operators with tails,
and invertible states is also not well understood.
Is their classification the same as strict QCA,
or might they be closer to invertible states?
Outside of one dimension, where approximate QCA have the same classification as strict QCA~\cite{Ranard2022},
this question is open.

In $1+1\dd$ (i.e., the lattice~$\ZZ$),
it is now classic~\cite{GNVW} that the abelianized group of all QCA
is isomorphic to the multiplicative group of all positive rational numbers,~$\QQ_{>0}^\times$,
detecting integer-valued ``flow'' for each prime local dimension.
In $2+1\dd$ (the lattice~$\ZZ^2$),
we know that the abelianized group modulo shifts is trivial
with bosonic degrees of freedom~\cite{FreedmanHastings2019QCA}
or with fermionic degrees of freedom after Majorana stabilization~\cite{paper1}. 
In higher dimensions ($\ZZ^\dd$ with $\dd \ge 3$),
the abelianized group is unknown even after modding out shifts,
but we do know now that it is nontrivial with~$\dd=3$
because of~\ref{thm:A_is_nontrivial} below and~\cite{Yang2026}.
This is in contrast with the proposed classification of~$3+1\dd$
invertible states~\cite{Kapustin,Freed},
which predicts that any bosonic state without any symmetry,
such as the three-fermion Walker--Wang state,
must be trivial.
It is not a mathematical contradiction
since there is no apparent reason that a unitary
must be determined by its action on one vector up to finite depth unitary circuits.
However, this raises a question about disentanglers of
the states created by those nontrivial QCA in $3+1\dd$,
where the only explicitly known disentanglers
are those nontrivial QCA.

In higher dimensions, the classification problem is complicated by
possible presence of lower dimensional QCAs
that act on slices of~$\ZZ^\dd$;
see~\cite{Freedman_2016,Fidkowski_2020} for a related phenomenon.
With sufficient stabilization~\cite[\S6]{paper1} (see also~\cite{Tu2026anomalies}),
the circuit group absorbs all the lower dimensional QCAs,
and the top dimensional structure is of the most interest.
An effective way to mod out (some of) the embedded lower-dimensional QCA
is to consider boundary algebras~\cite{FreedmanHastings2019QCA},
which are characterized as invertible subalgebras~\cite{Haah2023invertible}.
The definition for a subalgebra~$\calA$ of~$\Mat(\ZZ^{\dd -1})$ to be invertible
is that every element~$x \in \Mat(\ZZ^{\dd -1})$ must admit
a local decomposition~$x = \sum_i a_i b_i$
for some $a_i \in \calA$ and $b_i \in \calB \subseteq \Mat(\ZZ^{\dd-1})$ 
where $\calB$ is the commutant of~$\calA$.

Relevant homomorphisms between invertible subalgebras must be \emph{bounded spread}.
The spread of an algebra homomorphism~$\phi$ is the extent~$\ell$ to which 
the support of the image $\phi(x)$ of a local operator~$x$
is larger than the support of~$x$: $\Supp(\phi(x)) \subseteq \Supp(x)^{+\ell}$.
If there is a uniform bound on the spread for all local operators on the system,
then the homomorphism is said to be bounded spread.
The abelianized group of all QCA on~$\ZZ^\dd$
surjects onto the Grothendieck group of invertible subalgebras on~$\ZZ^{\dd-1}$
(called the Brauer group\footnote{The definition closely resembles that of the classical Brauer groups of fields.})
where the trivial elements are those bounded-spread-isomorphic
to a tensor-product algebra.

In this paper, we prove that one concrete representative
is nonzero in the two-dimensional Brauer group,
using a recent result~\cite{paper1}.
This completes the proof for the nontriviality of a specific QCA,
as outlined in~\cite{nta3} and
complements a recent result by Yang~\cite{Yang2026},
which identifies an infinite family of nonzero elements in the two-dimensional Brauer group,
but does not show the nontriviality of the invertible subalgebra of this paper.
We state the result, remark on the complexity lower bound for isomorphisms,
and then reflect on our contribution.

\subsection{Result}

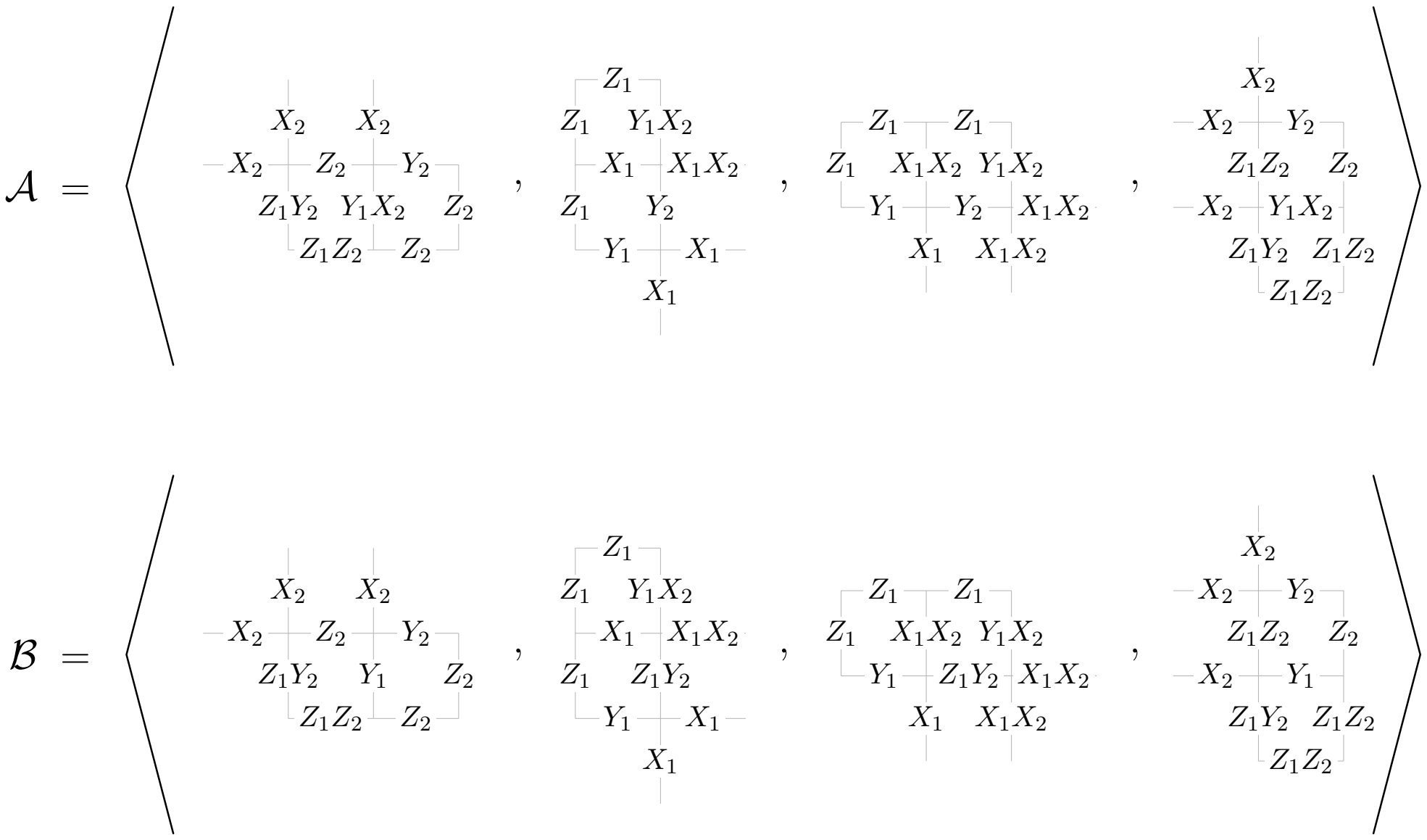
\begin{figure}[b]
    \centering
    \begingroup
        \resizebox{.8\textwidth}{!}{
\newcommand{\ve}[3]{\draw[edge] (#1,{#2-0.5}) -- (#1,{#2+0.5});
                    \node[op] at (#1,#2) {#3};}
\newcommand{\he}[3]{\draw[edge] ({#1-0.5},#2) -- ({#1+0.5},#2);
                    \node[op] at (#1,#2) {#3};}

\def\opscale{1.6}
\begin{tikzpicture}[scale=1.8,
    op/.style={fill=white, inner sep=1.5pt, scale=\opscale},
    edge/.style={thin, gray!60},
    bracket/.style={line width=1.1pt, line cap=round, line join=round},
    bigcomma/.style={font=\Huge, inner sep=0pt}]

    \def\ytop{3.60}
    \def\ybot{-0.60}
    \def\ymid{1.5}


    \begin{scope}[shift={(0.5,-0.25)}]
        \ve{1}{2.5}{$X_2$}
        \ve{2}{2.5}{$X_2$}
        \he{0.5}{2}{$X_2$}
        \he{1.5}{2}{$Z_2$}
        \he{2.5}{2}{$Y_2$}
        \ve{1}{1.5}{$Z_1Y_2$}
        \ve{2}{1.5}{$Y_1X_2$}
        \ve{3}{1.5}{$Z_2$}
        \he{1.5}{1}{$Z_1Z_2$}
        \he{2.5}{1}{$Z_2$}
    \end{scope}

    \begin{scope}[shift={(3.87,-0.25)}]
        \he{1.5}{3}{$Z_1$}
        \ve{1}{2.5}{$Z_1$}
        \ve{2}{2.5}{$Y_1X_2$}
        \he{1.5}{2}{$X_1$}
        \he{2.5}{2}{$X_1X_2$}
        \ve{1}{1.5}{$Z_1$}
        \ve{2}{1.5}{$Y_2$}
        \he{1.5}{1}{$Y_1$}
        \he{2.5}{1}{$X_1$}
        \ve{2}{0.5}{$X_1$}
    \end{scope}

    \begin{scope}[shift={(7.99,0.25)}]
        \he{0.5}{2}{$Z_1$}
        \he{1.5}{2}{$Z_1$}
        \ve{0}{1.5}{$Z_1$}
        \ve{1}{1.5}{$X_1X_2$}
        \ve{2}{1.5}{$Y_1X_2$}
        \he{0.5}{1}{$Y_1$}
        \he{1.5}{1}{$Y_2$}
        \he{2.5}{1}{$X_1X_2$}
        \ve{1}{0.5}{$X_1$}
        \ve{2}{0.5}{$X_1X_2$}
    \end{scope}

    \begin{scope}[shift={(11.89,0.25)}]
        \ve{1}{2.5}{$X_2$}
        \he{0.5}{2}{$X_2$}
        \he{1.5}{2}{$Y_2$}
        \ve{1}{1.5}{$Z_1Z_2$}
        \ve{2}{1.5}{$Z_2$}
        \he{0.5}{1}{$X_2$}
        \he{1.5}{1}{$Y_1X_2$}
        \ve{1}{0.5}{$Z_1Y_2$}
        \ve{2}{0.5}{$Z_1Z_2$}
        \he{1.5}{0}{$Z_1Z_2$}
    \end{scope}

    \node[font=\Huge, anchor=east] at (-0.75,\ymid) {$\mathcal{A}\;=$};
    \draw[bracket] (0.15,\ytop) -- (-0.40,\ymid) -- (0.15,\ybot);
    \node[bigcomma] at (4.20,\ymid) {$,$};
    \node[bigcomma] at (7.32,\ymid) {$,$};
    \node[bigcomma] at (11.44,\ymid) {$,$};
    \draw[bracket] (14.24,\ytop) -- (14.79,\ymid) -- (14.24,\ybot);

    \begin{scope}[shift={(0,-5.5)}]

        \begin{scope}[shift={(0.5,-0.25)}]
            \ve{1}{2.5}{$X_2$}
            \ve{2}{2.5}{$X_2$}
            \he{0.5}{2}{$X_2$}
            \he{1.5}{2}{$Z_2$}
            \he{2.5}{2}{$Y_2$}
            \ve{1}{1.5}{$Z_1Y_2$}
            \ve{2}{1.5}{$Y_1$}
            \ve{3}{1.5}{$Z_2$}
            \he{1.5}{1}{$Z_1Z_2$}
            \he{2.5}{1}{$Z_2$}
        \end{scope}

        \begin{scope}[shift={(3.87,-0.25)}]
            \he{1.5}{3}{$Z_1$}
            \ve{1}{2.5}{$Z_1$}
            \ve{2}{2.5}{$Y_1X_2$}
            \he{1.5}{2}{$X_1$}
            \he{2.5}{2}{$X_1X_2$}
            \ve{1}{1.5}{$Z_1$}
            \ve{2}{1.5}{$Z_1Y_2$}
            \he{1.5}{1}{$Y_1$}
            \he{2.5}{1}{$X_1$}
            \ve{2}{0.5}{$X_1$}
        \end{scope}

        \begin{scope}[shift={(7.99,0.25)}]
            \he{0.5}{2}{$Z_1$}
            \he{1.5}{2}{$Z_1$}
            \ve{0}{1.5}{$Z_1$}
            \ve{1}{1.5}{$X_1X_2$}
            \ve{2}{1.5}{$Y_1X_2$}
            \he{0.5}{1}{$Y_1$}
            \he{1.5}{1}{$Z_1Y_2$}
            \he{2.5}{1}{$X_1X_2$}
            \ve{1}{0.5}{$X_1$}
            \ve{2}{0.5}{$X_1X_2$}
        \end{scope}

        \begin{scope}[shift={(11.89,0.25)}]
            \ve{1}{2.5}{$X_2$}
            \he{0.5}{2}{$X_2$}
            \he{1.5}{2}{$Y_2$}
            \ve{1}{1.5}{$Z_1Z_2$}
            \ve{2}{1.5}{$Z_2$}
            \he{0.5}{1}{$X_2$}
            \he{1.5}{1}{$Y_1$}
            \ve{1}{0.5}{$Z_1Y_2$}
            \ve{2}{0.5}{$Z_1Z_2$}
            \he{1.5}{0}{$Z_1Z_2$}
        \end{scope}

        \node[font=\Huge, anchor=east] at (-0.75,\ymid) {$\mathcal{B}\;=$};
        \draw[bracket] (0.15,\ytop) -- (-0.40,\ymid) -- (0.15,\ybot);
        \node[bigcomma] at (4.20,\ymid) {$,$};
        \node[bigcomma] at (7.32,\ymid) {$,$};
        \node[bigcomma] at (11.44,\ymid) {$,$};
        \draw[bracket] (14.24,\ytop) -- (14.79,\ymid) -- (14.24,\ybot);

    \end{scope}

\end{tikzpicture}}
    \endgroup
    \caption{Generators of the invertible subalgebra $\calA$ and its commutant $\calB$.
    Every edge carries a $4 \times 4$-matrix algebra, generated by two sets of Pauli matrices.
    The subalgebra~$\calA$ is the algebra of all short hopping operators of the three-fermion theory.}
    \label{fig:algebra_generators}
\end{figure}

Consider $\Mat(\ZZ^2,2^4)$,
the local operator algebra on a square lattice
with two qubits (two copies of $\CC^2$) on every edge,
designated by subscripts~``$1$'' and~``$2$.''
The second argument~$p = 2^4 < \infty$ in~$\Mat(\ZZ^2,p)$ denotes
the size of the tensor factor at each lattice point of~$\ZZ^2$.
Let $\calA$ be the translation-invariant subalgebra
generated by all translates of the four operators in
the top row of \autoref{fig:algebra_generators}.
We will comment in~\S\ref{sec:outline} below on how these generators are obtained.
The main result of this paper is the following.
\begin{theorem}
    \label{thm:A_is_nontrivial}
    $\calA$ is invertible and Brauer-nontrivial:
    there is no stabilization $\Mat(\ZZ^2, q)$
    such that $\calA\otimes \Mat(\ZZ^2,q)$ is
    bounded-spread isomorphic to a tensor product algebra
    $\Mat(\ZZ^2, q')$ where $q,q' < \infty$,
    but $\calA \otimes \calB$
    is bounded-spread isomorphic to~$\Mat(\ZZ^2,2^4)$,
    where $\calB$ is the commutant of~$\calA$ within~$\Mat(\ZZ^2,2^4)$.
\end{theorem}

Our result is stated in the setting of infinite dimensional algebras (thermodynamic limit).
However, there is a straightforward implication for an infinite sequence of finite systems.
The algebra~$\calA$ admits a translation-invariant generating set,
and hence can be defined on the $2$-torus $(\ZZ/L)^2$ for all~$L$
sufficiently large that the generators can be unambiguously written.
If $\calA$ on a torus of linear dimension~$L$ was isomorphic to a tensor product algebra
on the same torus with spread~$\ell$ much smaller than~$L$, say $\ell < L/10$,
then we could lift this algebra and the bounded-spread 
isomorphism to the infinite lattice on~$\ZZ^2$,
which would contradict the theorem.
Hence, the spread for \emph{any} isomorphism between~$\calA$ and a tensor product algebra
must be larger than~$L/10$.
This is to say that there exists a single-site operator
whose image under the isomorphism must be spread over a disk of radius greater than~$L/10$.
In particular, any such isomorphism cannot be a geometrically local unitary circuit
of depth smaller than~$L/10$.
On the other hand, an invertible subalgebra is always simple~\cite{Haah2023invertible},
and if it is finite dimensional, it is a tensor factor.
Since $\Mat((\ZZ/L)^2,2^4)$ is a tensor product of $2 \times 2$-matrix algebras,
$\calA$ on a finite torus \emph{is} isomorphic to some tensor product of $2 \times 2$-matrix algebras.
Since every isomorphism of a matrix algebra is the conjugation by some unitary in that matrix algebra,
and every unitary is a composition of two-site unitaries,
we must conclude that none of these isomorphisms can be written 
as a geometrically local unitary circuit of small depth.
The complexity of any isomorphism between~$\calA$ on~$(\ZZ/L)^2$
and some tensor product algebra must be high when measured in depth.

By the QCA-algebra correspondence
(for locally finite, uniformly hyperfinite algebras~\cite{Haah2023invertible},
which is generalized to include locally infinite dimensional algebras~\cite{JonesThorngrenSopenko}
and locally finite dimensional graded algebras~\cite{paper1}),
our result is equivalent to
the nontriviality of an explicit QCA on~$\ZZ^3$ against circuits and shifts.
Complexity theoretically,
this means that we have an explicit finite dimensional unitary~$\thealpha$
acting on a qubit system on~$(\ZZ/L)^3$
whose circuit complexity measured in depth is provably high
(at least linear in~$L$ using geometrically local gates).
This complexity interpretation is interesting on its own
in view of typical complexity lower bounds on explicit instances:
it is customary to rely on certain long-range correlations that the unitary generates~\cite{Bravyi_2006,Eisert_2006,rosenbaum2013optimalquantumcircuitsnearestneighbor,Haah_2016,Anshu_2023},
but our~$\alpha$ does not generate any long-range correlations
because it is bounded spread.
Our proof can be thought of as a way of
uncovering long-range correlations
that are hidden in the QCA.

\subsection{Fermionize, trivialize, bosonize}
\label{sec:outline}

Our work in this paper follows and completes the nontriviality proof
outlined in~\cite{nta3} on a specific QCA $\thealpha$ on~$\ZZ^3$ 
which disentangles every energy eigenstate of the Walker--Wang Hamiltonian
with the three-fermion modular tensor category as an input~\cite{BCFV,nta3}.
We outline the proof here,
which is motivated by physics ideas.

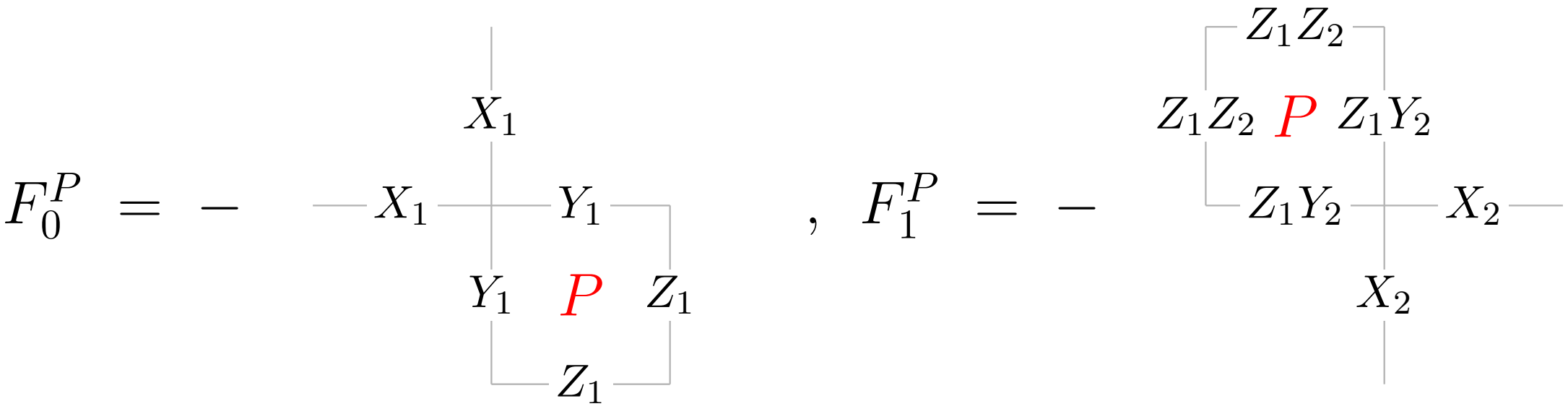
\begin{figure}
    \centering
    \begingroup
        \resizebox{0.9\linewidth}{!}{
\newcommand{\ve}[3]{\draw[edge] (#1,{#2-0.5}) -- (#1,{#2+0.5});
                    \node[op] at (#1,#2) {#3};}
\newcommand{\he}[3]{\draw[edge] ({#1-0.5},#2) -- ({#1+0.5},#2);
                    \node[op] at (#1,#2) {#3};}

\begin{tikzpicture}[scale=1.5,
    op/.style={fill=white, inner sep=1.5pt},
    edge/.style={thin, gray!60},
    plabel/.style={text=red, font=\Large}]

    \node[font=\Large, anchor=east] (F0) at (1.2,0.5) {$F_0^P\;=\;-$};
    \begin{scope}[shift={(2.5,-0.5)}]
        \he{0.5}{1}{$Y_1$}      
        \ve{0}{0.5}{$Y_1$}      
        \ve{1}{0.5}{$Z_1$}      
        \he{0.5}{0}{$Z_1$}      
        \ve{0}{1.5}{$X_1$}      
        \he{-0.5}{1}{$X_1$}     
        \node[plabel] at (0.5,0.5) {$P$};
    \end{scope}

    \node[font=\Large, anchor=base] at (4.3,0 |- F0.base) {$,$};

    \node[font=\Large, anchor=east] at (6.0,0.5) {$F_1^P\;=\;-$};
    \begin{scope}[shift={(6.5,0.5)}]
        \he{0.5}{1}{$Z_1Z_2$}   
        \ve{0}{0.5}{$Z_1Z_2$}   
        \ve{1}{0.5}{$Z_1Y_2$}   
        \he{0.5}{0}{$Z_1Y_2$}   
        \he{1.5}{0}{$X_2$}      
        \ve{1}{-0.5}{$X_2$}     
        \node[plabel] at (0.5,0.5) {$P$};
    \end{scope}

\end{tikzpicture}}
    \endgroup
    \caption{Hermitian operators in~$\calA$ of~\autoref{fig:algebra_generators}.
        These operators at different locations always commute.
        These are the terms of~$H_0$ in~\S\ref{sec:three-fermion}.
        If we regard these as products of conventional toric code terms,
        then the minus signs are natural as $X^{\otimes 2} Z^{\otimes 2} = - Y^{\otimes 2}$;
        the conventional toric code terms individually are \emph{not} elements of~$\calA$.
        The minus signs enter in the calculation for~\ref{lem:kernel_varphi}.
    }
    \label{fig:hamiltonian_terms}
\end{figure}

The boundary algebra~$\calA$ of~$\thealpha$ is on a two-dimensional lattice,
and is best understood as being generated by short hopping operators 
of a three-fermion theory.
This is completely analogous to an interpretation of
the usual lattice operator algebra~$\Mat(\ZZ^2)$ on a tensor product of qubits
as the algebra of all hopping operators of the topological excitations of
the toric code---that is, single qubit \(X\) and \(Z\) operators.
The system of two copies of the toric code as an anyon theory
is the same as two copies of the three-fermion theory,
and the specific generators in~\autoref{fig:algebra_generators}
are obtained from this perspective.
A closed loop of hopping operators for an anyon 
will be able to detect the presence of
anyons that braid nontrivially with it,
and we display two such examples of closed loop operators in~\autoref{fig:hamiltonian_terms}.
In fact, if we define a Hamiltonian in~$\calA$ using these closed loop operators,
we obtain a gapped system with local excitations described by the three-fermion anyon theory.

This three-fermion anyon theory has a fermionic $1$-form symmetry generated by~$F^P_0$,
and we may consider fermionization~\cite{Bhardwaj_2017},
which identifies an emergent fermion \(f\) with a physical fermion \(\gamma\) that is added to the system.
Note that if we multiply fermion bilinears ($\gamma$-hopping) along a circle,
we must obtain a scalar,
but on the bosonic side we end up with a short fermionic loop operator.
This means that the fermionization
must send the short fermionic loop operator to a scalar,
implying that the bosonic system must have had a fermionic $1$-form symmetry.
This fermionization is implemented in~\S\ref{sec:mapping}.
Concretely, $F^P_0$ is a closed loop operator consisting of hopping operators
for the fermion in the one-copy toric code.
We think of~$f$ as the fermion in the one-copy toric code.
Then, an excitation of~$f$ must be detected by the local fermion parity operator,
the product of $\gamma$'s over a region that we detect~$f$ in.
Since the presence of~$f$ in the toric code is detected by either boson,
this means that the fermion parity operator over a disk
should be identified with a bosonic loop operator on the perimeter of the disk.
The operators corresponding to the other copy of the toric code
remain intact under the fermionization.

After fermionization,
some part of the topological order is destroyed.
The emergent fermion~$f$ that is identified with~$\gamma$ is now a locally created excitation,
and any other anyon that braided nontrivially with it gets confined.
If $\calB$ hosts some topological order on its own,
then this reduction of anyon content does not seem problematic.
If, however, $\calB$ admits a trivial gapped Hamiltonian with no topological order,
then the situation develops tension.
If the fermionized system does not have any topological excitation,
then it is conceivable that this no-topological order state 
can be mapped via a gapped path to the trivial product state~$\psi_0$ (up to an invertible state),
that is the ground state of a trivial Hamiltonian $-\sum_s \ii \gamma_s \gamma'_s$.
Indeed, we show in~\S\ref{sec:fQCAconstruction} 
that under the hypothesis of a strong form of a trivial Hamiltonian in~$\calB$,
namely of the form~$-\sum_j \sigma^z_j$ (or its image under a bounded-spread algebra isomorphism),
there exists a QCA~$\alpha$ that maps
the fermionized system's ground state~$\psi_f$ to the trivial state~$\psi_0$.
Being bounded-spread,
this QCA~$\alpha$ must preserve all topological properties of the underlying state.

We have argued above that 
the fermion parity operator on a disk that detects a $\gamma$ excitation on that disk
must come from a bosonic loop operator on the boundary of the disk.
This implies that
the pull-back of~$\psi_0$ to the bosonic system,
which is enabled by the result of~\cite{paper1},
must have bosonic loop stabilizers
since the local fermion parity operator~$\ii \gamma\gamma'$ is a stabilizer of~$\psi_0$.
This is a contradiction:
The original bosonic state constrained by~$F^P_0$ and $F^P_1$
does not have any bosonic loop stabilizer;
if it had such a stabilizer, there would be a topologically nontrivial boson.
The bounded spread isomorphism cannot introduce a bosonic loop stabilizer.

This is the line of argument that we make fully rigorous below.
It is technically very convenient that 
all Hamiltonian terms we consider enjoy commutativity
and the assumption that we ultimately want to rule out 
(the Brauer triviality of~$\calA$)
gives the strong form of a trivial Hamiltonian.
The result~\cite{paper1} that all two-dimensional fermionic QCAs are trivial
is used for the final part of the argument to construct a pull-back of~$\alpha$.
Namely, having a unitary circuit for the fermionic QCA 
that trivializes the no-topological order Hamiltonian,
we can pull back individual gates in the circuit, 
and replicate the action of~$\alpha$ on the bosonic system.
This allows us to compare fermionic and bosonic loop operators
via the T-junction process from~\S\ref{sec:LTQO}.

We do not know whether the triviality result~\cite{paper1} for $2\dd$ fermionic QCAs is necessary.
It is difficult, if possible at all,
to say whether an argument is independent of a true theorem,
but we find it instructive to examine the role of fermionization
for the proof of~\ref{thm:A_is_nontrivial} more closely.
The key element of the argument above is the correspondence between
the fermion parity operator over a disk on the fermionic side
and the bosonic loop operator on the perimeter of the disk on the bosonic side.
We can consider another fermionization in which this correspondence does not hold
and we find no apparent contradiction.
By comparing two fermionizations side by side,
we can better appreciate where the contradiction starts to emerge.

The other kind of fermionization keeps the $\calA$-$\calB$ decomposition throughout as follows.
Recall that $\calA$ is the algebra of hopping operators of a three-fermion theory 
$\langle \eta_1,\eta_2,\eta_3 \rangle$ where $\eta_i$ denote emergent topological excitations,
and $\calB$ is that of another independent
three-fermion theory.
Regard~$F_0^P$ as a short fermionic loop operator
consisting of hopping operators for, say,~$\eta_3$. 
Then, we map the hopping operators for~$\eta_3$ to fermion bilinears.
The fermion parity operator over a disk
must now be identified with a product of~$F_1^P$
since a flip of~$F_1^P$ term detects an excitation~$\eta_3$.
Under this fermionization mapping, the operators in~$\calB$ remain intact.
If $\calB$ admits a trivial Hamiltonian in the strong form,
then the fermionized system has no topological order,
and we should be able to find a disentangler.
Fermionic loop stabilizers on the bosonic side
remain fermionic after the disentangling transformation,
and nothing seems unusual.

In contrast, in the original fermionization,
the product of the Hamiltonian terms~$F_1^P$ over a disk
is mapped to the fermion parity operator over the disk
\emph{times}
a fermionic loop operator~$L_{f'}$, as shown in the left pane of~\autoref{fig:gamma_flipper},
consisting of hopping operators of
the unique fermion on the second copy of the toric code;
the first copy is destroyed under the fermionization map.
So, the images of~$F_1^P$ under the two fermionization maps
differ by a fermionic loop~$L_{f'}$.
The disentangler transforms the fermionization image of~$F_1^P$
to an on-site fermion parity operator.
Effectively, in the original fermionization
the disentangler makes the fermionic loop~$L_{f'}$ disappear from the image of~$F_1^P$,
whereas in the second fermionization 
no fermionic loop was attached to the fermion parity operator.

In summary, there is a fermionization
that reveals a ground-state stabilizer
decorated with a fermionic loop over bosonic degrees of freedom.
The fermionic loop can disappear under a bounded-spread automorphism 
if $\calB$ admits a trivial Hamiltonian in the strong form,
but this disappearance causes a contradiction, 
and hence $\calB$ must not admit the trivial Hamiltonian.

\subsection{Our contribution}

The result in~\cite{nta3} is that if every fermionic QCA on~$\ZZ^2$ is trivial,
then $\thealpha$ on~$\ZZ^3$ is nontrivial.
In~\cite{paper1} we have proved the following.
\begin{theorem}[\cite{paper1}] \label{thm:fQCAStructure2d}
    If a local operator algebra $\fMat(\ZZ^2,p)$ 
    contains a Majorana operator on every site,
    then every fermionic QCA $\alpha$ on
    $\fMat(\ZZ^2,p)$ is a circuit of
    local automorphisms followed by a primitive shift. 
\end{theorem}
\noindent 
This is a special version of the main theorem in~\cite{paper1}
where there is a Majorana operator on every site.
We define primitive shifts in~\ref{def:primitive_shift}.

This almost fulfills the hypothesis of the result of~\cite{nta3},
and hence we would conclude the nontriviality of~$\thealpha$.
However, details do not immediately line up.

\begin{itemize}
    \item  The definition for a QCA to be trivial in~\cite{nta3} is that
    the QCA is a unitary circuit of fermion parity even gates
    followed by a Majorana and qudit shift QCA.
    
    \begin{itemize}
        \item In the fermionic setting, a circuit of local automorphisms
        is not directly a circuit of fermion parity even gates.
        Odd unitaries define bounded-spread automorphisms,
        but such automorphisms act by fermion parity for all local factors far away;
        the action is not local.
        Some local automorphisms require odd unitaries.
        
        \item A Majorana and qudit shift QCA in the sense of~\cite{nta3}
        requires a decomposition of every one-site algebra into Majoranas and qubit/qudit factors,
        each of which is mapped to another site.
        The \emph{primitive} shift in the sense of~\cite{paper1}
        means that each single-site algebra decomposes as a tensor product
        of Majorana algebras and ungraded matrix algebras of odd prime rank
        such that each of these factors is mapped to a site.
        A qubit algebra (a trivially graded algebra of dimension a power of~$2$)
        is not primitive and is always combined with Majoranas.
    \end{itemize}

    \item More importantly, the last part of the argument in~\cite{nta3}
    relies on the distinction between emergent fermions and bosons
    in certain Hamiltonian systems on~$\ZZ^2$.
    While this may be intuitively obvious for hands-on examples,
    more detail is needed to clarify what emergent fermions and bosons mean
    for a sufficiently general class of Hamiltonians.
\end{itemize}
\noindent
Our contribution in this paper is to provide all these details
toward a full proof of the nontriviality of~$\thealpha$.

The gap in the definitions of circuits and shifts
between the earlier work~\cite{nta3} and more recent work~\cite{paper1}
is comparatively easy to fill in.
The circuit of local automorphisms is always converted
into a unitary circuit of fermion parity even local unitaries
at the expense of a few additional layers of even local unitaries,
as we show in~\S\ref{sec:circuitOfEvenUnitaryGates} below.
The gap in the scope of shift QCAs is resolved in~\S\ref{sec:removingShiftQCA},
where we convert a primitive shift
from the fermionic QCA classification theorem~\cite{paper1}
to one with more structure that allows us to proceed.

For the emergent topological charges
we have to work through definitions and find
a balance between generality and computational feasibility.
The goal is to show that
\begin{itemize}
    \item[(i)] all the nontrivial topological excitations above the ground state of 
    a specific $2\dd$ Hamiltonian~$H_{3F}$ defined on~$\calA$ have topological spin~$-1$, 
    \item[(ii)] this property must remain invariant under any finite depth unitary circuit deformations, and
    \item[(iii)] the specific $2\dd$ Hamiltonian $H_{3F}'$ of~\S\ref{sec:nontrivialISA},
    which consists of commuting terms
    with local topological order condition
    and contains the product of Pauli~$Z$ around every plaquette,
    has a nontrivial topological excitation with topological spin~$+1$.
\end{itemize}
So, we have to settle on suitable definitions of
topological order, topological particle, and topological spin,
that are general enough to imply~(ii) 
but narrow enough that we can show~(i) and~(iii).
This process of finding suitable definitions is in principle exploratory.
The mathematical question of whether the algebra~$\calA$
is bounded-spread isomorphic to a tensor product algebra
does not require any of these notions.
Indeed, a recent invariant~\cite{Yang2026} of invertible subalgebras
does not use any of these.

For topological order, we find it most convenient to adopt the definition 
in the energy gap stability proof~\cite{BravyiHastingsMichalakis2010stability},
tailored to our operator-first exposition.
The Knill--Laflamme condition~\cite{knill2000theory}
will be importantly used as it makes a direct connection between Hamiltonian terms
and the ground state as a $*$-linear functional on the local operator algebra.
We impose an extra condition that is not necessary in the 
gap stability proof~\cite{BravyiHastingsMichalakis2010stability},
but is important for our purpose --- the homogeneity of the ground state.
The condition is that any excitation created by a finitely supported operator
must be annihilated by an operator supported near the excitation itself.
This condition is necessary to rule out any gapped domain wall 
that may lurk in the Hamiltonian description.
This homogeneity condition has appeared in~\cite{Bravyi_2013} 
for the design of a universal decoding algorithm for lattice quantum codes
and also in~\cite{aasen2023measurementquantumcellularautomata}
for the construction of a certain index of Floquet dynamics.

For topological particles (anyons),
we choose to consider abelian excitations only.
This choice is implemented by the scope of
string operators:
each of them must be a unitary circuit of finite depth~\cite{Fidkowski2021}.
Such a string operator cannot generate any entanglement
between distant excitations
and hence cannot transport any nonabelian anyons.
The achieved scope of topological excitations is large enough for us,
as the concrete Hamiltonian for which we calculate
needs only Pauli operators as string operators,
which are unitary circuits of depth~$1$,
and any finite depth circuit deformation of the Hamiltonian
will deform the depth-$1$ string operators to finite-depth ones.
Although this is the physical intuition behind the definition of string operators
(\ref{def:string_operator}),
we never define what excitation is.
All formulas below involve no more than 
the ground state as a $*$-linear functional on the local operator algebra.
Even a nonvacuum superselection sector does not appear.

For the definition of topological spins,
we use the T-junction process~\cite{LevinWen2003Fermions,Fidkowski2021}.
There exists a considerably more general construction of a braided tensor category
starting with a suitably defined topologically ordered system~\cite{Ogata2022},
which would subsume all our invariants,
but it appears too complicated to follow that construction and show~(i) and~(iii).
The well-definedness of the T-junction process (and its higher dimensional generalization)
is the main point of~\cite{Fidkowski2021},
and we absolutely need the well-definedness of the topological spin,
irrespective of various ad hoc choices that enter the T-junction process.
Our treatment refines that in~\cite{Fidkowski2021}
in that we importantly use the homogeneity property 
and the local topological order condition.

\subsection{Conventions}

All algebras will be unital spectrally nondegenerate $*$-algebras.
(The spectral nondegeneracy means that nonzero self-adjoint elements have a nonzero real number in their spectrum~\cite{paper1}.)
A fermionic algebra is an algebra with $\ZZ_2$-grading;
tensor products are graded,
and homomorphisms are grading-preserving.
A subalgebra will always be unital.
Our infinite dimensional algebras have a natural C$^*$ norm,
but we do not automatically take the norm closure.
This is mostly for convenience; our argument uses few analytic techniques.
(An exception appears in the proof of~\ref{lem:Uhlmann}.)
When we say an algebra is generated by some set,
we mean algebraic generation:
every element is a finite sum of finite products of generators.
Here and below, all geometric notions use the $\ell^\infty$ metric of~$\ZZ^\dd$.
Our local operator algebras are subalgebras of $\fMat(\ZZ^\dd, p)$,
which is defined to be the infinite graded tensor product
(the inductive limit of finite graded tensor products)
of finite-dimensional central simple fermionic algebras,
one algebra $p(s)$ for each site~$s \in \ZZ^\dd$.
When the local assignment $p$ is not important,
we often drop it from notation.
The support $\Supp(x)$ of $x \in \fMat(\ZZ^\dd)$
is the smallest $S \subseteq \ZZ^\dd$ such that $x \in \fMat(S)$.
A QCA~$\beta$ is a graded automorphism of~$\fMat(\ZZ^\dd,p)$
such that it is bounded-spread:
there exists $\ell > 0$ such that
$\Supp(\beta(x)) \subseteq \Supp(x)^{+\ell}$ for all~$x$.
Notation $\Mat(\ZZ^\dd,p)$ is used to emphasize that the $\ZZ_2$ grading is trivial;
we sometimes refer to this as a bosonic algebra.
A one-Majorana algebra $\FermionMinus{1} = \CC \oplus \CC\gamma$
is the unique central simple two-dimensional
fermionic algebra, where $\gamma$ is an odd self-adjoint unitary.
We frequently use $\FermionPlus{1}{1} = \FermionMinus{1}^{\otimes 2}$.
Between $\fMat(\ZZ^\dd, p)$ and $\fMat(\ZZ^\dd,q)$,
any bounded-spread isomorphism has bounded-spread inverse~\cite[Lemma~5.2]{paper1}.
Notation $\FermiCommutant{\calD}{\calD'}$ means
the algebra of all elements of~$\calD'$ that fermionically commute with all of~$\calD$.

The following lemma is our starting point.
\begin{lemma}
    \label{lem:A_is_ISA}
    $\calA$ is an invertible subalgebra of $\Mat(\ZZ^2,2^4)$
    with spread at most~$10$:
    every $x \in \Mat(\ZZ^2,2^4)$ decomposes as $x = \sum_i a_i b_i$
    with $a_i \in \calA$ and $b_i \in \calB$ supported on $\Supp(x)^{+10}$,
    where the commutant~$\calB$ of~$\calA$
    is generated by all translates of the operators
    in the bottom row of \autoref{fig:algebra_generators}.
\end{lemma}
\begin{proof}
    The generators of $\calA$ and $\calB$ are
    translation-invariant and Pauli,
    so we may use the polynomial formalism
    and verify the condition in
    \cite[Proposition~4.3]{Haah2023invertible}.
    The calculation is done in the
    accompanying Mathematica script.
\end{proof}

\section{Circuits of local even unitary gates}
\label{sec:circuitOfEvenUnitaryGates}

In \cite{paper1}, we considered circuits of
local automorphisms.
A layer of such a circuit takes the form
$\alpha = \bigotimes_{s \in \Lambda} \alpha_s$,
where $\{\alpha_s\}$ is a commuting
set of local automorphisms. 
In the ungraded (bosonic) case,
since every~$\alpha_s$ is inner,
the action of $\alpha$ is achieved by conjugating
by a set of commuting local unitaries.
Therefore, we do not have to distinguish
between unitary circuits and
compositions of local automorphisms for finite dimensional bosonic degrees of freedom.
However, in the fermionic setting,
some extra care is needed due to the existence
of odd unitaries.

\begin{definition}
    A \emph{depth-$1$ unitary circuit of even gates}
    with range $\ell$ is an automorphism of
    $\fMat(\ZZ^\dd)$ defined by a locally finite collection
    $\{u_a \in \fMat(\ZZ^\dd)\}_a$ of
    commuting local even unitaries 
    (called unitary gates),
    each supported on a ball of diameter at most~$\ell$.
    The action on $\fMat(\ZZ^\dd)$ is defined by the rule
    \begin{equation}
        \fMat(\ZZ^\dd) \ni 
        x \mapsto u x u^\dagger \, , \qquad 
        u = \prod_{a\,:\, \Supp(u_a) \cap \Supp(x) \neq \emptyset} u_a
    \end{equation}
    where the product for~$u$ is always finite 
    because every $x\in \fMat(\ZZ^\dd)$ is finitely supported.
    A finite depth unitary circuit of even gates,
    or \emph{unitary circuit} for short,
    is a composition of finitely many
    depth-$1$ unitary circuits of even gates.
\end{definition}

While we restrict our attention to
unitary circuits with only even gates,
we must clarify that odd unitaries cannot be neglected.
Indeed, a SWAP between two Majorana operators~\cite[Example 5.3]{paper1}
is implemented by an odd unitary,
and Eilenberg's swindle argument in this context
can generate the action of the conjugation by an odd unitary
using only even gates.
We use Eilenberg's swindle argument in our favor
to reproduce the action of
layers of arbitrary local automorphisms
using unitary circuits of even gates.

\begin{lemma}\label{thm:LocalAutoLayerIsCircuit}
    Suppose the sites of $\ZZ$ are partitioned
    into regions $R_s$, indexed by $s\in\ZZ$ in increasing order along~$\ZZ$, with $R_s\cap R_{s'} = \emptyset$
    for $s\neq s'$ and $\max_s \diam(R_s) < \infty$.
    Assume that each $R_s$ supports an even finite-dimensional
    central fermionic algebra $\fMat(R_s)$,
    and $\fMat(R_s)$ contains at least one odd unitary.
    For each~$s$, let $\alpha_s$ be a
    graded automorphism of~$\fMat(R_s)$. 
    Then, the tensor product~$\bigotimes_s \alpha_s$
    is a unitary circuit of even gates.
\end{lemma}

\begin{remark}
    \label{rem:LocalAutoCircuitHigherD}
    While the statement of \ref{thm:LocalAutoLayerIsCircuit}
    is phrased in one dimension, it extends to higher dimensions
    by partitioning the regions into 1D strips.
\end{remark}

\begin{proof}
    For each $s$, let $u_s$ be some odd unitary in $\fMat(R_s)$.
    Since the algebra on each $R_s$ is assumed to be even,
    there exists a unitary $w_s\in \fMat(R_s)$
    implementing $\alpha_s$;
    by \cite[Lemma 2.29]{paper1} each $w_s$ can be chosen to be homogeneous.
    Let $S = \{s \mid w_s \text{ is odd}\}$ be the set of
    regions whose $\alpha_s$ are implemented by odd unitaries.
    
    If $S$ is infinite or $|S|$ is even, then the regions
    can be paired 
    \begin{equation}
        \label{eq:pairedS}
        S = \bigcup_i \{s_{i,1}, s_{i,2}\},
    \end{equation}
    where each interval $(s_{i,1}, s_{i,2})$ does not contain
    any other elements of $S$.
    For a pair $(s_{i,1}, s_{i,2})$,
    consider the unitary circuit of depth $2$ with
    the following unitaries:
    \begin{equation}
        \label{eq:OddCancellingCircuit}
        \begin{array}{lcccccccccc}
        \text{layer 2: } & (u_{s_{i,1}+1}^\dagger & u_{s_{i,1}+2}^\dagger) & & \cdots  & & (u_{s_{i,2}-2}^\dagger & u_{s_{i,2}-1}^\dagger) & \\
        \text{layer 1: } (u_{s_{i,1}} & u_{s_{i,1}+1}) & (u_{s_{i,1}+2} & u_{s_{i,1}+3}) &  \cdots  &(u_{s_{i,2}-3} & u_{s_{i,2}-2}) & (u_{s_{i,2}-1} & u_{s_{i,2}})
        \end{array}.
    \end{equation}
    For the grouping to work, we need $s_{i,2}-s_{i,1}$ to
    be odd. If this difference is even, we can proceed by
    merging regions $s_{i,1}$ and $s_{i,1}+1$;
    since $s_{i,1}+1\notin S$, the merged automorphism on the even algebra
    $\fMat(R_{s_{i,1}}\cup R_{s_{i,1}+1})$ is implemented by the odd unitary
    $w_{s_{i,1}}w_{s_{i,1}+1}\Gamma_{s_{i,1}+1}$,
    where $\Gamma_{s_{i,1}+1}$ is the even unitary implementing the parity automorphism on $R_{s_{i,1}+1}$,
    so the merged region takes the place of $s_{i,1}$ in~$S$ and the hypotheses are preserved.
    This circuit acts by identity on all regions except the endpoints
    $R_{s_{i,1}}$ and $R_{s_{i,2}}$.
    On $R_{s_{i,1}}$, the circuit acts by conjugation
    by $u_{s_{i,1}}$ composed with the parity automorphism
    on $R_{s_{i,1}}$. Since $\fMat(R_{s_{i,1}})$ is even,
    the parity automorphism is implemented by an even unitary~$\Gamma_{s_{i,1}}$,
    and the action of the circuit
    restricted to $R_{s_{i,1}}$ is conjugation by the odd unitary
    $u_{s_{i,1}}\Gamma_{s_{i,1}}$.
    Similarly, the action of the circuit restricted to
    $R_{s_{i,2}}$ is conjugation by $u_{s_{i,2}}\Gamma_{s_{i,2}}$.

    Let $\mathfrak{C}$ be the circuit obtained when we
    apply the gates \ref{eq:OddCancellingCircuit} for every
    pair in \ref{eq:pairedS}. Then by the above analysis,
    $\mathfrak{C} \circ (\bigotimes_s \alpha_s) = \bigotimes_s \beta_s$, where 
    \begin{equation}
        \beta_s = \text{conjugation by }\begin{cases*}
            w_s & if $s\not \in S$ \\
            u_s\Gamma_s w_s & if $s\in S$
        \end{cases*}.
    \end{equation}
    Hence $\beta_s$ is always conjugation by an even unitary,
    so $\bigotimes_s \beta_s$ is a unitary circuit.
    Composing with the inverse of $\mathfrak{C}$,
    we see that $\bigotimes_s \alpha_s$ is also a circuit
    consisting of only even gates.

    If $|S|$ is odd, then we still pair the regions in $S$,
    leaving the least $s\in S \subset \ZZ$ unpaired.
    For the pairs, we use the same circuit \ref{eq:OddCancellingCircuit}.
    For the unpaired $s$, we extend the left boundary
    to~$-\infty$:
    \begin{equation}
        \label{eq:DanglingOddCancellingCircuit}
        \begin{array}{lccccccccc}
        \text{layer 2: } & \cdots & & (u_{s-4}^\dagger  & u_{s-3}^\dagger)& (u_{s-2}^\dagger & u_{s-1}^\dagger) & \\
        \text{layer 1: } & \cdots & (u_{s-5} &  u_{s-4}) &(u_{s-3} & u_{s-2}) & (u_{s-1} & u_{s})
        \end{array}.
    \end{equation}
    This circuit acts by identity on all regions
    except $R_s$, where it acts by conjugation by $u_s\Gamma_s$.
    The rest of the argument now follows through exactly as above.
\end{proof}

\section{Local topological quantum order and Topological spin}
\label{sec:LTQO}

In this section, we study some general results for
Hamiltonians with a certain notion of
local topological quantum order and homogeneity of the ground state.
The content of this section is independent of the rest of the paper,
but the invariance of the topological spin (\ref{thm:topological_spin_definition})
will be crucial in the proof of our main result (\ref{thm:A_is_nontrivial})
of this paper.

\begin{definition}
    \label{def:LTQO}
    A Hamiltonian
    $H = -\sum_i (A_i + A_i^\dagger)$
    satisfies the
    \textbf{local topological quantum order (LTQO)}
    condition in a subalgebra~$\calD \subseteq \fMat(\ZZ^\dd)$
    if there exists a length $r > 0$ such that:
    \begin{enumerate}[label=(\roman*)]
        \item Each $A_i\in \calD$ is an even unitary
        supported on a ball of diameter $r$,
        and there are only finitely many $A_i$
        supported on any bounded region;
        \item $[A_i,A_j] = 0$ for all $i$, $j$;
        \item If $O\in \calD$ commutes
        with every $A_i$ and $R\supseteq \Supp(O)$
        is a bounded convex region of~$\RR^\dd$,
        then $O$ is generated by the $A_i$'s
        supported on $R^{+r}$;
        \item For each $i$, there is an integer
        $d_i\ge 2$ such that $A_i^{d_i} = \one$;
        \item For $\calI = (i_1, \dots, i_k)$ and a list
        $f\in \ZZ/{d_{i_1}}\times \dots \times \ZZ/{d_{i_k}}$,
        the projector onto the joint $\{A_i\}$ ``eigenspace''
        with eigenvalues given by $f$
        \begin{equation}
            \label{eq:Pi}
            \Pi_f^{\calI} = \prod_{j=1}^k \left[\frac{1}{d_{i_j}}
            \sum_{\ell=1}^{d_{i_j}}
            \exp\left(-\frac{2\pi \ii f_j \ell} {d_{i_j}}\right)A_{i_j}^{\ell}\right]
        \end{equation}
        is always nonzero.
    \end{enumerate}
    Any operator in the multiplicative
    group generated by $\{A_i\}_i$
    is called a \textbf{stabilizer}.
\end{definition}

This definition has a smaller scope than that of~\cite{BravyiHastingsMichalakis2010stability}
since our Hamiltonian terms~$A_i$ are unitary of finite multiplicative order~$d_i$.
This restriction is largely for convenience in our calculation below.

\begin{notation}
    \label{not:Pi}
    We will repeatedly make use of projectors 
    defined in \ref{eq:Pi}.
    Since we do not put a Hilbert space up front,
    the ``eigenspace'' must be understood with appropriate connotation.
    If the subscript $f$ is omitted, $\Pi^{\calI}$
    is understood to be $\Pi^{\calI}_{f=0}$,
    the projector onto the all $+1$ eigenspace.
    For a region $R$, we set $\Pi_f^R \coloneq \Pi_f^{\calI_R}$,
    where $\calI_R = \{i\mid \Supp(A_i)\subseteq R\}$.
    So, $\Pi^R$ stands for the projector onto the all $+1$ eigenspace
    of the $A_i$ that are supported on~$R$.
\end{notation}

\subsection{Basic properties}

Unless stated otherwise,
all $\Pi^\calI_f$ will be with respect to a Hamiltonian $H = - \sum_i(A_i + A_i^\dagger)$
satisfying the LTQO condition with a length scale~$r$.
The reference to~$H$ will be implicit. 

\begin{lemma}
    \label{lem:LTQO_and_flippers_generate_all}
    Assume that $d_i = 2$ for all~$i$.
    Suppose there is a set of local unitary
    operators $\{B_i\}\subset \calD$, each supported on a
    ball of diameter at most $r'$ containing $\Supp(A_i)$,
    such that $A_iB_j = (-1)^{\delta_{i,j}}B_jA_i$.
    Then any $O\in \calD$ is generated by
    $A_i$'s and $B_i$'s supported on $R$,
    a convex region $R\supseteq \Supp(O)^{+2r+r'}$.
\end{lemma}

It is a nontrivial property that there exists such a set~$\{B_i\}$ of ``flippers.''
For example, the toric code Hamiltonian fulfills the LTQO condition,
but does not admit flippers.

\begin{proof}
    Let $S = R^{-(r+r')}$ be a convex region containing $\Supp(O)^{+r}$.
    Using $\sum_f \Pi_f^S = \one$, we can write
    \begin{equation}
        O = \sum_{f,f'}\Pi_f^SO\Pi_{f'}^S.
    \end{equation}
    We claim that each term in this sum is
    individually generated by $A_i$'s and $B_i$'s
    supported on $R$.
    Indeed, let $i_1,\dots, i_\ell$ be the indices where $f$
    differs from $f'$. Then we have 
    \begin{equation}
        \Pi_f^SO\Pi_{f'}^S \cdot (B_{i_1}\cdots B_{i_\ell})
        = \Pi_f^S( O \cdot B_{i_1}\cdots B_{i_\ell} )\Pi_f^S
    \end{equation}
    since commuting $B_i$ through $\Pi_f^S$ changes
    the sign of $A_i$ in the projector,
    and this operator is supported on $S^{+r'}$.
    But now the right hand side commutes with all
    $A_i$'s, so by LTQO it is generated by $A_i$'s
    supported on $R$.
    Hence $\Pi_f^SO\Pi_{f'}^S$ is generated by
    $A_i$'s and $B_i$'s supported on $R$.
\end{proof}

The next two statements are concerned with general states,
having nothing to do with the LTQO condition,
but we will need them to study the ground states of
LTQO Hamiltonians.

\begin{lemma}
    \label{lem:unitary_operator_factorize}
    Let $U \in \calD$ be any unitary,
    and suppose that a state $\psi: \calD\to \CC$
    satisfies $\abs{\psi(U)} = 1$.
    Then $\psi(U O) = \psi(U) \psi(O)$
    for any operator $O$.
\end{lemma}

\begin{proof}
    Let $\psi(U) = \theta$; then
    $\psi(U^\dagger)= \bar{\theta}$.
    We have $\psi((U-\theta\one)^\dagger (U-\theta\one))
    = \psi(U^\dagger U)-\bar{\theta}\psi(U)
    -\theta\psi(U^\dagger) + |\theta|^2 = 0$,
    so by Cauchy--Schwarz,
    \begin{equation}
        \abs{\psi((U-\theta\one)O)}^2 \le
        \psi((U-\theta\one)^\dagger (U-\theta\one))
        \psi(O^\dagger O) = 0.
    \end{equation}
    Hence $\psi(UO) = \psi(\theta O) = \psi(U)\psi(O)$.
\end{proof}

\begin{corollary}
    \label{lem:pull_out_projector}
    Let $\Pi \in \calD$ be any orthogonal projector,
    and suppose that a state $\psi: \calD\to \CC$
    satisfies $\psi(\Pi) = 1$.
    Then $\psi(\Pi O) = \psi(O \Pi) = \psi(O)$
    for any operator $O$.
\end{corollary}

\begin{proof}
    Apply~\ref{lem:unitary_operator_factorize} to a unitary $U = 2\Pi - \one$ that satisfies $\psi(U) = 1$;
    the right-sided identity follows by complex conjugation,
    $\psi(O\Pi) = \overline{\psi(\Pi O^\dagger)} = \overline{\psi(O^\dagger)} = \psi(O)$.
\end{proof}

The next three lemmas are concerned with the ground state of~$H$.

\begin{lemma}
    \label{lem:Knill_Laflamme}
    Consider any operator $O\in \calD$.
    Let $S\supseteq \Supp(O)$ be a convex region,
    and set $R = S^{+2r}$.
    Then there exists a constant $c\in \CC$
    such that $\Pi^{R} O \Pi^{R} = c\Pi^{R}$.
\end{lemma}

\begin{proof}
    Let $R' = S^{+r} \supseteq \Supp(O)^{+r}$
    be a slightly smaller region.
    Then $\Pi^{R'}O\Pi^{R'}$ commutes
    with every $A_i$, so it is generated by $A_i$'s
    supported on $R = (R')^{+r}$.
    Since the $\Pi_f^R$'s generate all $A_i$'s supported
    on $R$, $\Pi^{R'}O\Pi^{R'}$ can be written as a
    polynomial $Q(\{\Pi_f^R\})$.
    Using $\Pi^{R'}\Pi^R = \Pi^R$ and $\Pi^R_f \Pi^R = 0$
    for any $f\neq 0$, we get
    \begin{equation}
        \Pi^R O \Pi^R = \Pi^R(\Pi^{R'}O\Pi^{R'})\Pi^R
        = \Pi^R Q(\{\Pi^R_f\})\Pi^R = c\Pi^R,
    \end{equation}
    since any term in $Q$ containing $\Pi^R_f$ with
    $f$ nonzero is annihilated.
\end{proof}

\begin{lemma}
    \label{lem:define_state}
    There exists a unique state (a positive, $*$-linear
    functional $\omega:\calD\to \CC$
    with $\omega(\one) = 1$) such that
    $\omega(A_i) =+1$ for all $i$.
    Hence $\omega$ is pure.
\end{lemma}

\begin{proof}
    Given an operator $O\in \calD$,
    consider the projector $\Pi^R$ from
    \ref{lem:Knill_Laflamme} such that
    $\Pi^R O \Pi^R = c\Pi^R$.
    Note that the constant $c$ does not change
    if we increase the size of the region $R$.
    We will define $\omega(O) = c$.
    
    It is easy to see that $\omega$ is $*$-linear
    and satisfies $\omega(\one) = \omega(A_i) = 1$
    for all $i$.
    To see that $\omega$ is positive,
    we need to show that
    if $\Pi^R O^\dagger O \Pi^R = c\Pi^R$, then $c\ge 0$.
    The left hand side is $(O \Pi^R)^\dagger O\Pi^R$,
    which is manifestly a positive operator.
    The right hand side is $c(\Pi^R)^\dagger \Pi^R$,
    so we must have $c\ge 0$.

    To show uniqueness, suppose the state $\psi$
    also satisfies $\psi(A_i) = +1$ for all $i$.
    Then \ref{lem:pull_out_projector} implies
    $\psi(O) = \psi(\Pi^R O \Pi^R) = \psi(c\Pi^R)
    = c = \omega(O)$ for any $O$.
    Purity follows: if $\omega = t\psi_1 + (1-t)\psi_2$ with $0<t<1$,
    then $\psi_1(A_i) = \psi_2(A_i) = 1$ since $\abs{\psi_k(A_i)}\le 1$,
    so $\psi_1 = \psi_2 = \omega$ by uniqueness.
\end{proof}

\begin{lemma}
    \label{lem:disjoint_operators_factorize}
    Suppose operators $O_1$ and $O_2$ are supported
    on balls $B_1$ and $B_2$ that are separated by
    distance $4r$.
    Then $\omega(O_1O_2) = \omega(O_1)\omega(O_2)$.
\end{lemma}

\begin{proof}
    Let $\Pi_1 = \Pi^{B_1^{+2r}}$ and $\Pi_2 = \Pi^{B_2^{+2r}}$.
    Then by \ref{lem:Knill_Laflamme},
    we have $\Pi_1 O_1 \Pi_1 = c_1 \Pi_1$
    and $\Pi_2 O_2 \Pi_2 = c_2 \Pi_2$;
    by definition, $\omega(O_1) = c_1$ and $\omega(O_2) = c_2$.
    Since $\Pi_1$ has disjoint support from $O_2$
    and $\Pi_2$ has disjoint support from $O_1$, we have
    $\Pi_1\Pi_2 O_1O_2\Pi_1\Pi_2 =
    \Pi_1 O_1 \Pi_1 \Pi_2 O_2 \Pi_2 = c_1 c_2 \Pi_1 \Pi_2$,
    so by \ref{lem:pull_out_projector},
    $\omega(O_1O_2) = \omega(\Pi_1\Pi_2 O_1O_2 \Pi_1 \Pi_2)
    = \omega(c_1c_2 \Pi_1\Pi_2) = c_1c_2 = \omega(O_1)\omega(O_2)$.
\end{proof}

The next two statements show some rigidity of~$A_i$'s
if they are like Pauli operators.

\begin{definition}\label{defn:generalizedPauliOperators}
    A \emph{generalized Pauli basis} $\{P\}$ is a $\CC$-linear basis of~$\Mat(\ZZ^\dd)$
    consisting of \emph{generalized Pauli operators}
    satisfying all of the following properties:
    \begin{enumerate}
        \item The basis elements commute ($PQ = \theta QP$) 
        up to a phase $\theta \in \CC$ ($\abs \theta = 1$).
        \item The basis together with all complex numbers of modulus~$1$ is a multiplicative group,
        whose abelianization modulo scalars $U(1)$ is torsion.
        \item Every nonidentity basis element has zero trace.
        \item There is a length scale $\ell_\mathsf{P}$ such that
        for any finite region~$R$,
        the algebra $\Mat(R)$ is contained in the span of
        the basis elements supported on~$R^{+\ell_\mathsf{P}}$.
    \end{enumerate}
\end{definition}

\begin{lemma}
    \label{lem:unique_reduced_density_mat}
    Assume that all the $A_i$'s
    are generalized Pauli operators with length scale $\ell_\mathsf{P}$.
    Let $R$ be an arbitrary region,
    and let $\psi: \calD \to \CC$ be a state.
    If $\psi(A) = +1$ for any stabilizer $A = \prod_j A_{i_j}$
    with $\Supp(A)\subseteq R$, then
    $\psi|_{R^{-r-\ell_\mathsf{P}}}$ is uniquely determined.
\end{lemma}

Remark that $\bigcup_j \Supp(A_{i_j})$ may be much larger than $\Supp(A)$.
For example, if $A_i$'s are small loop operators and the product~$A$ is a big loop,
then the union is a disk whose boundary is the big loop
but $\Supp(A)$ is an annulus covering the boundary.

\begin{proof}
    Let $O$ be any operator supported on $R^{-r-\ell_\mathsf{P}}$.
    Let $S = \Supp(O)^{+r}$ be a finite
    region contained in $R$,
    and let $T\supseteq S$ be a convex region.
    (For example, if $S$ is an annulus, $T$ is a disk.)
    Then $\Pi^S O \Pi^S$ commutes with all
    $A_i$'s and is supported on $T$,
    so by the LTQO condition we have
    \begin{equation}
        \Pi^S O \Pi^S = \sum_{f} C_f \prod_{j=1}^k
        A_{i_j}^{f_j},\label{eq:PiOPIexpansion}
    \end{equation}
    where $(i_1, \dots, i_k)$ are the indices $i$
    such that $\Supp(A_i)\subseteq T^{+r}$
    and $f\in \ZZ/{d_{i_1}}\times\dots\times \ZZ/{d_{i_k}}$.
    We choose the summands~$\prod_j A_{i_j}^{f_j}$
    so that they are linearly independent.
    However, $\Pi^S O \Pi^S$ is supported on~$S$,
    and the sum \ref{eq:PiOPIexpansion} is the basis expansion using generalized Pauli operators,
    so while the individual $A_i$'s are supported on~$T^{+r}$,
    each nonzero $\prod_j A_{i_j}^{f_j}$
    must be supported on~$S^{+\ell_\mathsf{P}}$.
    Hence $\psi(\prod_{j} A_{i_j}^{f_j}) = +1$ by assumption.
    Since $\psi(\Pi^S) = 1$,
    we have $\psi(O) = \psi(\Pi^SO\Pi^S) = \sum_{f} C_f$
    by \ref{lem:pull_out_projector},
    so $\psi$ is uniquely determined for~$O$ and hence for~$\Mat(R^{-r-\ell_\mathsf{P}})$.
\end{proof}

The following lemma asserts basically that
if a unitary permutes common eigenvectors of an LTQO Hamiltonian's terms~$A_i$
then the same effect can be obtained by a unitary within~$\calD$.
This property will be importantly used in~\S\ref{sec:fQCAconstruction} below.
A weaker, easier version of this lemma is implicitly used in~\cite[Lemma~3.22]{nta3}
in the step where they construct ``flippers'' for certain Hamiltonian terms
and need the flippers to be supported on a thinner slab.

\begin{lemma}
    \label{lem:Unitary_remove_Mat}
    Let $U\in \calD\otimes \Mat(\ZZ^\dd,q)$ be a unitary
    operator such that $UA_iU^\dagger = \theta_i A_i$
    with $\theta_i\in \CC$ for each $i$,
    and let $R \supseteq \Supp(U)^{+r}$ be a convex region.
    Then we can find a unitary $U'\in \calD$
    supported on $R$ such that
    $U'A_iU'^{\dagger} = UA_iU^\dagger$ for all $i$.
\end{lemma}

\begin{proof}
    For each site $s\in \ZZ^\dd$, let
    $X_s$ and $Z_s$ be generalized Pauli operators
    with $\langle X_s, Z_s\rangle = \Mat(\{s\},q)$;
    they automatically commute with all~$A_i \in \calD$.
    Let $S = \Supp(U)$, and
    consider the conjugated operators
    $X_s' = UX_sU^\dagger$ and
    $Z_s' = UZ_sU^\dagger$.
    Then for all $s\not\in S$,
    $X_s' = X_s$ and $Z_s' = Z_s$.
    For $s\in S$, $X_s'$ and $Z_s'$ 
    still commute with every $A_i$
    since $U$ acts on $A_i$ by a phase.
    Hence $X_s'$ and $Z_s'$ are contained in
    $\langle A_i\rangle \otimes \Mat(\ZZ^\dd)$ for all~$s$
    because of the LTQO condition
    (expand in a basis of $\Mat(\ZZ^\dd,q)$
    and apply the LTQO condition to each coefficient in~$\calD$).
    Furthermore, only $A_i$'s supported on
    $R \supseteq S^{+r}$ appear in the expression for
    $X_s'$ or $Z_s'$ for any $s\in S$.
    
    We claim that for every site $s\in \ZZ^\dd$,
    there exist some $X_{s,f}, Z_{s,f}\in \Mat(\ZZ^\dd,q)$
    satisfying
    \begin{equation}
        \label{eq:Pi_decomposition}
        X_s' = \sum_f \Pi_f^{R} \otimes X_{s,f}, \qquad
        Z_s' = \sum_f \Pi_f^{R} \otimes Z_{s,f}.
    \end{equation}
    Indeed, note that the commutative algebra~$\langle A_{i_1}, \dots, A_{i_k}\rangle$
    is the $\CC$-linear span of the $\Pi_f^{R}$'s,
    where $\{A_{i_1},\dots, A_{i_k}\}$ is the set of
    $A_i$'s supported on~$R$.
    So for $s\in S$, we can choose
    $X_{s,f}$ and $Z_{s,f}$ according to the expressions
    for $X_s'$ and $Z_s'$ in terms of
    $\langle A_{i_1}, \dots, A_{i_k} \rangle$ and $\Mat(\ZZ^\dd,q)$.
    For $s\not \in S$, $X_s' = X_s$ and $Z_s' = Z_s$;
    then since $\sum_f \Pi_f^{R} = \one$,
    we may take $X_{s,f} = X_s$ and
    $Z_{s,f} = Z_s$ for all $f$.

    Next, we show that we can write a decomposition like
    \ref{eq:Pi_decomposition} for every operator.
    Suppose $O, O'\in \Mat(\ZZ^\dd,q)$ and
    \begin{equation}
        \label{eq:Pi_decomp_general}
        UOU^\dagger =
        \sum_f \Pi_f^{R}\otimes O_f,
        \qquad
        UO'U^\dagger =
        \sum_f \Pi_f^{R}\otimes O_f'.
    \end{equation}
    Note that when the $O_f$ and $O_f'$ exist,
    they are unique.
    Then we can add or multiply these equations to obtain
    \begin{equation}
        U(O+O')U^\dagger = 
        \sum_f \Pi_f^{R}\otimes (O_f+O_f'), \qquad
        UOO'U^\dagger = 
        \sum_f \Pi_f^{R}\otimes O_fO_f',
    \end{equation}
    where we've used
    $\Pi_f^{R} \Pi_{f'}^{R}=\delta_{f,f'}\Pi_f^{R}$
    for the multiplication.
    Since $X_s$ and $Z_s$ generate all of $\Mat(\ZZ^\dd,q)$,
    this proves that the decomposition \ref{eq:Pi_decomp_general}
    exists for every $O\in \Mat(\ZZ^\dd,q)$.
    Furthermore, the map $\beta_f: O\mapsto O_f$
    is an algebra homomorphism;
    it is nonzero and its domain is simple,
    so it is injective.

    To finish, we show that each $\beta_f$ is implemented by
    conjugation by a unitary supported near $S$.
    Since $\beta_f$ acts by identity on
    $\Mat(\ZZ^\dd \setminus S,q)$,
    we know that $\beta_f(O)$ commutes with
    $\beta_f(O') = O'$ for any $O\in \Mat(S)$ and 
    $O'\in \Mat(\ZZ^\dd\setminus S,q)$.
    This forces $\beta_f(O)$ to be supported on $S$.
    In particular, as it is injective,
    $\beta_f$ must restrict to an automorphism
    of $\Mat(S,q)$, which by Skolem-Noether
    corresponds to conjugation by a unitary $U_f$;
    that is, $\beta_f(O) = U_f O U_f^\dagger = O_f$.
    Now let
    \begin{equation}
        U' = \left(\sum_f \Pi_f^{R}
        \otimes U_f^\dagger\right) \cdot U
    \end{equation}
    be $U$ followed by a controlled unitary,
    which is manifestly unitary and supported on $R$.
    The controlled unitary commutes with all $A_i$'s,
    so $U'A_iU'^\dagger = UA_iU^\dagger$.
    Now note that
    \begin{equation}
        \begin{aligned}
        U'X_sU'^\dagger &=
        \left(\sum_f \Pi_f^{R}\otimes U_f^\dagger\right)
        X_s' \left(\sum_f
        \Pi_f^{R}\otimes U_f\right) \\
        &= \sum_f \Pi_f^{R}\otimes U_f^\dagger X_{s,f}U_f
        = \sum_f \Pi_f^{R}\otimes X_s
        = X_s.
        \end{aligned}
    \end{equation}
    The analogous equation holds for $Z_s$,
    so $U'$ commutes with $\Mat(\ZZ^\dd,q)$.
    Hence $U'\in \calD$.
\end{proof}

\subsection{Invisible QCA}

In this subsection and the next, we develop tools to
define the topological spins of excitations
above the ground state of an LTQO Hamiltonian,
only using data from the state~$\omega$
in~\ref{lem:define_state}.
We will assume that $\calD = \Mat(\ZZ^\dd)$
for the remainder of the section.
The first ingredient is invisibility~\cite{Haah_2016},
motivated by the physical intuition that
topological particles are inserted by topological string operators.

\begin{definition}
    A QCA $\alpha$ on $\Mat(\ZZ^\dd)$
    is \textbf{invisible} on region $R$ with respect to a state~$\psi$ 
    if $\psi(\alpha(x)) = \psi(x)$
    for every $x$ supported on $R$.
    A finite depth circuit~$\mathfrak{C}$
    is invisible
    if conjugation by $\mathfrak{C}$ is invisible.
\end{definition}

\begin{lemma}
    \label{lem:bring_stabilizer_in_locally_inv_region}
    Let $A$ be a stabilizer of an LTQO Hamiltonian.
    If a QCA $\alpha$ is invisible on $\Supp(A)$,
    then $\omega(\alpha(Ax)) = \omega(\alpha(x))$ for any~$x \in \calD$.
\end{lemma}

\begin{proof}
    By invisibility, we have
    $\omega(\alpha(A)) = \omega(A) = 1$.
    Then since $A$ is unitary,
    \ref{lem:unitary_operator_factorize} gives
    $\omega(\alpha(Ax)) = \omega(\alpha(A))\omega(\alpha(x))
    = \omega(\alpha(x))$.
\end{proof}

\begin{lemma}
    \label{lem:local_invisible_operator_eq}
    Let $\alpha$ be a QCA of spread~$\ell$
    that is invisible on a convex region $R$
    with respect to~$\omega$.
    Then, with $R^+ = R^{+2r+\ell}$, we have
    $\alpha^{-1}(\Pi^{R^+})=
    \Pi^R \alpha^{-1}(\Pi^{R^+})=
    \alpha^{-1}(\Pi^{R^+}) \Pi^R$.
\end{lemma}

\begin{proof}
    By the definition of the state $\omega$, we have
    \begin{equation}
        \Pi^{R^+}\alpha(x) \Pi^{R^+}
        = \omega(\alpha(x))\Pi^{R^+}
        = \omega(x)\Pi^{R^+}
    \end{equation}
    for any $x \in \Mat(R)$.
    Now set $x = \one-\Pi^R$ so that $\omega(\one-\Pi^R) = 0$.
    Then $\Pi^{R^{+}}\alpha(\one-\Pi^R)
    \Pi^{R^{+}} = 0$, which forces
    $\Pi^{R^+}\alpha(\one-\Pi^R)=\alpha(\one-\Pi^R)\Pi^{R^+} = 0$.
\end{proof}

We will often apply this lemma when $\alpha$ is
conjugation by a truncated unitary circuit $U$.
In that case, we obtain
$\Pi^{R^+}U = \Pi^{R^+}U\Pi^R$
and $U^\dagger \Pi^{R^+} = \Pi^R U^\dagger \Pi^{R^+}$.

\begin{lemma}\label{lem:Uhlmann}
    Let $\psi$ and $\phi$ be pure states on~$\Mat(\ZZ^\dd)$
    such that $\psi(b) = \phi(b)$ for all $b \in \Mat(\ZZ^\dd \setminus R)$
    where $R\subset \ZZ^\dd$ is a finite region.
    Then, there exists a unitary~$u \in \Mat(R)$ such that
    $\psi(x) = \phi(uxu^\dagger)$ for all $x \in \Mat(\ZZ^\dd)$.
\end{lemma}

\begin{corollary}
    \label{lem:fill_hole_with_unitary}
    Let $R$ be a finite region of~$\ZZ^\dd$.
    If a QCA $\alpha$ on~$\Mat(\ZZ^\dd)$ is invisible
    on $\ZZ^\dd\setminus R$, then there exists a unitary
    operator $u \in \Mat(R)\subset \Mat(\ZZ^\dd)$ such that
    $\omega(\alpha(x)) = \omega(uxu^\dagger)$
    for all $x \in \Mat(\ZZ^\dd)$.
\end{corollary}

\begin{proof}
    Apply~\ref{lem:Uhlmann} to the pure states $\omega\circ\alpha$ and~$\omega$ (\ref{lem:define_state}).
\end{proof}

It is important that the two states $\omega$ and $\omega \circ \alpha$
agree on the whole complement of~$R$;
for example, the two states must agree on large loop-like operators
circling around the compact region~$R$.
Abstractly, the claim is a generalization of 
the well-known uniqueness of purification of mixed states
in the finite-dimensional case.
The idea of the lemma is contained in~\cite{van_Luijk_2026,Naaijkens_2013},
and indeed follows from the theorem in~\cite{van_Luijk_2026}
since the weak closure does nothing to the tensor product of
a von Neumann algebra and a finite dimensional $*$-algebra.
Note that the condition for~$R$ to be finite is crucial;
otherwise, the statement is false in general.
We present an elementary proof.

\begin{proof}[Proof of~\ref{lem:Uhlmann}]
    Let
    $\calD = \overline{\Mat(\ZZ^\dd)}$,
    $\calE = \overline{\Mat(\ZZ^\dd \setminus R)}$,
    and $\calR = \Mat(R) = \overline{\Mat(R)}$ be the norm completions.

    We will show that there are two vectors~$\ket \phi$ and~$\ket \psi$
    in a Hilbert space $\CC^n \otimes V$ 
    such that $\phi(a) = \bra \phi \rho(a) \ket \phi$
    and $\psi(a) = \bra \psi \rho(a) \ket \psi$ for all~$a \in \calD$,
    where $\End(\CC^n) = \calR$ and $\rho: \calD \to B(\CC^n \otimes V)$ is a $*$-representation.
    By writing $\ket \phi$ and $\ket \psi$ using a basis of~$\CC^n$,
    we find a finite dimensional subspace~$W \le V$ such that $\ket \phi, \ket \psi \in \CC^n \otimes W$.
    The uniqueness of purifications up to local unitaries for the finite dimensional case
    (via singular value decomposition)
    gives a desired unitary~$u$ on~$\CC^n$.

    First, the finite dimensional algebra~$\calR$
    has a unique irreducible representation~\cite[\S1.4]{Arveson},
    and hence the GNS representation of~$\calD$ (with respect to $\psi$ and $\phi$)
    must factorize accordingly.
    Indeed, suppose that $\rho: \calR \otimes \calE \to B(H)$
    is a $*$-representation on a Hilbert space~$H$.
    We consider a subspace $V = \rho(\ket 1 \! \bra 1 \otimes \one_\calE) H \le H$
    where $\ket 1 \!\bra 1 \in \calR$ is a rank-$1$ projector on~$\CC^n$,
    and define a linear map
    \begin{equation}
    \tau : \CC^n \otimes V \ni \ket{j} \otimes \ket v \mapsto \rho\big(\ket j \! \bra 1 \otimes \one_\calE\big) \ket v \in H \, .
    \end{equation}
    It is routine to show that $\tau$ is an isometry.
    A formula
    $\ket v = \sum_{j=1}^n \rho\big(\ket{j}\!\bra{1}\otimes \one_\calE) \rho(\ket{1}\!\bra{j} \otimes \one_\calE \big) \ket{v}$
    shows that $\tau$ is surjective.
    Therefore, $\rho$ can be identified with $\iota \otimes \rho_\calE$
    where $\rho_\calE : \calE \to B(V)$ is a $*$-representation of~$\calE$
    and $\iota : \calR \xrightarrow{\cong} \End(\CC^n)$.

    Let $\ket{\tilde \psi} \in \CC^n \otimes V_\psi$ generate
    the GNS representation~$\iota \otimes \rho_\psi$ of~$\calR \otimes \calE$
    with respect to~$\psi$.
    Similarly, let $\ket{\tilde \phi} \in \CC^n \otimes V_\phi$
    generate the GNS representation $\iota \otimes \rho_\phi$ with respect to~$\phi$.
    Consider a linear map motivated by the desire for an intertwiner
    (as in the uniqueness argument for GNS representations~\cite[9.14]{Takesaki1}):
    for all~$b \in \calE$, define
    \begin{equation}
        \tilde \beta : W_\psi = (\one\otimes \rho_\psi(\calE)) \ket{\tilde \psi}
        \ni 
        (\one \otimes \rho_\psi(b)) \ket{\tilde \psi}
        \mapsto (\one \otimes \rho_\phi(b)) \ket{\tilde \phi}
        \in (\one \otimes \rho_\phi(\calE))\ket{\tilde \phi}
        = W_\phi \, .
    \end{equation}
    This is well defined 
    since any $b \in \calE$ that annihilates~$\ket{\tilde \psi}$ will
    also annihilate~$\ket{\tilde \phi}$ under the GNS representations
    where $\psi|_\calE = \phi|_\calE$.
    The map~$\tilde \beta$ is an isometry because $\psi|_\calE = \phi|_\calE$
    and is surjective onto~$W_\phi$.
    We extend $\tilde \beta$ to the entire~$\CC^n \otimes V_\psi$
    by extending it uniquely to the closure of~$W_\psi$, which we keep denoting by~$W_\psi$,
    and letting it act by zero on the orthogonal complement~$W_\psi^\perp$.
    By construction, we have
    $\tilde \beta (\one \otimes \rho_\psi(b)) = (\one \otimes \rho_\phi(b)) \tilde \beta$
    for all~$b \in \calE$
    as seen by inspecting the images of vectors in~$W_\psi \oplus W_\psi^\perp$.
    Express $\tilde \beta$ as a matrix of linear
    maps~$\tilde \beta_{ij} : \ket{j} \otimes V_\psi \to \ket{i} \otimes V_\phi$.
    For every choice of~$i,j$, we have 
    $\tilde \beta_{ij} (\one \otimes \rho_\psi(b))
    = (\one \otimes \rho_\phi(b)) \tilde \beta_{ij}$ for all~$b \in \calE$,
    and hence, by taking adjoint,
    $\tilde \beta_{ij}^\dagger (\one \otimes \rho_\phi(b))
    = (\one \otimes \rho_\psi(b)) \tilde \beta_{ij}^\dagger$ for all~$b \in \calE$.
    Multiplying by~$\tilde \beta_{ij}$ on the left and right,
    we see that $\tilde \beta_{ij}^\dagger \tilde \beta_{ij}$ commutes with $\one \otimes \rho_\psi(b)$
    and $\tilde \beta_{ij} \tilde \beta_{ij}^\dagger$ commutes with $\one \otimes \rho_\phi(b)$
    for all~$b \in \calE$.
    Since $\tilde \beta \neq 0$, some $\tilde \beta_{ij}$ must be nonzero,
    which we identify with $\beta : V_\psi \to V_\phi$.
    Then, $\beta^\dagger \beta: V_\psi \to V_\psi$ commutes with $\rho_\psi(\calE)$
    and $\beta \beta^\dagger : V_\phi \to V_\phi$ commutes with $\rho_\phi(\calE)$.

    Since $\iota \otimes \rho_{\psi}$ and $\iota \otimes \rho_\phi$ are irreducible,
    both $\rho_{\psi}$ and $\rho_\phi$ must be irreducible
    and $\beta^\dagger \beta$ and $\beta \beta^\dagger$ must be a scalar multiple of the identity.
    After rescaling, we obtain an intertwiner between $\rho_\psi$ and $\rho_\phi$,
    and we arrive at a single representation~$\rho$
    and two vectors $\ket \psi, \ket \phi \in \CC^n \otimes V$.
    Their reduced density operators on~$V$ agree,
    since the corresponding normal states agree on~$\rho(\calE)$,
    which is weakly dense in~$B(V)$ by irreducibility;
    this is what the purification argument above requires.
\end{proof}

\begin{proposition-definition}
    \label{lem:string_operator_equivalence}
    QCAs $\alpha$ and $\beta$ on~$\calD$ are \textbf{equivalent}
    with respect to a state~$\psi$ on~$\calD$,
    written $\alpha \sim \beta$,
    if $\psi \circ \alpha$ and $\psi \circ \beta$ differ by
    a finitely supported unitary,
    \emph{i.e.},
    there is a unitary~$U \in \calD$
    such that $(\psi \circ \alpha \circ \beta^{-1})(x) = \psi(UxU^\dagger)$ for all~$x \in \calD$.
    This is an equivalence relation.
\end{proposition-definition}

\begin{proof}
    Reflexivity ($\alpha \sim \alpha$)
    and transitivity ($\alpha\sim \beta$ and $\beta\sim \gamma$
    imply $\alpha \sim \gamma$)
    are easy to check.
    We check symmetry: assume that $\alpha \sim \beta$,
    so $\psi(\alpha \beta^{-1}(x)) = \psi(U x U^\dagger)$
    for all $x$.
    Then we have
    \begin{equation}
        \psi(x) = \psi(\alpha\beta^{-1}\beta\alpha^{-1}(x))
        = \psi(U\beta \alpha^{-1}(x)U^\dagger)
        = \psi(\beta \alpha^{-1}(\gamma(U)x \gamma(U^\dagger))),
    \end{equation}
    where $\gamma = \alpha\beta^{-1}$.
    So if $y = \gamma(U) x \gamma(U^\dagger)$,
    we have $\psi(\beta\alpha^{-1}(y))
    =\psi(\gamma(U^\dagger)y\gamma(U))$.
    Since $\gamma(U^\dagger)$ is a finitely supported unitary,
    this implies that $\beta\sim \alpha$.
\end{proof}

\subsection{Topological spin}

\newcommand{\hopT}{\mathfrak{T}}

\begin{definition}
    \label{def:string_operator}
    A \textbf{(semi-infinite) string operator} for a state~$\psi$ on~$\calD$ is a
    finite-depth unitary circuit $\hopT$ with two length scales~$\ell_\hopT,\ell'_\hopT < \infty$ 
    such that:
    \begin{itemize}
        \item [(i)] $\hopT$ is supported on a 
        1d strip of width~$\ell_\hopT$ starting from the origin extending
        out to infinity;
        \item[(ii)] $\hopT$ is invisible
        on every ball not intersecting the ball of radius~$\ell'_\hopT$ centered at the origin;
        \item[(iii)] $\hopT$ is \emph{not} equivalent to the identity with respect to~$\psi$,
        \emph{i.e.}, there is \emph{no} finitely-supported
        unitary $U \in \calD$ such that
        $\psi(Ux U^\dagger) = \psi(\hopT x \hopT^\dagger)$ for all $x \in \calD$.
    \end{itemize}
    Usually, we will not display the constants $\ell_\hopT,\ell'_\hopT$ explicitly;
    they will be inferred from the context.
\end{definition}

The unitary circuit $\hopT$ can be thought of as transporting 
an excitation from the origin out to infinity.
Condition~(iii) ensures that the string operator
creates a nontrivial topological excitation at its endpoint,
which excludes the vacuum from the set of anyons.
We make this choice so that the three-fermion
model $H_{3F}$ has three fermions and no other particles
(see \ref{lem:H3F_has_3_fermions}).
If we omit condition~(iii), we would have to
say that $H_{3F}$ has three fermions and one boson,
where the boson corresponds
to the identity string operator.

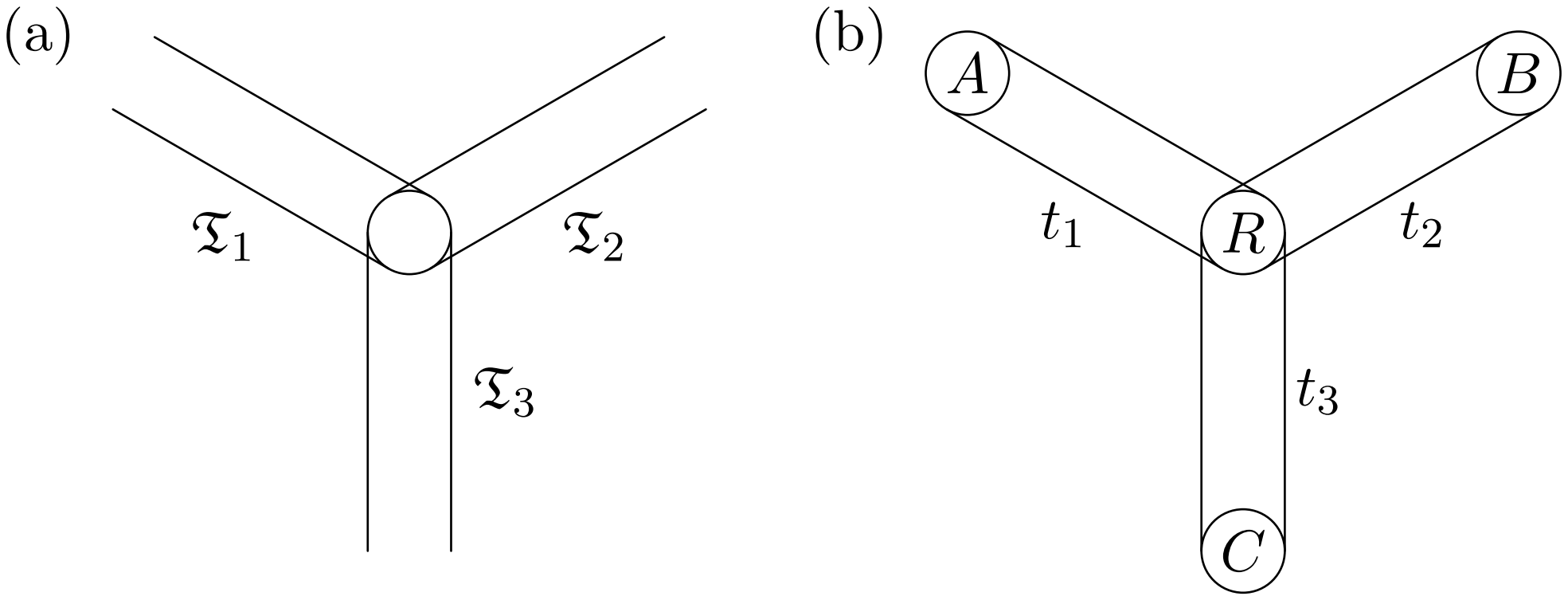
\begin{figure}
    \centering
    \begingroup
        \resizebox{0.8\linewidth}{!}{\begin{tikzpicture}[thick,line cap=round,
                    every node/.append style={scale=2}]

  \def\rad{0.55}                 
  \newcommand{\strip}[3]{%
    \draw[shift={#1},rotate=#2] (0, \rad) -- (#3, \rad)
                                (0,-\rad) -- (#3,-\rad);}

\begin{scope}
  \strip{(0,0)}{150}{4.2}
  \strip{(0,0)}{30}{4.2}
  \strip{(0,0)}{270}{4.2}
  \draw (0,0) circle (\rad);

  \node at (-2.45,-0.05) {$\mathfrak{T}_1$};
  \node at ( 2.45,-0.05) {$\mathfrak{T}_2$};
  \node at ( 1.27,-2.10) {$\mathfrak{T}_3$};

  \node[anchor=base] at (-4.90,2.40) {(a)};
\end{scope}

\begin{scope}[xshift=11.0cm]
  \strip{(0,0)}{150}{4.2}
  \strip{(0,0)}{30}{4.2}
  \strip{(0,0)}{270}{4.2}

  \draw (0,0)      circle (\rad) node {$R$};
  \draw (150:4.2)  circle (\rad) node {$A$};
  \draw ( 30:4.2)  circle (\rad) node {$B$};
  \draw (270:4.2)  circle (\rad) node {$C$};

  \node at (-2.37, 0.10) {$t_1$};
  \node at ( 2.37, 0.10) {$t_2$};
  \node at ( 1.00,-2.10) {$t_3$};

  \node[anchor=base] at (-5.20,2.40) {(b)};
\end{scope}

\end{tikzpicture}}
    \endgroup
    \caption{(a) String operators and (b) T-junction process.}
    \label{fig:T_junction}
\end{figure}

\begin{definition}
    A \textbf{T-junction process} is a triple
    $(\hopT_1, \hopT_2, \hopT_3)$
    of string operators, emanating from the origin
    in distinct directions that are chosen once and for all,
    such that $\hopT_i \hopT_j^\dagger$
    is invisible everywhere for all $i,j$.
    (For $\dd > 2$ this means that we choose a two-dimensional plane once and for all,
    on which the origin and $A,B,C$ are placed.)
    Let $(t_1, t_2, t_3)$ be truncations of 
    $(\hopT_1, \hopT_2, \hopT_3)$
    far away from the origin at points $A$, $B$, $C$
    shown on the right in \autoref{fig:T_junction}.
    The output of the T-junction
    process, called \textbf{topological spin}, 
    is defined to be~\cite{LevinWen2003Fermions}
    \begin{equation}
        T(\hopT_1, \hopT_2, \hopT_3) =
        \omega(t_1 t_2^\dagger t_3 t_1^\dagger t_2 t_3^\dagger).
    \end{equation}
    If $T(\hopT_1, \hopT_2, \hopT_3) = 1$,
    we say that the T-junction process yields
    a \textbf{boson}.
    If $T(\hopT_1, \hopT_2, \hopT_3) = -1$
    we say that the T-junction process yields
    a \textbf{fermion}.
\end{definition}

\begin{lemma}
    \label{lem:T_junction_well_defined}
    The output of a T-junction process is well defined;
    $T(\hopT_1, \hopT_2, \hopT_3)$ does not depend
    on the choice of truncations $t_1$, $t_2$, $t_3$.
\end{lemma}

\begin{proof}
    The crucial fact is that the operator $u = t_1 t_2^\dagger t_3 t_1^\dagger t_2 t_3^\dagger$
    is supported near the origin,
    so any modification to the truncation of the string operators
    does not even show up in~$u$.
    
    In more detail, suppose we chose a different truncation point
    $A'$ instead of $A$. Then the T-junction process
    would involve a truncation $t_1' = t_1 U_1$,
    where $U_1$ is supported on a strip
    between $A$ and $A'$.
    Then $U_1$ commutes with $t_2$ and $t_3$, so 
    $ \omega(t_1't_2^\dagger t_3t_1'^\dagger t_2t_3^\dagger)
        = \omega(t_1 U_1 t_2^\dagger t_3 U_1^\dagger t_1^\dagger  t_2t_3^\dagger)
        = \omega(t_1t_2^\dagger t_3t_1^\dagger t_2t_3^\dagger)
    $.
    Similar arguments show that the choices
    $B$ and $C$ do not affect the output of the
    T-junction process.
\end{proof}

\begin{definition}
    A state $\psi$ on~$\calD$
    is said to be \textbf{homogeneous}
    if there is a finite length scale $\ell_H > 0$
    such that the following holds
    for every bounded convex region~$R$:
    if a finitely supported unitary $U$
    is invisible on every ball not intersecting $R$ with respect to~$\psi$,
    then $U$ can be written as $U = W U_R$,
    where a unitary $W$ is invisible everywhere
    and $U_R$ is supported on~$R^{+\ell_H}$.
    We say that an LTQO Hamiltonian is homogeneous if its unique ground state is homogeneous.
\end{definition}

\begin{remark}
    The homogeneity of~$\omega$ (the ground state of an LTQO Hamiltonian)
    is our abstract condition to rule out any gapped domain walls.
    Suppose $U$ creates some excitation in a convex region~$R$,
    where the support of~$U$ is much larger than~$R$.
    Since $U$ is finitely supported,
    the excitation should be topologically trivial,
    and hence be annihilated by acting near it.
    The unitary $U_R$ is meant to be the annihilation operator,
    and the remainder~$W$ should be a stabilizer of the ground state.
    If there is a gapped domain wall,
    from which we can draw some topologically nontrivial excitation,
    then it would be impossible to annihilate the excitation just by acting near it,
    but the operator that has dragged the excitation out from the domain wall
    would be invisible.
    Then,
    a T-junction process can involve wall-sourced nontrivial excitations,
    and the output of the T-junction process would be ill defined.
    This homogeneity condition in the same spirit previously appeared in~\cite{Bravyi_2013} 
    to design a universal decoding algorithm for lattice quantum codes
    and in~\cite{aasen2023measurementquantumcellularautomata}
    to define an index of certain Floquet dynamics.
\end{remark}

\begin{lemma}
    \label{lem:change_one_hop}
    Suppose the string operator triples
    $(\hopT_1, \hopT_2, \hopT_3)$,
    $(\hopT_1', \hopT_2, \hopT_3)$,
    $(\hopT_1, \hopT_2', \hopT_3)$,
    and $(\hopT_1, \hopT_2, \hopT_3')$
    are all valid T-junction processes
    on a homogeneous LTQO Hamiltonian system.
    Then
    $T(\hopT_1, \hopT_2, \hopT_3)
    =T(\hopT_1', \hopT_2, \hopT_3)
    =T(\hopT_1, \hopT_2', \hopT_3)
    =T(\hopT_1, \hopT_2, \hopT_3')$.
\end{lemma}

\begin{proof}
    First we show that
    $T(\hopT_1, \hopT_2, \hopT_3)=
    T(\hopT_1', \hopT_2, \hopT_3)$.
    By the definition of a T-junction process,
    $\hopT_1\hopT_2^\dagger$
    and $\hopT_1'\hopT_2^\dagger$
    are both invisible everywhere,
    so $\hopT_1'\hopT_1^\dagger$
    must also be invisible everywhere.
    When we truncate them to obtain $t_1$ and $t_1'$,
    we obtain a unitary $U = t_1't_1^\dagger$
    supported on the line between $A$ and the origin
    that is invisible on any ball not intersecting $A$.
    By homogeneity, there is a decomposition
    $U = WU_A$, where $U_A$ is supported on $A^{+\ell_H}$
    and $W$ is invisible everywhere.
    We need to show that
    \begin{equation}
        \omega(t_1t_2^\dagger t_3t_1^\dagger t_2t_3^\dagger)
        = \omega(WU_A t_1 t_2^\dagger t_3 t_1^\dagger 
        U_A^\dagger W^\dagger t_2t_3^\dagger).
    \end{equation}
    Let $S \supseteq \Supp(W)^{+2r}$ be a convex region
    and consider the projector
    $\Pi^S$ as in \ref{not:Pi}.
    Then by~\ref{lem:pull_out_projector}
    and~\ref{lem:local_invisible_operator_eq},
    we can pull out projectors
    and push them through invisible operators:
    \begin{equation}
        \omega(W O W^\dagger t_2t_3^\dagger)
        = \omega(\Pi^{S^+}W O W^\dagger t_2
        t_3^\dagger \Pi^{S^{++}})
        = \omega(\Pi^{S^+}W \Pi^S O \Pi^S W^\dagger \Pi^{S^+}
        t_2t_3^\dagger \Pi^{S^{++}})
    \end{equation}
    since $t_2t_3^\dagger$ is invisible on $S^{++}$,
    the strip between $A$ and the origin.
    By \ref{lem:Knill_Laflamme}, there is a constant
    $c \in \CC$ such that $\Pi^{S^+}W \Pi^S = c \Pi^{S^+}$
    and $\Pi^{S}W^\dagger \Pi^{S^+} = c^* \Pi^{S^+}$.
    These constants must cancel out:
    $1 = \omega(\one) = \omega(W W^\dagger)
    = \omega(\Pi^{S^+}W \Pi^S \Pi^S W^\dagger \Pi^{S^+})
    = \omega(c^*\Pi^{S^+}c\Pi^{S^+}) = c^*c$.
    Reabsorbing the projectors into the state $\omega$,
    we conclude that $\omega(WU_At_1t_2^\dagger t_3t_1^\dagger U_A^\dagger W^\dagger t_2t_3^\dagger)
    = \omega(U_At_1t_2^\dagger t_3t_1^\dagger U_A^\dagger t_2t_3^\dagger)$.
    Finally, since $U_A$ is supported on $A$,
    it commutes with $t_2t_3^\dagger$,
    so
    \begin{equation}
        \omega(U_At_1t_2^\dagger t_3t_1^\dagger U_A^\dagger t_2t_3^\dagger)
        = \omega(U_At_1t_2^\dagger t_3t_1^\dagger t_2t_3^\dagger U_A^\dagger)
        = \omega(t_1t_2^\dagger t_3t_1^\dagger t_2t_3^\dagger),
    \end{equation}
    since $t_1t_2^\dagger t_3t_1^\dagger t_2t_3^\dagger$
    is supported at the origin.
    The proof that $T(\hopT_1, \hopT_2, \hopT_3)
    = T(\hopT_1, \hopT_2, \hopT_3')$ proceeds similarly.

    It remains to show that $T(\hopT_1, \hopT_2, \hopT_3)
    = T(\hopT_1, \hopT_2', \hopT_3)$.
    Let $B$ and $B'$ be two possible truncation points
    for $\hopT_2$ and $\hopT_2'$,
    where $B$ is between the origin and $B'$.
    Let the truncated operators be $t_{2,B}$, $t_{2,B'}$
    and $t_{2,B}'$, $t_{2,B'}'$.
    As above, homogeneity gives a decomposition
    $t_{2,B}'t_{2,B}^\dagger = U_BW$,
    where $U_B$ is supported on $B^{+\ell_H}$ and $W$
    is invisible everywhere.
    (The order of $U_B$ and $W$ can be flipped
    by applying homogeneity to the inverse
    $t_{2,B}(t_{2,B}')^\dagger$.)
    Note that $W$ is supported on the strip between
    the origin and $B$.
    Using this $W$, we can write
    $t_{2,B}'t_{2,B'}^\dagger = U_{B,B'}W$,
    where $U_{B, B'} = U_B W t_{2,B}t_{2,B'}^\dagger W^\dagger$ is supported near the strip between
    $B$ and $B'$, because conjugation by~$W$,
    a product of truncated circuits and a unitary near~$B$,
    enlarges supports away from~$B$ only by a bounded amount.
    Now letting $S \supseteq \Supp(W)^{+2r}$ be a convex region,
    we have
    \begin{equation}
    \begin{aligned}
        &T(\hopT_1,\hopT_2',\hopT_3)\\
        &= \omega(t_1t_{2,B}'^\dagger t_3 t_1^\dagger t_{2,B}'t_3^\dagger) \\
        &= \omega(t_1 t_{2,B'}^\dagger W^\dagger U_{B,B'}^\dagger
        t_3t_1^\dagger U_{B,B'}Wt_{2,B'}t_3^\dagger) \\
        &= \omega(t_1 t_{2,B'}^\dagger W^\dagger
        t_3t_1^\dagger Wt_{2,B'}t_3^\dagger) & \text{($U_{B,B'}$ is away from $t_3 t_1^\dagger$)} \\
        &= \omega(\Pi^{S^{++}} t_1 t_{2,B'}^\dagger \Pi^{S^+}W^\dagger
        \Pi^S
        t_3t_1^\dagger \Pi^S W \Pi^{S^+} t_{2,B'}t_3^\dagger \Pi^{S^{++}}) &(S \supseteq \Supp(W)^{+2r}) \\
        &= \omega(t_1t_{2,B'}^\dagger t_3 t_1^\dagger t_{2,B'}t_3^\dagger)
        = T(\hopT_1, \hopT_2, \hopT_3).
    \end{aligned}
    \end{equation}
    In the second equality from the last,
    we have used \ref{lem:pull_out_projector}
    and \ref{lem:local_invisible_operator_eq}
    to pull out projectors
    to remove the $W$'s. We needed to introduce $B$ and $B'$
    in order for $t_{2,B'}t_3^\dagger$
    to be invisible on~$S$.
\end{proof}

\begin{corollary}
    \label{cor:T_junction_equiv}
    Let $(\hopT_1, \hopT_2, \hopT_3)$
    and $(\hopT_1', \hopT_2', \hopT_3')$
    define two T-junction processes
    on a homogeneous LTQO Hamiltonian system
    where $\hopT_i\sim \hopT_i'$ for $i = 1,2,3$.
    Then the two T-junction processes yield the same output.
\end{corollary}

\begin{proof}
    By the definition of the equivalence relation,
    there is a (finitely supported) unitary $U \in \calD$
    such that $\hopT_1'\hopT_1^\dagger U$
    is invisible everywhere.
    Conjugating through the finite-depth circuit $\hopT_1$,
    we obtain a finitely supported unitary $V \in \calD$ such that
    $\hopT_1'V\hopT_1^\dagger$ is
    invisible everywhere.
    It follows that
    $\hopT_1' V \hopT_i^\dagger = (\hopT_1' V \hopT_1^\dagger)(\hopT_1 \hopT_i^\dagger)$
    is invisible everywhere for any~$i$,
    and so are $\hopT_1 (\hopT'_i V)^\dagger$ and $\hopT'_i V \hopT_j^\dagger$ for any~$i,j$.
    This means that $
        (\hopT_1'V, \hopT_2'V, \hopT_3'V) ,
        (\hopT_1, \hopT_2'V, \hopT_3'V),
        (\hopT_1, \hopT_2, \hopT_3'V),
        (\hopT_1, \hopT_2, \hopT_3),
    $
    are all valid T-junction processes.
    (Note that the ``origin'' can be any bounded ball,
    so we can enlarge it to contain the $\Supp(V)$.
    We choose the truncation points $A$, $B$, $C$
    far outside.)
    Then by \ref{lem:change_one_hop} we have
    \begin{equation}
    \begin{aligned}
        T(\hopT_1', \hopT_2', \hopT_3')
        &= T(\hopT_1'V, \hopT_2'V, \hopT_3'V) \\
        &= T(\hopT_1, \hopT_2'V, \hopT_3'V)
        = T(\hopT_1, \hopT_2, \hopT_3'V)
        = T(\hopT_1, \hopT_2, \hopT_3)\, .
    \end{aligned}\qedhere
    \end{equation}
\end{proof}

In summary, we have:

\begin{theorem}
    \label{thm:topological_spin_definition}
    Let $\omega$ be a homogeneous ground state of an
    LTQO Hamiltonian.
    Associated with~$\omega$ is a multiset of \emph{topological spins},
    the outputs of T-junction processes for each
    equivalence class of string operators.
    This multiset does not depend on the particular
    choice of LTQO Hamiltonian whose ground state is $\omega$,
    and is invariant under deformations by any QCA
    $\omega \mapsto \omega \circ \alpha$.
\end{theorem}

\begin{proof}
    The definition of a string operator and T-junction
    process only depend on the state $\omega$
    with no reference to the underlying LTQO Hamiltonian.
    We have shown in~\ref{cor:T_junction_equiv}
    that the output of a T-junction process is well defined
    on the equivalence class of string operators.
    Hence the multiset of topological spins
    is the same for any LTQO Hamiltonian whose ground
    state is $\omega$.

    Under a deformation $\omega\mapsto\omega\circ\alpha$,
    conjugation by~$\alpha$ carries the LTQO Hamiltonian, homogeneity,
    string operators, their equivalences, and T-junction processes for~$\omega$
    to those for~$\omega\circ\alpha$ (with length scales enlarged by the spread of~$\alpha$)
    and preserves the outputs of T-junction processes,
    so the multiset of topological spins is unchanged.
\end{proof}

\section{Three-fermion Hamiltonian}
\label{sec:three-fermion}

The remaining sections will be dedicated to
proving \ref{thm:A_is_nontrivial}.
Throughout, $\calA \subset \Mat(\ZZ^2,2^4)$ denotes the specific invertible subalgebra
defined by \autoref{fig:algebra_generators} and $\calB$ its commutant.
We assume for contradiction that $\calA$,
and hence its commutant $\calB$ (\ref{lem:A_is_ISA}), is Brauer trivial.
Then there exists an isomorphism
\begin{equation}
    \psi: \calB \otimes \Mat(\ZZ^2,p')\to \Mat(\ZZ^2,q)
\end{equation}
such that $\psi$ and $\psi^{-1}$ have spread at most~$\ell$;
enlarging~$\ell$ if necessary, we assume $\ell\ge 10$.
Since $\calA$ and $\calB$ have a translation-invariant
set of generators (\ref{lem:A_is_ISA}),
we can choose~$p'$ and~$q$ to be
coarsely translation invariant
by the following result.

\begin{theorem}[\cite{paper1}]
    \label{thm:TranslationInvariantISAHasBoundedAncillas}
    Let $\calD$ be a Brauer trivial invertible subalgebra of
    $\Mat(\ZZ^2,d)$ with a translation-invariant set of generators.
    Then there exist local assignments $a$ and $b$
    that are translation invariant with respect to a finite index subgroup of~$\ZZ^2$
    such that
    $\calD \otimes \Mat(\ZZ^2,a)$ is
    bounded-spread isomorphic to $\Mat(\ZZ^2,b)$.
\end{theorem}

With this setup, we introduce some basic notation.
On each site $s\in \ZZ^2$, there are generalized Pauli
operators $X_s, Z_s\in \Mat(\{s\}, q(s))$
such that $X_sZ_s = \exp(2\pi \ii / q(s))Z_sX_s$.
Let $\ell_\calA \le 10$ be the spread of the
invertible subalgebra~$\calA$ (\ref{lem:A_is_ISA}):
for every $x\in \Mat(\ZZ^2, 2^4)$,
there is a decomposition
$x = \sum_i a_i b_i$ with $a_i\in \calA$ and
$b_i\in \calB$ supported on $\Supp(x)^{+\ell_\calA}$.

First, we construct a Hamiltonian realizing
three-fermion topological order inside $\calA$.
For a plaquette $P$, let $F_0^P$ and $F_1^P$ be 
the operators shown in \autoref{fig:hamiltonian_terms}.
These operators are contained in~$\calA$,
as is verified in the accompanying Mathematica script.
We define the commuting Hamiltonian
\begin{equation}
    H_0 = -\sum_{P} (F_0^P + F_1^P).
\end{equation}

\begin{lemma}
    \label{lem:H3F_LTQO_condition}
    The Hamiltonian $H_0$ satisfies the LTQO condition
    in $\calA$ with the locality parameter~$r_0 = 10$.
    In fact, the terms $F_0^P$ and $F_1^P$ may have arbitrary sign
    and the LTQO condition is still fulfilled.
\end{lemma}

\begin{proof}
    Conditions (i), (ii), and (iv) in \ref{def:LTQO} are clear.
    Condition (iii) follows from the same proof as
    \cite[Lemma 3.2]{nta3}.
    The arbitrariness in sign is allowed
    because no finite product of the terms
    is a scalar multiple of~$\one$.
    To verify condition (v),
    it suffices to note that no finite product of the terms
    is a scalar multiple of $\one$,
    so all terms in the expansion of $\Pi_f^I$
    are linearly independent.
\end{proof}

\noindent
We may add the preimage of the trivial Hamiltonian
$-\sum_s (Z_s+Z_s^\dagger)$ to $H_0$,
which yields a new Hamiltonian
\begin{equation}
    H_{3F} = H_0 - \sum_s \psi^{-1}(Z_s + Z_s^\dagger).
\end{equation}
This Hamiltonian acts on the combined system
$\calA\otimes\calB\otimes\Mat(\ZZ^2,p')$,
which is isomorphic by~\ref{lem:A_is_ISA} to
$\Mat(\ZZ^2, 2^4)\otimes \Mat(\ZZ^2,p')
= \Mat(\ZZ^2, 2^4p')$.

\begin{lemma}
    \label{lem:generalized_Pauli_basis}
    The multiplicative group (modulo phases) generated by 
    the Pauli operators in $\calA$ along with
    the operators
    $\{\psi^{-1}(Z_s), \psi^{-1}(X_s)\}_{s\in \ZZ^2}$
    is a generalized Pauli basis of $\Mat(\ZZ^2, 2^4p')$.
\end{lemma}

\begin{proof}
    This is clear since the generators are Paulis
    or the image of on-site generalized Paulis
    under a bounded spread isomorphism $\psi^{-1}$.
    The length scale $\ell_\mathsf{P}$ for the generalized
    Pauli basis is related to the spread of
    $\psi^{-1}$ and the spread of the invertible
    subalgebra $\calA$.
    A product $a\,\psi^{-1}(b)\ne\one$ of a Pauli $a\in\calA$ and a generalized Pauli $b\in\Mat(\ZZ^2,q)$ is traceless:
    if $a\ne\one$, conjugation by a Pauli in~$\calA$ anticommuting with~$a$
    (which exists since $\calA$ has trivial center by~\ref{lem:A_is_ISA}) flips its sign,
    and if $a=\one$, the trace restricted to $\psi^{-1}(\Mat(\ZZ^2,q))$ is the unique tracial state.
\end{proof}

\begin{lemma}
    \label{lem:H_3F_LTQO}
    The Hamiltonian $H_{3F}$ satisfies the LTQO condition
    in $\Mat(\ZZ^2, 2^4p')$ with locality parameter
    $r = \ell_\calA + \max(r_0, 2\ell)$.
\end{lemma}

\begin{proof}
    Conditions (i), (ii), and (iv) in \ref{def:LTQO}
    are clear. For (iii), suppose $O$ commutes with
    all stabilizers, and $R\supseteq \Supp(O)$
    is a convex region. Using the decomposition
    $\Mat(\ZZ^2, 2^4p') = \calA\otimes \psi^{-1}
    (\Mat(\ZZ^2,q))$,
    we can write $O = \sum_i a_i\otimes b_i$
    with $\{a_i\}$ and $\{b_i\}$ linearly independent
    and supported on $R^{+\ell_\calA}$.
    Now each $a_i$ commutes with all terms in~$H_0$,
    so as $H_0$ is an LTQO Hamiltonian in~$\calA$,
    $a_i$ is generated by terms of $H_0$ supported on
    $R^{+\ell_\calA+r_0}$.
    Each~$b_i$ commutes with all~$\psi^{-1}(Z_s)$,
    and hence is generated by~$\psi^{-1}(Z_s)$
    supported on
    $\Supp(b_i)^{+2\ell} \subseteq R^{+\ell_\calA+2\ell}$.
    This proves condition~(iii).
    Condition~(v) again follows from the fact that
    no finite product of stabilizers is a scalar
    multiple of $\one$, and that all such
    products are linearly independent.
\end{proof}

The goal of this section is to verify that $H_{3F}$ has three fermions,
\emph{i.e.},~the multiset of all topological spins
for~$H_{3F}$ is $[-1, -1, -1]$ exactly.
We will use the following facts about the model:
\begin{itemize}
    \item[(Fact i)] The product of all $F_0^P$'s or $F_1^P$'s
    in a region $R$ produces a loop-like operator
    supported near the perimeter $\gamma$ of $R$.
    We will denote these loop-like operators
    $F_0^\gamma$ and $F_1^\gamma$.
    \item[(Fact ii)] There is a length scale $w > 0$ such that
    the following holds:
    if $\gamma$ is a loop around
    a convex region $R$, then any stabilizer supported on
    $\ZZ^2\setminus R^{+w}$ is the product of
    $\one$, $F_0^\gamma$, $F_1^\gamma$, or
    $F_0^\gamma F_1^\gamma$ and individual stabilizers
    supported on $\ZZ^2\setminus R$.
\end{itemize}
These can be verified from~\autoref{fig:hamiltonian_terms}
by noticing that the operators are product of small $Z$-loops and dual $X$-loops.
Note that the stabilizers of $H_{3F}$ are generalized Pauli,
so we may apply \ref{lem:unique_reduced_density_mat}.
Here and below, $\omega$ denotes the unique ground state of~$H_{3F}$.

\newcommand{\hopP}{\mathfrak{P}}

\begin{lemma}
    \label{lem:H0_homogeneous}
    The LTQO Hamiltonian $H_{3F}$ in $\Mat(\ZZ^2, 2^4 p')$
    is homogeneous.
\end{lemma}

\begin{figure}
    \centering
    \begingroup
        \resizebox{0.9\textwidth}{!}{
\definecolor{sketchcyan}{RGB}{108,232,245}

\begin{tikzpicture}[thick,line cap=round,line join=round,
                    every node/.append style={scale=1.5}]

\begin{scope}
  \draw[orange,dashed,rotate=8] (0,0) ellipse (3.7 and 2.6);
  \node[orange] at (-3.8,-1.5) {$\Gamma$};

  \filldraw[fill=gray!12] plot[smooth cycle,tension=0.8]
    coordinates {(-2.45,0.15) (-1.95,1.20) (-0.55,1.72) (1.05,1.55)
                 (2.25,0.75) (2.42,-0.35) (1.65,-1.15) (0.45,-0.95)
                 (-0.70,-1.40) (-1.95,-1.20)};
  \node at (1.15,0.16) {$U$};

  \draw[red,dashed] (-0.95,-0.20) circle (0.95);
  \node[red,above=0pt] at (-0.95,0.75) {$\gamma$};
  \filldraw[fill=gray!35] (-0.88,-0.32) circle (0.55) node[black] {$R$};

  \node[anchor=base] at (-4.0,2.6) {(a)};
\end{scope}

\begin{scope}[xshift=8.8cm]
  \def\ylo{0}      \def\yhi{0.85}                  
  \def\cRx{3.75}    \def\cRy{0.425}  \def\cRr{0.425}  
  \def\boxbot{-1.375} \def\boxtop{2.225}           
  \def\xQ{0} \def\xP{2.1} \def\xright{5.4}

  \fill[sketchcyan] (\xQ,\boxbot) rectangle (\xP,\boxtop);
  \fill[orange!35] (\xP,\boxbot) rectangle (\xright,\boxtop);

  \draw[red,dashed] (\xQ,\boxbot) rectangle (\xP,\boxtop);
  \draw[red,dashed] (\xP,\boxbot) -- (\xright,\boxbot)
                                 -- (\xright,\boxtop) -- (\xP,\boxtop);
  \node[red] at (1.05,1.85) {$\gamma'$};
  \node[red] at (\xright,2.55) {$\gamma$};

  \draw (-3.2,\yhi) -- (\cRx,\yhi);
  \draw (-3.2,\ylo) -- (\cRx,\ylo);
  \node at (-3.0,-0.35) {$\mathfrak{T}$};

  \fill (\xQ,0.5*\ylo+0.5*\yhi) circle (0.075);
  \fill (\xP,0.5*\ylo+0.5*\yhi) circle (0.075);
  \node[left=2pt] at (\xQ,0.5*\ylo+0.5*\yhi) {$Q$};
  \node[left=2pt] at (\xP,0.5*\ylo+0.5*\yhi) {$P$};

  \draw (\cRx,\cRy) circle (\cRr) node {$R$};

  \draw[red,decorate,decoration={calligraphic brace,amplitude=8pt,mirror},
        pen colour=red]
        (\xQ,-1.625) -- (\xright,-1.625);
  \node[red] at (2.7,-2.2) {$\Gamma$};

  \node[anchor=base] at (-3.6,2.6) {(b)};
\end{scope}

\end{tikzpicture}}
    \endgroup
    \caption{(a) Proof of \ref{lem:H0_homogeneous}.
    (b) Proof of \ref{lem:pauli_strings_pm1}.}
    \label{fig:3F_sketch}
\end{figure}
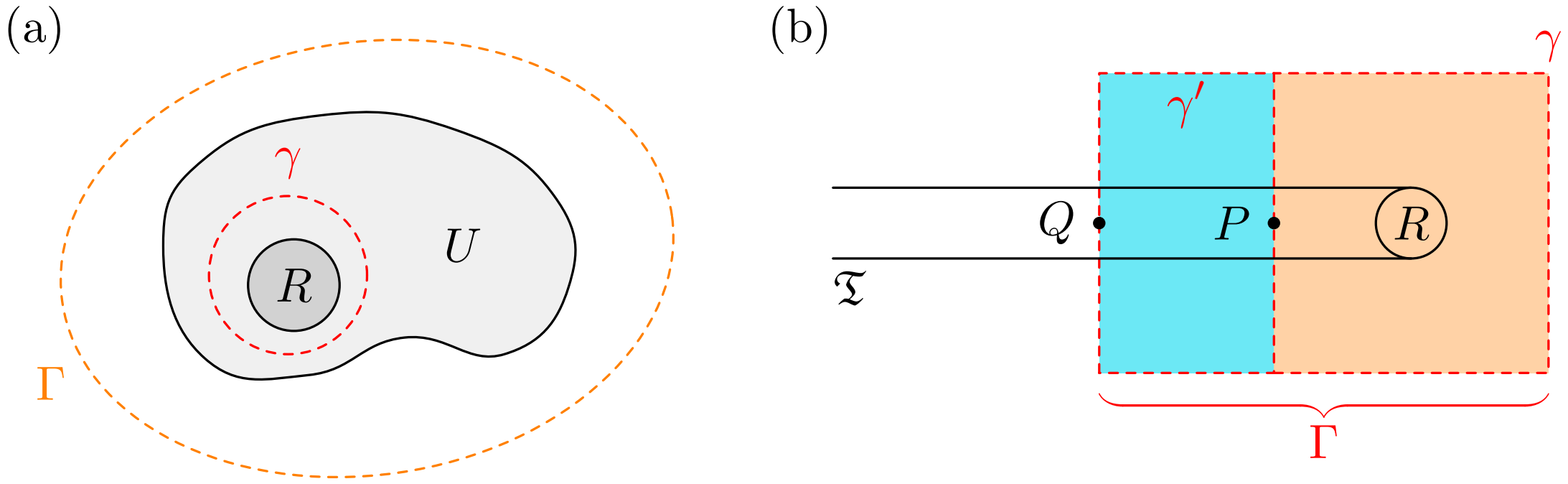

\begin{proof}
    We will show homogeneity with length scale
    $\ell_H = 2r + w + \ell_{\mathsf{P}}$.
    Let $U$ be a finitely supported unitary operator that is
    invisible on any ball not intersecting a convex region~$R$.
    Our goal is to find a decomposition $U = WU_R$,
    where $W$ is invisible everywhere
    and $U_R$ is supported on $R^{+\ell_H}$.

    We claim that $U$ is invisible on
    $\ZZ^2\setminus R^{+\ell_H}$.
    Let $\gamma$ be any loop around $R^{+r}$,
    as shown in red in \autoref{fig:3F_sketch}(a);
    we first show that
    $\omega(UF_0^\gamma U^\dagger)
    = \omega(UF_1^\gamma U^\dagger)
    = \omega(UF_0^\gamma F_1^\gamma U^\dagger)=+1$.
    Let $\Gamma$ be a large loop around the
    entire support of $U$, as shown in orange
    in \autoref{fig:3F_sketch}(a).
    (This is where we require $U$ to have finite support.)
    Then $F_0^\gamma F_0^\Gamma$ is a product of
    stabilizers in an annulus between $\gamma$ and $\Gamma$.
    Each of these stabilizers is supported on a ball where
    $U$ is invisible, so by
    \ref{lem:bring_stabilizer_in_locally_inv_region},
    $\omega(U F_0^\gamma U^\dagger)
    = \omega(U F_0^\Gamma U^\dagger)$.
    But $F_0^\Gamma$ has disjoint support from $U$,
    so this equals $+1$.
    The same argument applies for $F_1^\gamma$
    and $F_0^\gamma F_1^\gamma$.
    
    Now any stabilizer $A$ supported on $\ZZ^2\setminus R^{+r+w}$
    is the product of $\one$, $F_0^\gamma$, $F_1^\gamma$,
    or $F_0^\gamma F_1^\gamma$ and some set of stabilizers (Fact ii),
    each of which is supported on a ball where
    $U$ is invisible.
    Applying \ref{lem:bring_stabilizer_in_locally_inv_region}
    again, we see that $\omega(UAU^\dagger) = +1$
    for any stabilizer $A$ supported on $\ZZ^2\setminus R^{+r+w}$.
    By \ref{lem:unique_reduced_density_mat},
    this implies that $\omega(UxU^\dagger) = \omega(x)$
    for any $x$ supported on $\ZZ^2\setminus R^{+2r+w+\ell_\mathsf{P}} = \ZZ^2\setminus R^{+\ell_H}$, {\it i.e.},~$U$
    is invisible on $\ZZ^2\setminus R^{+\ell_H}$.
    
    Finally, by \ref{lem:fill_hole_with_unitary},
    we obtain $U_R$ supported on $R^{+\ell_H}$ such that
    $\omega(UxU^\dagger) = \omega(U_RxU_R^\dagger)$
    for all $x$.
    Thus $W = UU_R^\dagger$ is invisible everywhere.
\end{proof}

\begin{lemma}
    \label{lem:pauli_strings_pm1}
    Let $\hopT$ be any string operator for the LTQO
    Hamiltonian $H_{3F}$, and let $\gamma$ be a loop
    around the origin.
    Then, both $\omega(\hopT F_0^\gamma \hopT^\dagger)$
    and $\omega(\hopT F_1^\gamma \hopT^\dagger)$
    are valued in $\{-1,1\}$,
    and
    $\omega(\hopT F_0^\gamma F_1^\gamma \hopT^\dagger)
    = \omega(\hopT F_0^\gamma \hopT^\dagger)
    \omega(\hopT F_1^\gamma \hopT^\dagger)$.
\end{lemma}

\begin{proof}
    Suppose $\gamma$ encloses region $A$,
    shown in orange in \autoref{fig:3F_sketch}(b).
    Let $B$ (shown in blue) be a wide adjacent region
    such that the boundary of $A\cup B$
    is a larger loop $\Gamma$ around $R$.
    Let $\gamma'$ be the boundary of $B$.
    
    Since $F_0^\gamma$ is a stabilizer,
    $\omega(x) = \omega(xF_0^\gamma)$ for any operator $x$.
    In particular, we have
    $\omega(\hopT F_0^\gamma \hopT^\dagger)
    = \omega(\hopT F_0^\gamma \hopT^\dagger F_0^\gamma)$.
    Now $\hopT F_0^\gamma \hopT^\dagger F_0^\gamma$
    is a local operator supported near $P$, the point where
    $\hopT$ intersects the loop $\gamma$;
    let $O_P = \hopT F_0^\gamma \hopT^\dagger F_0^\gamma$.
    By the same argument, we have
    $\omega(\hopT F_0^\Gamma \hopT^\dagger) = \omega(O_Q)$,
    where $O_Q = \hopT F_0^\Gamma \hopT^\dagger F_0^\Gamma$
    is supported near $Q$, where $\Gamma$ meets~$\hopT$.
    By~(Fact i), we see that $O_P O_Q = \hopT F_0^{\gamma'} \hopT^\dagger F_0^{\gamma'}$.
    Now for $B$ wide enough, 
    \ref{lem:disjoint_operators_factorize} gives
    \begin{equation}
    \begin{aligned}
        \omega(\hopT F_0^\gamma \hopT^\dagger)
        \omega(\hopT F_0^\Gamma \hopT^\dagger)
        &= \omega(O_P)\omega(O_Q) = \omega(O_PO_Q) \\
        &= \omega(\hopT F_0^{\gamma'}\hopT^\dagger F_0^{\gamma'})
        = \omega(\hopT F_0^{\gamma'}\hopT^\dagger) = +1,
    \end{aligned}
    \end{equation}
    since $\hopT$ is invisible on the blue region.
    Furthermore, by \ref{lem:bring_stabilizer_in_locally_inv_region}
    we have $\omega(\hopT F_0^\gamma \hopT^\dagger)
    = \omega(\hopT F_0^\Gamma \hopT^\dagger)$
    so $\omega(\hopT F_0^\gamma \hopT^\dagger)^2 = 1$.\footnote{%
        This line of argument can be adapted to other abelian anyon models
        that admit LTQO Hamiltonians consisting of generalized Pauli terms.
        We end up in~$\pm 1$ because the loops do not have orientation,
        which originates from the fact that $F_0^P, F_1^P$ square to~$\one$.
    }
    Hence $\omega(\hopT F_0^\gamma \hopT^\dagger)\in \{\pm 1\}$.
    The same argument applies for
    $\omega(\hopT F_1^\gamma \hopT^\dagger)$.
    Finally, $\omega(\hopT F_0^\gamma F_1^\gamma \hopT^\dagger)
    = \omega(\hopT F_0^\gamma \hopT^\dagger)
    \omega(\hopT F_1^\gamma \hopT^\dagger)$
    follows from \ref{lem:unitary_operator_factorize}.
\end{proof}

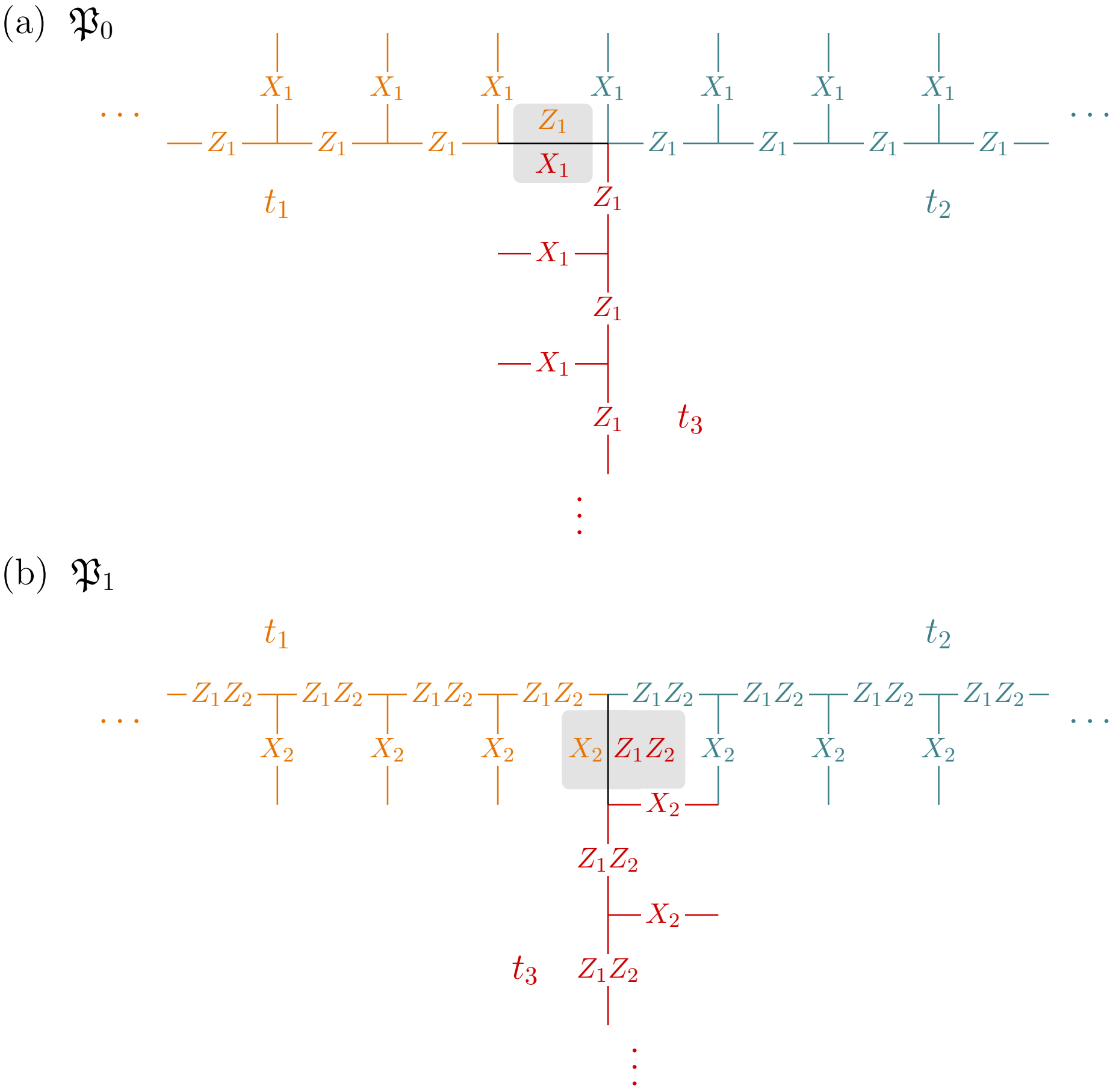
\begin{figure}
    \centering
    \begingroup
        \resizebox{0.8\linewidth}{!}{
%
\newcommand{\vc}[4]{\draw[cedge,#1] (#2,{#3-0.5}) -- (#2,{#3+0.5});
                    \node[op,text=#1] at (#2,#3) {#4};}
\newcommand{\hc}[4]{\draw[cedge,#1] ({#2-0.5},#3) -- ({#2+0.5},#3);
                    \node[op,text=#1] at (#2,#3) {#4};}

\definecolor{sketchcyan}{RGB}{108,232,245}
\colorlet{rayone}{orange!90!black}
\colorlet{raytwo}{sketchcyan!55!black}
\colorlet{raythree}{red!80!black}

\begin{tikzpicture}[scale=1.5,
    op/.style={fill=white, inner sep=1.5pt},
    cedge/.style={semithick},
    sop/.style={fill=white, inner sep=1pt},
    sharedbg/.style={fill=gray!22, rounded corners=3pt},
    ray/.style={font=\Large}]

    \begin{scope}
        \node[anchor=base west, font=\Large] at (-5.6,1.0) {(a)\; $\mathfrak{P}_0$};

        \fill[sharedbg] (-0.86,-0.36) rectangle (-0.14,0.36);

        \hc{rayone}{-1.5}{0}{$Z_1$}
        \hc{rayone}{-2.5}{0}{$Z_1$}
        \hc{rayone}{-3.5}{0}{$Z_1$}
        \vc{rayone}{-1}{0.5}{$X_1$}
        \vc{rayone}{-2}{0.5}{$X_1$}
        \vc{rayone}{-3}{0.5}{$X_1$}
        \node[font=\Large,text=rayone] at (-4.4,0.25) {$\cdots$};
        \node[ray,text=rayone] at (-3.0,-0.55) {$t_1$};

        \hc{raytwo}{0.5}{0}{$Z_1$}
        \hc{raytwo}{1.5}{0}{$Z_1$}
        \hc{raytwo}{2.5}{0}{$Z_1$}
        \hc{raytwo}{3.5}{0}{$Z_1$}
        \vc{raytwo}{0}{0.5}{$X_1$}
        \vc{raytwo}{1}{0.5}{$X_1$}
        \vc{raytwo}{2}{0.5}{$X_1$}
        \vc{raytwo}{3}{0.5}{$X_1$}
        \node[font=\Large,text=raytwo] at (4.4,0.25) {$\cdots$};
        \node[ray,text=raytwo] at (3.0,-0.55) {$t_2$};

        \vc{raythree}{0}{-0.5}{$Z_1$}
        \vc{raythree}{0}{-1.5}{$Z_1$}
        \vc{raythree}{0}{-2.5}{$Z_1$}
        \hc{raythree}{-0.5}{-1}{$X_1$}
        \hc{raythree}{-0.5}{-2}{$X_1$}
        \node[font=\Large, rotate=90, text=raythree] at (-0.25,-3.35) {$\cdots$};
        \node[ray,text=raythree] at (0.75,-2.5) {$t_3$};

        \draw[cedge,black] (-1,0) -- (0,0);
        \node[sop,fill=gray!22,text=rayone]   at (-0.5, 0.2) {$Z_1$};
        \node[sop,fill=gray!22,text=raythree] at (-0.5,-0.2) {$X_1$};
    \end{scope}

    \begin{scope}[shift={(0,-5)}]
        \node[anchor=base west, font=\Large] at (-5.6,1.0) {(b)\; $\mathfrak{P}_1$};

        \fill[sharedbg] (-0.42,-0.86) rectangle (0.70,-0.14);

        \hc{rayone}{-0.5}{0}{$Z_1Z_2$}
        \hc{rayone}{-1.5}{0}{$Z_1Z_2$}
        \hc{rayone}{-2.5}{0}{$Z_1Z_2$}
        \hc{rayone}{-3.5}{0}{$Z_1Z_2$}
        \vc{rayone}{-1}{-0.5}{$X_2$}
        \vc{rayone}{-2}{-0.5}{$X_2$}
        \vc{rayone}{-3}{-0.5}{$X_2$}
        \node[font=\Large,text=rayone] at (-4.4,-0.25) {$\cdots$};
        \node[ray,text=rayone] at (-3.0,0.55) {$t_1$};

        \hc{raytwo}{0.5}{0}{$Z_1Z_2$}
        \hc{raytwo}{1.5}{0}{$Z_1Z_2$}
        \hc{raytwo}{2.5}{0}{$Z_1Z_2$}
        \hc{raytwo}{3.5}{0}{$Z_1Z_2$}
        \vc{raytwo}{1}{-0.5}{$X_2$}
        \vc{raytwo}{2}{-0.5}{$X_2$}
        \vc{raytwo}{3}{-0.5}{$X_2$}
        \node[font=\Large,text=raytwo] at (4.4,-0.25) {$\cdots$};
        \node[ray,text=raytwo] at (3.0,0.55) {$t_2$};

        \vc{raythree}{0}{-1.5}{$Z_1Z_2$}
        \vc{raythree}{0}{-2.5}{$Z_1Z_2$}
        \hc{raythree}{0.5}{-1}{$X_2$}
        \hc{raythree}{0.5}{-2}{$X_2$}
        \node[font=\Large, rotate=90, text=raythree] at (0.25,-3.35) {$\cdots$};
        \node[ray,text=raythree] at (-0.75,-2.5) {$t_3$};

        \draw[cedge,black] (0,0) -- (0,-1);
        \node[sop,fill=gray!22,text=rayone]   at (-0.2,-0.5) {$X_2$};
        \node[sop,fill=gray!22,text=raythree] at ( 0.33,-0.5) {$Z_1Z_2$};
    \end{scope}

\end{tikzpicture}}
    \endgroup
    \caption{Truncations $t_1, t_2, t_3$ of the Pauli string operators
    (a)~$\hopP_0$ and (b)~$\hopP_1$ in the three directions of the T-junction process.
    The operators $t_1$ and $t_3$ anticommute on the
    shaded edge and nowhere else,
    and all other pairs commute,
    so the T-junction process yields~$-1$.}
    \label{fig:pauli_strings}
\end{figure}

Using (Fact i), the LTQO Hamiltonian $H_{3F}$
admits three natural Pauli string operators.
The product of $F_0^P$'s or $F_1^P$'s in a region
leaves a loop-like operator near the boundary;
truncating this loop leaves an operator
which is invisible on every ball except near the
truncation points.
Sending one truncation point to infinity,
we construct the semi-infinite string operators
$\hopP_0$ and $\hopP_1$ shown in \autoref{fig:pauli_strings}.
For a large loop $\gamma$ around the origin,
we have 
\begin{equation}
    \begin{aligned}
    \omega(\hopP F_0^\gamma \hopP^\dagger) &= \begin{cases*}
        1 & $\hopP = \hopP_0$ \\
        -1 & $\hopP = \hopP_1$ \\
        -1 & $\hopP = \hopP_0 \hopP_1$
    \end{cases*}, \\
    \omega(\hopP F_1^\gamma \hopP^\dagger) &= \begin{cases*}
        -1 & $\hopP = \hopP_0$ \\
        1 & $\hopP = \hopP_1$ \\
        -1 & $\hopP = \hopP_0 \hopP_1$
    \end{cases*}.
    \end{aligned}
\end{equation}
This implies that $\hopP_0$, $\hopP_1$, and
$\hopP_0\hopP_1$ are pairwise inequivalent.

\begin{lemma}
    \label{lem:all_hop_equiv_to_pauli}
    Any string operator $\hopT$ for $H_{3F}$
    is equivalent (see \ref{lem:string_operator_equivalence})
    to a Pauli string operator
    $\hopP\in \{\hopP_0, \hopP_1, \hopP_0\hopP_1\}$. 
\end{lemma}

\begin{proof}
    Let $R$ be a large ball centered at the origin,
    and let $\gamma$ be a loop around $R$.
    By \ref{lem:pauli_strings_pm1},
    the expectation values
    $\omega(\hopT F_0^\gamma \hopT^\dagger)$,
    $\omega(\hopT F_1^\gamma \hopT^\dagger)$,
    and $\omega(\hopT F_0^\gamma F_1^\gamma \hopT^\dagger)
    = \omega(\hopT F_0^\gamma \hopT^\dagger)
    \omega(\hopT F_1^\gamma \hopT^\dagger)$
    are all $\pm 1$.
    Any possible choice of these values (4 possible combinations)
    can be matched by a Pauli string operator
    $\hopP \in \{\one, \hopP_0, \hopP_1, \hopP_0\hopP_1\}$
    in the sense that $\omega(\hopT F_i^\gamma \hopT^\dagger)
    = \omega(\hopP F_i^\gamma \hopP^\dagger)$.
    We combine (Fact~ii) that
    any stabilizer $A$ supported on $\ZZ^2\setminus R^{+w}$
    is the product of $\one$, $F_0^\gamma$, $F_1^\gamma$,
    or $F_0^\gamma F_1^\gamma$ and some set of stabilizers,
    each of which is supported on a ball where
    $\hopT$ and $\hopP$ are invisible,
    with \ref{lem:bring_stabilizer_in_locally_inv_region},
    to conclude that $\omega(\hopT A \hopT^\dagger) =
    \omega(\hopP A \hopP^\dagger) \in \{\pm 1\}$
    for any stabilizer~$A$ supported outside~$R^{+w}$.

    To conclude that $\hopT \sim \hopP$,
    we apply \ref{lem:unique_reduced_density_mat}
    to an LTQO system with ``defects.''
    While the simple truncations $\hopP$ in 
    \autoref{fig:pauli_strings} may not commute
    with elements of $\calB$ near the origin,
    we can modify them by a local Pauli operator $Q$
    so that $\hopP Q b Q^\dagger \hopP^\dagger = b$
    for all $b\in \calB$ (\ref{lem:A_is_ISA}),
    as shown in the accompanying Mathematica script.
    The modification $Q$ can be constructed by
    decomposing the tensor factors near the origin
    into $\calA\otimes \calB$ and canceling out
    the $\calB$ part.\footnote{
    Alternatively, we could avoid $Q$ by
    constructing the Pauli string operators
    directly from the generators of $\calA$,
    which are hopping operators
    of the three-fermion model.
    }
    Then $\omega_P: x\mapsto
    \omega(\hopP Q x Q^\dagger \hopP^\dagger)$
    is the ground state of a modified LTQO system:
    the stabilizer $A_i$ is replaced with $-A_i$
    if $\omega_P(A_i) = -1$.
    This system with defects is LTQO 
    by \ref{lem:H3F_LTQO_condition} and \ref{lem:H_3F_LTQO},
    and by construction $\omega(\hopT A \hopT^\dagger)
    = \omega(\hopP A \hopP^\dagger) = \omega_P(A)$
    for any stabilizer $A$ supported on $\ZZ^2\setminus R^{+w}$.
    Then by~\ref{lem:unique_reduced_density_mat} we have
    $\omega(\hopT x\hopT^\dagger) = 
    \omega_P(x) = \omega(\hopP x \hopP^\dagger)$ for any $x$
    supported on $\ZZ^2\setminus R^{+w+r+\ell_\mathsf{P}}$,
    and hence $\hopT \hopP^\dagger$ is invisible
    on $\ZZ^2\setminus R^{+w+r+\ell_\mathsf{P}}$.
    So by \ref{lem:fill_hole_with_unitary},
    we obtain $U_R$ supported on $R^{+w+r+\ell_\mathsf{P}}$
    such that
    $\omega(\hopT \hopP^\dagger x \hopP \hopT^\dagger)
    = \omega(U_R xU_R^\dagger)$ for all~$x\in \Mat(\ZZ^2, 2^4 p')$.
    In other words, $\hopT \sim \hopP$.
    We needed the modification $Q$ to show that
    there is a genuine LTQO ground state $\omega_P$
    such that $\omega_P(A) = \omega(\hopP A\hopP^\dagger)$
    for all stabilizers $A$ supported on $\ZZ^2\setminus R^{+w}$.
    
    Finally, since $\hopT \not \sim \one$ by definition~\ref{def:string_operator},
    $\hopT$ must be equivalent to
    $\hopP_0$, $\hopP_1$, or $\hopP_0\hopP_1$.
\end{proof}

\begin{lemma}
    \label{lem:H3F_has_3_fermions}
    The multiset of topological spins for $H_{3F}$
    is $[-1, -1, -1]$ exactly.
\end{lemma}

\begin{proof}
    By \ref{lem:all_hop_equiv_to_pauli} and
    \ref{cor:T_junction_equiv},
    we only have to compute the output of the T-junction
    process for the three Pauli string operators.
    See \autoref{fig:pauli_strings} for $\hopP_0$ and $\hopP_1$;
    $\hopP_0\hopP_1$ is the product of the two pictures.
    Explicit calculation~\cite{BCFV} shows that these each
    yield $-1$.
\end{proof}

\section{Mapping to fermionic system}
\label{sec:mapping}

The $F_0^P$ terms act only on the ``$1$'' qubits,
so $\langle F_0^P\rangle$
is a subalgebra of $\Mat(\ZZ^2, 2^2)$,
the algebra of operators acting on the ``$1$'' qubits.

\begin{figure}
    \centering
    \begingroup
        \resizebox{0.9\linewidth}{!}{
\newcommand{\ve}[3]{\draw[edge] (#1,{#2-0.5}) -- (#1,{#2+0.5});
                    \node[op] at (#1,#2) {#3};}
\newcommand{\he}[3]{\draw[edge] ({#1-0.5},#2) -- ({#1+0.5},#2);
                    \node[op] at (#1,#2) {#3};}
\newcommand{\gv}[2]{\draw[gline] (#1,#2) -- (#1,{#2+1});}
\newcommand{\gh}[2]{\draw[gline] (#1,#2) -- ({#1+1},#2);}

\newcommand{\angL}[4]{\draw[bracket] ({#1+#4},#2) -- (#1,\ymid) -- ({#1+#4},#3);}
\newcommand{\angR}[4]{\draw[bracket] ({#1-#4},#2) -- (#1,\ymid) -- ({#1-#4},#3);}
\newcommand{\parL}[3]{\draw[bracket] (#1,#2)
    .. controls ({#1-0.50},{#2-0.38*(#2-#3)}) and ({#1-0.50},{#3+0.38*(#2-#3)})
    .. (#1,#3);}
\newcommand{\parR}[3]{\draw[bracket] (#1,#2)
    .. controls ({#1+0.50},{#2-0.38*(#2-#3)}) and ({#1+0.50},{#3+0.38*(#2-#3)})
    .. (#1,#3);}

\def\opscale{2.0}

\begin{tikzpicture}[scale=1.8,
    op/.style={fill=white, inner sep=1.5pt, scale=\opscale},
    edge/.style={thin, gray!60},
    gline/.style={line width=1.0pt, line cap=round, line join=round},
    bracket/.style={line width=1.1pt, line cap=round, line join=round},
    bigcomma/.style={font=\Huge, inner sep=0pt},
    glab/.style={scale=\opscale, inner sep=1pt},
    down/.style={-{Stealth[length=7pt]}, line width=1pt}]

    \def\ymid{0.5}      

    \node[font=\Huge,anchor=east] at (-0.85,\ymid) {$\mathrm{Comm}$};
    \parL{-0.30}{2.00}{-1.00}
    \angL{0}{1.70}{-0.70}{0.50}

    \begin{scope}[shift={(1.9,-0.5)}]
        \he{-0.5}{1}{$X$}      
        \ve{0}{1.5}{$X$}       
        \he{0.5}{1}{$Y$}       
        \ve{0}{0.5}{$Y$}       
        \ve{1}{0.5}{$Z$}       
        \he{0.5}{0}{$Z$}       
    \end{scope}

    \angR{3.96}{1.70}{-0.70}{0.50}
    \parR{4.27}{2.00}{-1.00}

    \node[font=\Huge] at (5.35,\ymid) {$=$};

    \begin{scope}[shift={(7.04,0)}]
        \angL{-0.94}{1.35}{-0.35}{0.38}

        \begin{scope}                      
            \ve{0}{0.5}{$Z$}
            \he{0.5}{0}{$X$}
        \end{scope}
        \node[bigcomma] at (1.847,\ymid) {$,$};
        \begin{scope}[shift={(2.693,0)}]   
            \he{0.5}{1}{$Z$}
            \ve{1}{0.5}{$X$}
        \end{scope}
        \node[bigcomma] at (4.695,\ymid) {$,$};
        \begin{scope}[shift={(5.697,0)}]   
            \he{0.5}{1}{$Z$}
            \ve{0}{0.5}{$Z$}
            \ve{1}{0.5}{$Z$}
            \he{0.5}{0}{$Z$}
        \end{scope}

        \angR{7.63}{1.35}{-0.35}{0.38}

        \foreach \x in {0.397, 3.297, 6.197}{\draw[down] (\x,-0.95) -- (\x,-2.20);}

        \begin{scope}[shift={(-0.253,-4.2)},scale=1.3]
            \gv{0}{0} \gh{0}{0}
            \node[glab,above left] at (0,1) {$\gamma'$};
            \node[glab,below left] at (0,0) {$\mathrm{i}\gamma$};
        \end{scope}
        \begin{scope}[shift={(2.647,-4.2)},scale=1.3]
            \gh{0}{1} \gv{1}{0}
            \node[glab,above left]  at (0,1) {$\mathrm{i}\gamma$};
            \node[glab,above right] at (1,1) {$\gamma'$};
        \end{scope}
        \begin{scope}[shift={(5.547,-4.2)},scale=1.3]
            \gh{0}{1} \gh{0}{0} \gv{0}{0} \gv{1}{0}
            \node[glab,above left] at (0,1) {$\mathrm{i}\gamma\gamma'$};
        \end{scope}
    \end{scope}

\end{tikzpicture}}
    \endgroup
    \caption{Mapping from the commutant of the small fermion
    loop terms to a Majorana representation~\cite{nta3}.
    We have omitted the subscript ``$1$'' in the top row.
    There is a sign choice to be made:
    the fermion bilinears are~$+\ii \gamma \gamma'$ for every displayed operator.
    }
    \label{fig:Majorana_representation}
\end{figure}
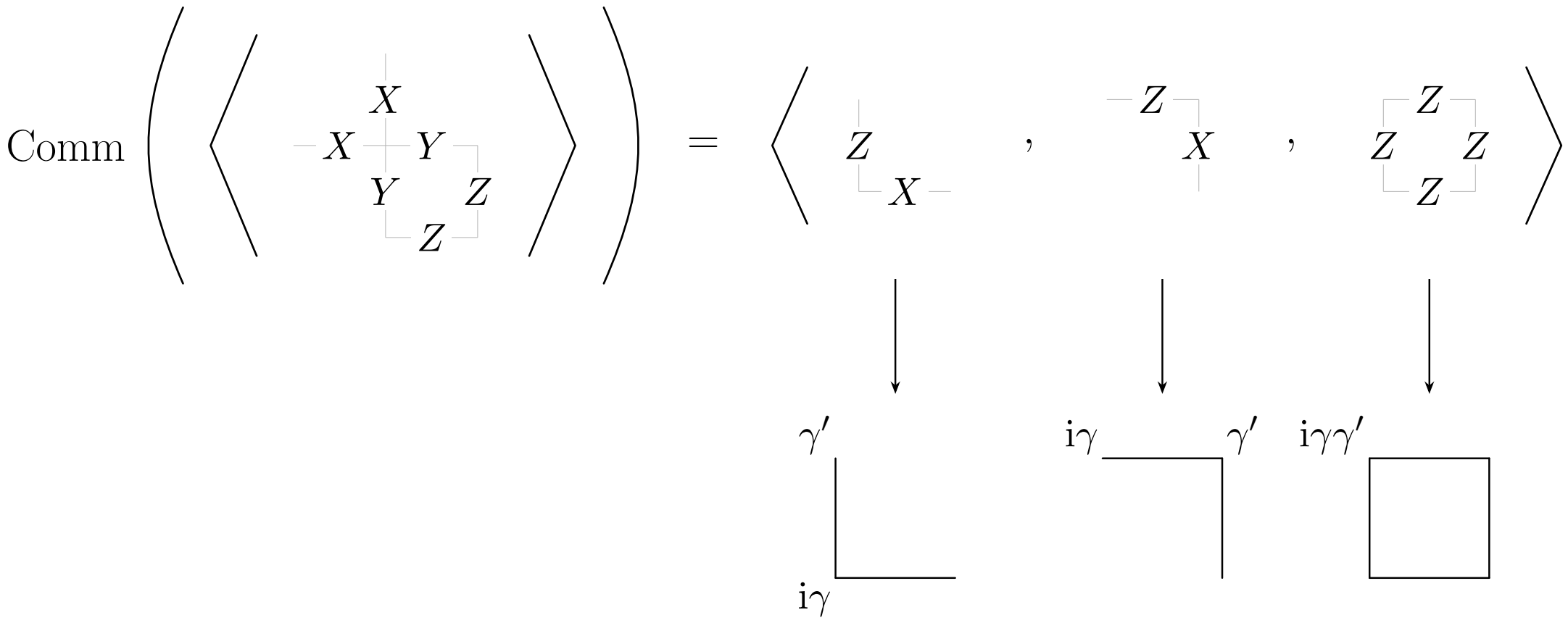

\begin{lemma}
    The commutant $\Comm(\langle F_0^P\rangle,
    \Mat(\ZZ^2, 2^2))$
    is generated by the terms in the top row of
    \autoref{fig:Majorana_representation}.
\end{lemma}

\begin{proof}
    In the polynomial formalism~\cite{Haah2013},
    an operator in
    the commutant of $\langle F_0^P\rangle$
    is represented by an element of the kernel
    \begin{equation}
        \ker \left[\begin{pmatrix}
            \bar{x}y + y \\ 1+y \\ 1+y \\ 1+x
        \end{pmatrix}^\dagger
        \begin{pmatrix}
            0 & 0 & 1 & 0 \\
            0 & 0 & 0 & 1 \\
            1 & 0 & 0 & 0 \\
            0 & 1 & 0 & 0
        \end{pmatrix}\right]
        \subseteq \FF_2[x^{\pm},y^{\pm}]^{4}.
    \end{equation}
    Suppose $\begin{pmatrix} A & B & C & D\end{pmatrix}^T$
    lies in the kernel so that
    $(1+\bar{y})A + (1+\bar{x})B +
    (x\bar{y}+\bar{y})C + (1+\bar{y})D = 0$.
    This equation rearranges to
    $(1+\bar{y})(A+D) = (1+\bar{x})(B+x\bar{y}C)$,
    so there is some Laurent polynomial~$Q$ such that
    $A+D = (1+\bar{x})Q$ and $B+x\bar{y}C = (1+\bar{y})Q$.
    Then
    \begin{equation}
        \begin{pmatrix}
            A \\ B \\ C \\ D
        \end{pmatrix}
        = \begin{pmatrix}
            1 & 0 & 0 \\
            0 & \bar{y} & 0 \\
            0 & \bar{x} & 1+y \\
            1 & 0 & 1+x
        \end{pmatrix}
        \begin{pmatrix}
            A \\
            By \\
            Q\bar{x}
        \end{pmatrix},
    \end{equation}
    which shows that the operator in the commutant
    is generated by the three operators in the top
    row of \autoref{fig:Majorana_representation}
    (corresponding to the three columns of the matrix).
\end{proof}

Consider the algebra $\fMat(\ZZ^2, \FermionPlus{1}{1})$,
with two Majorana operators $\gamma$, $\gamma'$ per site.
Let 
\begin{equation}
    \varphi: \Comm(\langle F_0^P\rangle, \Mat(\ZZ^2, 2^2))\to \fMat(\ZZ^2, \FermionPlus{1}{1})
\end{equation}
be defined~\cite{nta3} by the arrows in \autoref{fig:Majorana_representation}.
The image of the displayed operators is always of form~$\ii \gamma \gamma'$.

\begin{lemma}
    \label{lem:fermion_mapping}
    The map~$\varphi$ is a fermionic algebra homomorphism,
    and it is surjective onto the even sector of
    $\fMat(\ZZ^2, \FermionPlus{1}{1})$.
    Furthermore, if $O\in \fMat(\ZZ^2,\FermionPlus{1}{1})$
    is even and $S\supseteq \Supp(O)$ is a region such that
    any two sites in $S$ are connected by a path in $S$,
    then $O$ has a pre-image supported on $S^{+2}$.
\end{lemma}

\begin{proof}
    To show that $\varphi$ is a homomorphism,
    we need to prove that the operators on the bottom row
    of \autoref{fig:Majorana_representation} satisfy any
    relation satisfied by the operators on the top row.
    It is easy to see that the operators on the bottom row
    square to one and satisfy the correct commutation
    relations. There are no additional relations
    to check since
    \begin{equation}
        \ker \begin{pmatrix}
            1 & 0 & 0 \\
            0 & \bar{y} & 0 \\
            0 & \bar{x} & 1+y \\
            1 & 0 & 1+x
        \end{pmatrix} = 0 \subseteq \FF_2[x^{\pm}, y^{\pm}]^{3},
    \end{equation}
    where the three columns represent the three operators
    in the top of \autoref{fig:Majorana_representation}
    in polynomial form.
    The kernel being zero implies that no nontrivial product
    of these operators can equal a scalar multiple of~$\one$.
    
    Now we prove surjectivity onto the even operators.
    Let $s$ denote a site of the lattice $\ZZ^2$,
    and let $s+\hat{e}_x$ and $s+\hat{e}_y$
    be the adjacent sites to the right and up from $s$.
    We are given that $\gamma_s \gamma_s'$, 
    $\gamma_{s} \gamma_{s+\hat{e}_x}'$, and
    $\gamma_s \gamma_{s+\hat{e}_y}'$
    are in the image of $\varphi$.
    These operators generate everything of the form
    $\gamma_{s_1}\gamma_{s_2}$, $\gamma_{s_1}\gamma_{s_2}'$,
    and $\gamma_{s_1}'\gamma_{s_2}'$
    since we can multiply the $\gamma \gamma'$ operators
    along any path between $s_1$ and $s_2$.
    Hence all even operators in
    $\fMat(\ZZ^2,\FermionPlus{1}{1})$ are in the image
    of $\varphi$, and they admit pre-images supported
    as in the statement of the lemma.
\end{proof}

\begin{lemma}
    \label{lem:kernel_varphi}
    The kernel of $\varphi$ is the ideal generated by
    $F_0^P - \one$ for all plaquettes $P$.
\end{lemma}

\begin{proof}
    Any element of $\ker \varphi$ can be written
    as the sum of products of generators
    in the top of~\autoref{fig:Majorana_representation};
    after applying $\varphi$, these become sums of
    products of fermion bilinears in the bottom
    of~\autoref{fig:Majorana_representation}.
    Since the products of different sets of Majorana
    operators are linearly independent,
    to calculate the kernel
    we only need to consider products of fermion
    bilinears that yield identity.

    We can represent products of Majorana operators
    (modulo signs) as elements of $\FF_2[x^{\pm},y^{\pm}]^2$,
    where $\begin{pmatrix}
        1 & 0
    \end{pmatrix}^T$ corresponds to $\gamma$ at the origin
    and $\begin{pmatrix}
        0 & 1
    \end{pmatrix}^T$ corresponds to $\gamma'$ at the origin.
    A relation among the fermion bilinears then corresponds
    to an element of the kernel
    \begin{equation}
        \ker \begin{pmatrix}
            1 & 1 & 1 \\
            y & x & 1
        \end{pmatrix} \subseteq \FF_2[x^\pm, y^\pm]^3.
    \end{equation}
    Suppose $\begin{pmatrix} A & B & C\end{pmatrix}^T$
    is an element of the kernel; then
    $A + B + C = 0$ and $yA + xB + C = 0$.
    This implies that $(1+y)A = (1+x)B$,
    so there is some polynomial $Q$ such that
    $A = (1+x)Q$, $B = (1+y)Q$, and $C = (x+y)Q$.
    Pulling back to the qubit side, we see that
    the operators that map to $\pm \one$ are exactly\footnote{%
    We are abusing notation here to equate a multiplicative group of operators 
    with an $\FF_2[x^\pm,y^\pm]$-linear space.}
    \begin{equation}
        \varphi^{-1}(\CC\one) = \im
        \begin{pmatrix}
            1 & 0 & 0 \\
            0 & x\bar{y} & 0 \\
            0 & 1 & 1+\bar{y} \\
            1 & 0 & \bar{y}+x\bar{y}
        \end{pmatrix}
        \begin{pmatrix}
            1+x \\
            1+y \\
            x+y
        \end{pmatrix}
        = \im \begin{pmatrix}
            1+x \\
            x\bar{y} + x \\
            x\bar{y} + x \\
            x\bar{y} + x^2\bar{y}
        \end{pmatrix}.
    \end{equation}
    This is the polynomial representation of $F_0^P$.
    It is checked explicitly in the
    accompanying Mathematica script
    (writing $F_0^P$ as a product of generators
    in the top of
    \autoref{fig:Majorana_representation},
    keeping track of factors of~$\ii$
    and the anticommutation between $\gamma$'s)
    that $\varphi(F_0^P) = +\one$ instead of $-\one$.
    Grouping the terms of an element of $\ker\varphi$ by their Majorana monomial,
    the products of generators within each group differ by products of $F_0^P$'s
    (up to phases fixed by~$\varphi$),
    so each group lies in the ideal generated by the $F_0^P-\one$.
    Hence, $\ker \varphi = \langle F_0^P - \one\rangle$.
\end{proof}

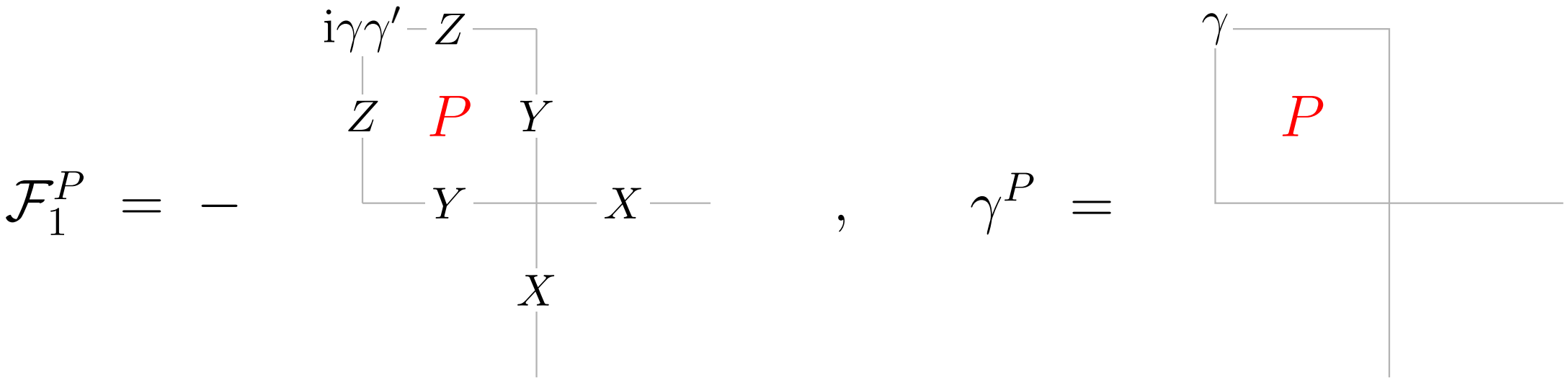
\begin{figure}
    \centering
    \begingroup
        \resizebox{0.9\linewidth}{!}{
\newcommand{\ve}[3]{\draw[edge] (#1,{#2-0.5}) -- (#1,{#2+0.5});
                    \node[op] at (#1,#2) {#3};}
\newcommand{\he}[3]{\draw[edge] ({#1-0.5},#2) -- ({#1+0.5},#2);
                    \node[op] at (#1,#2) {#3};}

\begin{tikzpicture}[scale=1.5,
    op/.style={fill=white, inner sep=1.5pt},
    edge/.style={thin, gray!60},
    plabel/.style={text=red, font=\Large},
    gam/.style={fill=white, font=\large, inner sep=1pt}]

    \node[font=\Large, anchor=east] (F1) at (1.4,0.5) {$\mathcal{F}_1^P\;=\;-$};
    \begin{scope}[shift={(2.0,0.5)}]
        \he{0.5}{1}{$Z$}        
        \ve{0}{0.5}{$Z$}        
        \ve{1}{0.5}{$Y$}        
        \he{0.5}{0}{$Y$}        
        \he{1.5}{0}{$X$}        
        \ve{1}{-0.5}{$X$}       
        \node[gam] at (0,1) {$\mathrm{i}\gamma\gamma'$};   
        \node[plabel] at (0.5,0.5) {$P$};
    \end{scope}

    \node[font=\Large, anchor=base] at (4.75,0 |- F1.base) {$,$};

    \node[font=\Large, anchor=west] at (5.4,0.5) {$\gamma^P\;=$};
    \begin{scope}[shift={(6.9,0.5)}]
        \draw[edge] (0,0) rectangle (1,1);   
        \draw[edge] (1,0) -- (2,0);          
        \draw[edge] (1,0) -- (1,-1);         
        \node[gam] at (0,1) {$\gamma$};   
        \node[plabel] at (0.5,0.5) {$P$};
    \end{scope}

\end{tikzpicture}}
    \endgroup
    \caption{Image of $F_1^P$ under $\tilde{\varphi}$
    and the associated single-fermion operator $\gamma^P$.}
    \label{fig:gamma_flipper}
\end{figure}

\begin{definition}[Fermionic mapping]
    Extending $\varphi$ to the entire operator algebra,
    we have a fermionic algebra homomorphism
    \begin{equation}
        \begin{aligned}
        \tilde{\varphi} = \varphi \otimes \id : & 
        \Comm(\langle F_0^P\rangle,
        \Mat(\ZZ^2, 2^2)) \otimes \Mat(\ZZ^2, 2^2 p')\\
        &\quad \to
        \fMat(\ZZ^2, \FermionPlus{1}{1})\otimes
        \Mat(\ZZ^2, 2^2 p')
        \equiv \fMat(\ZZ^2,r),
        \end{aligned}
    \end{equation}
    The operators $\psi^{-1}(X_s)$, $\psi^{-1}(Z_s)$,
    and $F_1^P$ all commute with~$\langle F_0^P\rangle$,
    so they are in the domain of~$\tilde{\varphi}$.
    Hence we can set 
    $\calZ_s = \tilde{\varphi}(\psi^{-1}(Z_s))$,
    $\calX_s = \tilde{\varphi}(\psi^{-1}(X_s))$,
    and $\calF_1^P = \tilde{\varphi}(F_1^P)$,
    which is shown in~\autoref{fig:gamma_flipper}.
    By~\cite[Lemma 4.23]{paper1},
    $\langle \calX_s, \calZ_s\rangle = 
    \tilde{\varphi}(\psi^{-1}(\Mat(\ZZ^2,q)))$
    is a tensor factor of $\fMat(\ZZ^2,r)$,
    so we can define
    \begin{equation}
        \calC = \Comm(\langle \calX_s, \calZ_s\rangle,\, \fMat(\ZZ^2,r))
    \end{equation}
    to be the other tensor factor.
\end{definition}

By \ref{lem:fermion_mapping}, $\tilde{\varphi}$
is surjective onto the even operators in $\fMat(\ZZ^2,r)$.
Note that $[\calF_1^P, \calZ_s] = [\calF_1^P,\calX_s] = 0$
for all $s$ and $P$.

\begin{lemma}
    \label{lem:Majorana_LTQO}
    Let $O\in \fMat(\ZZ^2,r)$ be an operator that commutes
    with $\calF_1^P$ for all $P$, and let
    $R\supseteq \Supp(O)^{+10\ell}$ be a convex region.
    Then $O$ is generated by the
    $\calF_1^P$, $\calX_s$, and $\calZ_s$
    operators supported on $R$.
\end{lemma}

\begin{proof}
    The goal is to apply \ref{lem:H3F_LTQO_condition}
    by pulling back to the qubit (non-fermionic) system.
    However, some care is required since $\tilde{\varphi}$
    is not injective.

    First, we show that no odd $O$ can
    commute with all $\calF_1^P$'s.
    Consider $\calF = \prod_{P\in R} \calF_1^P$,
    the product of~$\calF_1^P$'s over all
    plaquettes in~$R$.
    Because of the form of $\calF_1^P$ in
    \autoref{fig:gamma_flipper},
    $\calF$ is the product of
    $\ii\gamma \gamma'$ on every site in~$R$
    and some operator on the ``$2$'' qubits supported on the
    boundary of~$R$.
    Since $O$ is odd, it anticommutes with the product
    of $\ii\gamma \gamma'$ over every site in~$R$.
    Then it also anticommutes with~$\calF$,
    so it is impossible for~$O$ to commute with all~$\calF_1^P$'s.

    Now we consider the case that $O$ is even.
    Write $O$ in the obvious generalized Pauli basis,
    consisting of Majorana operators and qubit/qudit Pauli operators.
    Since $\calF_1^P$ is a generalized Pauli,
    if $O$ commutes with all $\calF_1^P$'s,
    then each generalized Pauli term in $O$ must too.
    Hence we may reduce to the case that
    $O$ is a generalized Pauli operator.
    Since $\tilde{\varphi}$ is surjective onto
    the even part of $\fMat(\ZZ^2,r)$,
    $O$ has a preimage $x\in \Comm(\langle F_0^P\rangle,
        \Mat(\ZZ^2, 2^4p'))$ with
    $\tilde{\varphi}(x) = O$.
    We can choose~$x$ to be generalized Pauli with
    $\Supp(x) \subseteq R'$, where $R' = R^{-5\ell}$
    is a convex region containing $\Supp(O)^{+5}$.
    By assumption, for every plaquette $P$, we have
    \begin{equation}
        [\tilde{\varphi}(x), \calF_1^P] = 
        [\tilde{\varphi}(x), \tilde{\varphi}(F_1^P)]
        = \tilde{\varphi}([x,F_1^P]) = 0,
    \end{equation}
    so $[x,F_1^P]\in \ker\tilde{\varphi}$.
    Since generalized Pauli operators commute up to a phase,
    $[x,F_1^P]$ is a scalar multiple of a generalized
    Pauli operator $Q \in \Comm(\langle F_0^P\rangle,
        \Mat(\ZZ^2, 2^4p'))$.
    Such an operator is a product of the generators
    in the top row of \autoref{fig:Majorana_representation}
    and generalized Pauli operators in $\Mat(2^2p')$,
    so by definition $\tilde{\varphi}(Q)\neq 0$.
    Hence $[x,F_1^P] = 0$.
    We conclude that $x$ commutes with all~$F_0^P$ and~$F_1^P$,
    so, decomposing $x = \sum_i a_i b_i$
    with $\{a_i\}\subset\calA$ and $\{b_i\}\subset\psi^{-1}(\Mat(\ZZ^2,q))$ each linearly independent
    and supported on $(R')^{+\ell_\calA}$,
    and applying \ref{lem:H3F_LTQO_condition} to each~$a_i$ as in the proof of~\ref{lem:H_3F_LTQO},
    the element~$x$ is generated by $F_0^P$, $F_1^P$, $\psi^{-1}(X_s)$,
    and $\psi^{-1}(Z_s)$ supported on $(R')^{+5\ell}$.
    (Here, the parameter $\ell$ appears since $\psi^{-1}(X_s)$
    and $\psi^{-1}(Z_s)$ are supported on balls
    of diameter $2\ell$, and $\ell_\calA, r_0\le 10\le\ell$.)
    Thus $O = \tilde{\varphi}(x)$ is generated by
    $\calF_1^P$, $\calX_s$, and $\calZ_s$, 
    supported on $R$.    
\end{proof}

\begin{corollary}
    \label{cor:Majorana_LTQO_v2}
    The Hamiltonian $-\sum_P \calF_1^P$
    satisfies the LTQO condition in $\calC$
    with locality parameter $r = 10\ell$.
\end{corollary}

\begin{proof}
    Conditions (i), (ii), and (iv) in \ref{def:LTQO}
    are clear. For (iii),
    take $O\in \calC$ commuting with all $\calF_1^P$.
    Then we already know by \ref{lem:Majorana_LTQO}
    that $O$ is generated by $\calF_1^P$, $\calX_s$, and
    $\calZ_s$. But $\calC$ is the commutant of
    $\langle \calX_s, \calZ_s\rangle$,
    so in fact $O$ must be
    generated just by~$\calF_1^P$'s:
    writing $O = \sum_k p_k m_k$ with linearly independent $p_k\in\langle\calF_1^P\rangle$
    and $m_k\in\langle\calX_s,\calZ_s\rangle$,
    each $m_k$ is central in the tensor factor $\langle\calX_s,\calZ_s\rangle$ and hence a scalar.
    Condition (v) follows from the fact that
    no nontrivial product of $\calF_1^P$'s is a scalar.
\end{proof}

\begin{lemma}
    \label{lem:preimage_of_unitary_is_unitary}
    Every even unitary operator in~$\fMat(\ZZ^2,r)$
    has a unitary preimage under~$\tilde \varphi$.
\end{lemma}

This lemma is implicitly used in the proof of~\cite[Theorem~3.23]{nta3}.

\begin{proof}
    Take an even unitary $U\in \fMat(\ZZ^2,r)$.
    Since $\tilde{\varphi}$ is surjective onto even operators,
    there is some operator $O$ such that
    $\tilde{\varphi}(O) = U$.
    Consider the polar decomposition $O = VP$,
    where $V$ is unitary and $P = P^\dagger$ is
    positive semi-definite.
    Then $\tilde{\varphi}(O^\dagger O - \one)
    = U^\dagger U - \one = 0$,
    so 
    \begin{equation}
        O^\dagger O - \one = PV^\dagger VP - \one
        = P^2 - \one = (P - \one)(P + \one)
        \in \ker \tilde{\varphi}.
    \end{equation}
    As $P$ is positive semi-definite,
    we know that $P + \one$ is invertible.
    Hence $P - \one \in \ker\tilde{\varphi}$,
    and $\tilde{\varphi}(V) = \tilde{\varphi}(VP) = U$,
    as needed.
\end{proof}

\section{Constructing a fermionic QCA}\label{sec:fQCAconstruction}

In this section, we construct a fermionic QCA $\alpha$
acting on $\fMat(\ZZ^2,r) = \fMat(\ZZ^2, \FermionPlus{1}{1}) \otimes \Mat(\ZZ^2, 2^2 p')
= \calC \otimes \langle \calX_s, \calZ_s \rangle$
that disentangles $\tilde{\varphi}(H_{3F})$,
meaning that $\alpha(\calF_1^P) = \ii\gamma^P\gamma'^P$.
The construction is similar to that in~\cite{nta3}, but not exactly the same.
This is in part because \cite{nta3} uses a slab of a $3\dd$ lattice
without explicit decomposition of~$\fMat$ or~$\Mat$ into invertible subalgebras.
Nonetheless, there is significant overlap in the technical manipulation.
We give an overview of the strategy before we present steps in detail.

An algebra automorphism is determined by the images of the generators.
We take generalized Pauli operators $\ii\gamma^P \gamma'^P, \gamma^P \in \fMat(\ZZ^2, \FermionPlus{1}{1})$
as generators, and aim to map them into~$\calC$ with bounded spread.
Once we achieve this, the rest of the tensor factors of~$\fMat(\ZZ^2,r)$ will find their destination easily.
So, the problem boils down to identifying appropriate images of~$\gamma^P$ (under~$\alpha^{-1}$).
The requirement is that 
$\alpha^{-1}(\gamma^P)$ must (i) be a local odd operator in~$\calC$,
(ii) anticommute with $\alpha^{-1}(\gamma^Q\gamma'^Q)$ if $P = Q$ but commute otherwise,
and (iii) be hermitian, square to~$\one$, and anticommute with $\alpha^{-1}(\gamma^{Q})$ for all $Q \neq P$.
Since $\calC$ is rather implicitly defined
(the commutant of an algebra that is defined under a hypothesis which we ultimately aim to falsify),
we have to resort to some indirect method.
We first find some operator~$g^P \in \calC$ that fulfills~(i) and~(ii),
starting with~$\gamma^P$ and applying~\ref{lem:Unitary_remove_Mat}.
It is not clear whether $g^P$ fulfills~(iii),
so we consider a representation~$V$ of~$\calC$,
where all the basis vectors are labeled by eigenvalues of the~$\calF_1^P$'s.
This is similar to the approach in~\cite{nta3}.
Then, just by specifying how an operator acts on basis vectors of~$V$,
we have some operator with correct commutation relations.
The locality becomes nontrivial in this approach
(which is reminiscent of Jordan--Wigner strings),
but there are enough operators at our disposal to constrain the support:
by~\ref{cor:Majorana_LTQO_v2}, we know that $-\sum_P \calF_1^P$
satisfies the LTQO condition in~$\calC$,
so we will repeatedly apply the results of~\S\ref{sec:LTQO}.
A technical point arises because our algebra is infinite dimensional,
and identifying an operator in~$B(V)$ does not immediately guarantee
that the found operator is in~$\calC$;
the later part of this section gives an argument to this end.

\begin{lemma}
    For each plaquette $P$, we can find an odd unitary operator
    $g^P\in \calC$ supported on a $15\ell$-ball
    centered at $P$ such that
    $\calF_1^Pg^{P'} = (-1)^{\delta_{P,P'}}g^{P'}\calF_1^P$.
\end{lemma}

\begin{proof}
    Focus on one plaquette $P$ and its corresponding $\gamma^P$
    shown in \autoref{fig:gamma_flipper}.
    While $\gamma^P$ already satisfies 
    the right commutation relations,
    it is a unitary operator in
    $\fMat(\ZZ^2,r) = \calC\otimes
    \tilde{\varphi}(\psi^{-1}(\Mat(\ZZ^2,q)))$.
    Then we may apply \ref{lem:Unitary_remove_Mat}
    to construct $g^P$,
    and it will be odd since the controlled unitary
    in the proof of \ref{lem:Unitary_remove_Mat} is even.
    We use a $15\ell$-ball even though the LTQO
    locality parameter is $10\ell$ because
    $\tilde{\varphi}\circ \psi^{-1}$ is bounded
    spread of range $2\ell$.
\end{proof}

Now we can focus on the commutant $\calC$ of
$\langle \calX_s, \calZ_s\rangle$;
by \ref{lem:LTQO_and_flippers_generate_all},
$\calC$ is generated by $\calF_1^P$'s and $g^P$'s.
The algebra $\calC$ is simple since it is a tensor factor
of $\fMat(\ZZ^2,r)$.
The operators $\calF_1^P$ and $g^P$ are unitary with
$\calF_1^Pg^{P'} = (-1)^{\delta_{P,P'}}g^{P'}\calF_1^P$, but
the different $g^P$'s do not yet anticommute with each other.
Our goal for the remainder of the section will be to construct
fermion-odd operators $h^P$ such that
$\calF_1^Ph^{P'} = (-1)^{\delta_{P,P'}}h^{P'}\calF_1^P$
and $h^P h^{P'} = (-1)^{\delta_{P,P'}+1}h^{P'}h^P$.
Then $\langle \calF_1^P, h^P\rangle$ satisfy the
same commutation relations as the operators in
$\fMat(\ZZ^2, \FermionPlus{1}{1})$,
which allows us to construct a disentangling QCA.
This is the equivalent of Theorem 2.4 in \cite{nta3}
on the infinite lattice.

By \ref{lem:define_state}, we obtain a state
$\omega:\calC\to \CC$ such that $\omega(\calF_1^P) = +1$
for all $P$.
Taking inspiration from \cite{nta3}, we work in a
GNS-like vector space $V$ constructed from $\calC$
and the state $\omega$.
We do not perform a completion,
so $V$ is not a Hilbert space.

\begin{lemma}
    \label{lem:J_left_ideal}
    The set $J = \{x\mid \omega(x^\dagger x) = 0\}$
    is a left ideal of $\calC$.
\end{lemma}

\begin{proof}
    Suppose $\omega(x^\dagger x) = 0$.
    Then by Cauchy-Schwarz,
    $|\omega(x^\dagger y)|^2 \le
        \omega(x^\dagger x)\omega(y^\dagger y) = 0,$
    so $\omega(x^\dagger y)=\omega(y^\dagger x)=0$ for any $y$.
    This property implies that $J$ is closed under addition:
    if $x, x'\in J$, then
    $\omega((x^\dagger+x'^\dagger)(x+x'))
    = \omega(x^\dagger x)+\omega(x'^\dagger x')
    +\omega(x^\dagger x')+\omega(x'^\dagger x) = 0$.
    Similarly, $x\in J$ implies $zx\in J$ for any $z$,
    as $\omega(x^\dagger z^\dagger z x) =
    \omega(x^\dagger (z^\dagger z x)) = 0$.
\end{proof}

Consider the vector space $V = \calC / J$.
We will represent vectors in $V$ by kets $\ket{x+J}$.
It admits an action from the algebra $\calC$
by $x(y+J) = xy + J$, which is well-defined
because $J$ is a left ideal. 
This action yields a representation $\rho: \calC \to \End(V)$;
since $\rho$ is nonzero and $\calC$ is simple,
this representation is faithful.
Furthermore, $V$ is equipped with an inner product given by
\begin{equation}
    \braket{x+J|y+J} = \omega(x^\dagger y),
\end{equation}
which is well-defined since
$\omega(z^\dagger z')=\omega(z'^\dagger z) = 0$
for all $z'\in\calC$ if $z\in J$.
This inner product is positive definite
because we are working in the quotient space $\calC/J$.

\begin{lemma}
    \label{lem:0_state_unique}
    Let $\ket{\vec{0}} = \ket{\one + J}$.
    Then $\rho(\calF_1^{P}) \ket{\vec{0}} = +\ket{\vec{0}}$
    for all $P$, and $\ket{\vec{0}}$ is the unique
    nonzero vector with this property (up to a constant).
\end{lemma}

\begin{proof}
    First note that $\calF_1^P - \one \in J$
    as $\omega((\calF_1^P-\one)^2) =
    2\omega(\one) - 2\omega(\calF_1^P) = 0$,
    which implies that
    $\rho(\calF_1^P) \ket{\vec{0}} = \ket{\calF_1^P + J}
    = \ket{\one+J} = \ket{\vec{0}}$.

    To prove uniqueness,
    suppose there exists $z\in \calC$
    with $\rho(\calF_1^P)\ket{z+J} = \ket{z+J}$
    for all $P$.
    Let $R$ be a convex region containing $\Supp(z)$, and
    define $\calF_1^{\calP} = \prod_{P\in\calP} \calF_1^P$
    for any finite set of plaquettes $\calP$. Then
    as $\calF_1^{\calP} z - z \in J$, we have
    \begin{equation}
        \omega((z^\dagger \calF_1^{\calP} - z^\dagger)
        (\calF_1^{\calP} z - z))
        = 2(\omega(z^\dagger z) - 
        \omega(z^\dagger \calF_1^{\calP} z)) = 0,
    \end{equation}
    so $\omega(z^\dagger z) = \omega(z^\dagger \calF_1^\calP z)$
    for any $\calP$.
    From \ref{lem:Knill_Laflamme}, there is a projector
    $\Pi$ (including all projectors on $R^{+20\ell}$)
    such that $\Pi z \Pi = \omega(z)\Pi$.
    Since $\Pi$ can be written as a sum of $\calF_1^\calP$
    over subsets $\calP$, we must have
    $\omega(z^\dagger z) = \omega(z^\dagger \Pi z)$.
    Recalling the definition of $\omega$,
    this implies that
    \begin{equation}
        \Pi' z^\dagger z \Pi' = \Pi' z^\dagger \Pi z \Pi',
    \end{equation}
    where $\Pi'$ includes all projectors on $R^{+40\ell}$.
    Rearranging, we see that
    $\Pi' z^\dagger (\one - \Pi) z \Pi' = 0$,
    which forces $(\one - \Pi)z \Pi' = 0$.
    Now we have $z\Pi' = \Pi z \Pi' = \omega(z)\Pi'$.
    To finish, note that
    $\rho(\calF_1^P)\ket{\vec{0}} = \ket{\vec{0}}$
    for all $P$ implies that
    $\rho(\Pi')\ket{\vec{0}} = \ket{\vec{0}}$,
    so $\ket{z+J} = \rho(z) \ket{\vec{0}}
    = \rho(z) \rho(\Pi') \ket{\vec{0}} = \rho(z\Pi')\ket{\vec{0}} = \rho(\omega(z)\Pi') \ket{\vec{0}} = \omega(z) \ket{\vec{0}}$.
    This completes the proof of uniqueness.
\end{proof}

Choose an ordering $P_1, P_2, \dots$ of the plaquettes;
from now on, we will abbreviate
$\calF_i \coloneq \calF_1^{P_i}$ and $g_i \coloneq g^{P_i}$.
For a binary vector $\vec{v}$ with all but finitely many
entries equal to zero, we consider the state
\begin{equation}
    \ket{\vec{v}} = \rho(\dots g_3^{v_3}g_2^{v_2}g_1^{v_1})\ket{\vec{0}}.
\end{equation}
From the commutation relations between the $\calF$'s and $g$'s,
we see that
$\rho(\calF_i)\ket{\vec{v}} = (-1)^{v_i}\ket{\vec{v}}$.

\begin{corollary}
    \label{cor:F_eigvals_determine_state}
    Let $\vec{v}$ be a binary vector with all but finitely
    many entries equal to zero.
    If $\rho(\calF_i)\ket{\psi} = (-1)^{v_i}\ket{\psi}$,
    then $\ket{\psi}$ equals $\ket{\vec{v}}$ up to a scalar.
\end{corollary}

\begin{proof}
    The state $\rho([(g_1^\dagger)^{v_1}
    (g_2^\dagger)^{v_2}(g_3^\dagger)^{v_3}\dots])\ket{\psi}$
    takes eigenvalue $+1$ on every $\calF_i$, so 
    by \ref{lem:0_state_unique} we have
    $\rho([(g_1^\dagger)^{v_1} (g_2^\dagger)^{v_2}(g_3^\dagger)^{v_3}\dots])\ket{\psi}
        = \theta\ket{\vec{0}}$
    for some scalar $\theta\in \CC$.
    This implies $\ket{\psi} = \theta \rho([\dots g_3^{v_3}
    g_2^{v_2}g_1^{v_1}])\ket{\vec{0}} = \theta\ket{\vec{v}}$,
    as needed.
\end{proof}

\begin{lemma}
    The vectors $\ket{\vec{v}}$ form a basis of $V$.
\end{lemma}

\begin{proof}
    First we show that the $\ket{\vec{v}}$ are
    pairwise orthogonal and hence linearly independent.
    Consider two vectors $\ket{\vec{v}}$ and $\ket{\vec{w}}$
    with $\vec{v}\neq \vec{w}$.
    Let $i$ be some index such that $v_i\neq w_i$;
    WLOG $v_i = 0$ and $w_i = 1$.
    Since $\calF_i$ is self-adjoint, we have
    $\braket{\vec{v}|\vec{w}} = \bra{\vec{v}}\rho(\calF_i)\ket{\vec{w}}
    = - \braket{\vec{v}|\vec{w}}$,
    where on the left we let $\rho(\calF_i)$
    act on $\bra{\vec{v}}$
    and on the right we let $\rho(\calF_i)$
    act on $\ket{\vec{w}}$.
    This forces $\braket{\vec{v}|\vec{w}} = 0$.

    Now we show that $\{\ket{\vec{v}}\}$ spans $V$.
    Consider an arbitrary vector
    $\ket{z+J} = \rho(z)\ket{\vec{0}}$.
    Since $z\in \calC = \langle \calF_i, g_i\rangle$,
    it suffices to show that $\rho(\calF_i)\ket{\vec{w}}$
    and $\rho(g_i)\ket{\vec{w}}$ are both in
    the span of $\{\ket{\vec{v}}\}$ for any $\vec{w}$.
    The first is clear as
    $\rho(\calF_i)\ket{\vec{w}} = (-1)^{w_i}\ket{\vec{w}}$.
    For the second, note that
    $\rho(g_i) \ket{\vec{w}}$ has definite eigenvalue
    on every $\calF_j$: $\rho(\calF_j)\rho(g_i)\ket{\vec{w}}
    = (-1)^{\delta_{i,j}} \rho(g_i)\rho(\calF_j)\ket{\vec{w}}
    = (-1)^{\delta_{i,j}+w_j}\rho(g_i)\ket{\vec{w}}$.
    So by \ref{cor:F_eigvals_determine_state},
    $\rho(g_i)\ket{\vec{w}}$ equals $\ket{\vec{w}+\hat{e_i}}$
    up to a phase, where $\hat{e}_i$
    is the binary vector whose only nonzero entry is
    at index $i$.
\end{proof}

\begin{lemma}
    \label{lem:Commutant_of_C_in_EndV_is_trivial}
    The commutant of $\rho(\calC)$ within $\End(V)$
    is $\CC \one$.
\end{lemma}

\begin{proof}
    Suppose $T\in \End(V)$ commutes with $\rho(\calC)$.
    First, we show that $T$ is diagonal in the
    $\{\ket{\vec{v}}\}$ basis.
    Since $T$ commutes with all $\rho(\calF_i)$'s,
    we have $\rho(\calF_i)T \ket{\vec{v}} =
    T(\rho(\calF_i) \ket{\vec{v}})
    = (-1)^{v_i} (T\ket{\vec{v}})$,
    so there is a constant $c\in \CC$ such that
    $T\ket{\vec{v}} = c\ket{\vec{v}}$ by
    \ref{cor:F_eigvals_determine_state}.
    
    Now suppose that $T\ket{\vec{v}} = c\ket{\vec{v}}$
    and $T\ket{\vec{v}+\hat{e}_i} = c'\ket{\vec{v}+\hat{e}_i}$,
    where $\hat{e}_i$ is the binary vector whose only
    nonzero entry is in the $i$th position.
    Again by \ref{cor:F_eigvals_determine_state},
    there is a phase $\phi$ such that
    $\rho(g_i)\ket{\vec{v}} = \phi \ket{\vec{v}+\hat{e}_i}$.
    Then we have
    $\rho(g_i)T\ket{\vec{v}} = \rho(g_i)(c\ket{\vec{v}}) =
    c \phi\ket{\vec{v}+\hat{e}_i}$ and
    $T\rho(g_i)\ket{\vec{v}} = T\phi \ket{\vec{v}+\hat{e}_i}
    = c'\phi \ket{\vec{v}+\hat{e}_i}$,
    which forces $c = c'$.
    Hence $T\in \CC\one$.
\end{proof}

For each $i$, let $h_i\in \End(V)$ be the operator defined by
\begin{equation}
    h_i \ket{\vec{v}} = (-1)^{\sum_{j > i} v_j}
    \ket{\dots \hat{v}_i\dots },
\end{equation}
where $\dots \hat{v}_i\dots$ is the vector $\vec{v}$ with
the value of $v_i$ switched.
It is easy to see that
\begin{equation}
    \label{eq:h_commutation_relations}
    h_i \rho(\calF_j) = (-1)^{\delta_{ij}} \rho(\calF_j)h_i,
    \qquad h_ih_j = (-1)^{1+\delta_{ij}}h_jh_i.
\end{equation}
However, we need to show that $h_i\in \im \rho$
and that $\rho^{-1}(h_i)$ is a local operator supported
near the plaquette $P_i$.

\begin{lemma}
    \label{lem:separated_nested_commutator_vanishes}
    Suppose the plaquettes $P_a$ and $P_b$
    are separated by $100\ell$.
    Let $O = \prod_{c\in S} g_c^{x_c}$ with
    $x_c = \pm 1$ be an arbitrary
    finite product of $g_c$'s and their inverses.
    Then we have $[[O, g_a^{x_a}], g_b^{x_b}] = \one$
    for any integers $x_a, x_b$.
\end{lemma}

\begin{proof}
    We will prove by induction on $|S|$ that
    $[O, g_a^{x_a}]$ is supported on $\Supp(g_a)^{+30\ell}$,
    which implies the lemma as $P_a$ and $P_b$ are
    far separated.
    The result is clear if $|S| = 1$ from the bounded
    support of the $g_i$'s.
    For the inductive step, write $O = g_c^{x_c}O'$ and note that
    \begin{equation}
        \begin{aligned}
        [g_c^{x_c} O', g_a^{x_a}] &= g_c^{x_c}O'g_a^{x_a}
        O'^{-1}g_c^{-x_c} g_a^{-x_a} \\
        &= g_c^{x_c}O'g_a^{x_a}
        O'^{-1}g_a^{-x_a} g_c^{-x_c} [g_c^{x_c}, g_a^{x_a}]
        = g_c^{x_c} [O', g_a^{x_a}] g_c^{-x_c} 
        [g_c^{x_c},g_a^{x_a}].
        \end{aligned}
    \end{equation}
    By the inductive hypothesis, $[O',g_a^{x_a}]$
    is supported on $\Supp(g_a)^{+30\ell}$.
    Furthermore, $[O',g_a^{x_a}]$ commutes with all $\calF_i$,
    so by \ref{cor:Majorana_LTQO_v2}
    it equals some polynomial in the $\calF_i$'s.
    Conjugating this polynomial by $g_c^{x_c}$
    only changes the sign of $\calF_c$,
    but does not affect the operator's support.
    Hence $g_c^{x_c}[O',g_a^{x_a}]g_c^{-x_c}$ is supported on 
    $\Supp(g_a)^{+30\ell}$.
    Since $[g_c^{x_c}, g_a^{x_a}]$ is also supported on
    $\Supp(g_a)^{+30\ell}$, the induction is complete.
\end{proof}

\begin{lemma}
    \label{lem:far_g_h_anticommute}
    If the plaquettes $P_a$ and $P_b$ are separated by
    $100\ell$, then $h_a\rho(g_b) = -\rho(g_b)h_a$.
\end{lemma}

\begin{proof}
    To show that $h_a$ and $\rho(g_b)$ anticommute,
    we consider their actions on the basis vectors
    $\ket{\vec{v}}$.
    For the remainder of the proof, 
    we will omit the representation $\rho$;
    $g_i$ will implicitly mean $\rho(g_i)$ everywhere.
    The states $h_ag_b\ket{\vec{v}}$
    and $g_bh_a\ket{\vec{v}}$ both have definite eigenvalue
    on every $\calF_i$, so by \ref{cor:F_eigvals_determine_state},
    it suffices to show that
    $\bra{\vec{v}+\hat{e}_a+\hat{e}_b}h_ag_b\ket{\vec{v}}
    = -\bra{\vec{v}+\hat{e}_a+\hat{e}_b}g_bh_a\ket{\vec{v}}$,
    where $\hat{e}_a$ and $\hat{e}_b$ are binary
    vectors whose only nonzero position is $a$ or $b$.

    It is clear from the definition that
    $h_a$ is self-adjoint, so we have
    \begin{equation}
        \label{eq:matrix_elements}
        \begin{aligned}
            \bra{\vec{v}+\hat{e}_a+\hat{e}_b}h_ag_b\ket{\vec{v}}
            &= (-1)^{\sum_{i>a} (\vec{v}+\hat{e}_a+\hat{e}_b)_i}
            \bra{\vec{v}+\hat{e}_b}g_b\ket{\vec{v}} \\
            \bra{\vec{v}+\hat{e}_a+\hat{e}_b}g_bh_a\ket{\vec{v}}
            &= (-1)^{\sum_{i>a}v_i}
            \bra{\vec{v}+\hat{e}_a+\hat{e}_b}g_b
            \ket{\vec{v}+\hat{e}_a}.
        \end{aligned}
    \end{equation}
    The remainder of the proof will be calculating the ratio
    between these two quantities.

    \medskip
    
    \textit{Case 1:} $a > b$.
    In this case, the signs on the right in
    \ref{eq:matrix_elements} cancel.
    For convenience, 
    write $\ket{\vec{v}} = A g_a^{v_a} B g_b^{v_b} \ket{\vec{w}}$,
    where $A$ and $B$ consist of all $g_i^{v_i}$ for $i > a$
    and $b < i < a$, respectively,
    and $\ket{\vec{w}} = g_{b-1}^{v_{b-1}}\dots g_1^{v_1}\ket{\vec{0}}$.
    Then we have
    \begin{equation}
    \frac{
        \bra{\vec{v}+\hat{e}_a+\hat{e}_b} g_b \ket{\vec{v}+\hat{e}_a} 
    }{
        \bra{\vec{v}+\hat{e}_b} g_b \ket{\vec{v}}
    }
    =
    \frac{
        \bra{\vec{w}} g_b^{\dagger (1-v_b)} B^\dagger g_a^{\dagger (1-v_a)} A^\dagger \underline{g_b A} g_a^{1-v_a}B g_b^{v_b} \ket{\vec{w}} 
    }{
        \bra{\vec{w}} g_b^{\dagger (1-v_b)} B^\dagger g_a^{\dagger v_a} A^\dagger \underline{g_b A} g_a^{v_a}B g_b^{v_b} \ket{\vec{w}}
    }.
    \end{equation}
    First, we will write $g_bA = Ag_b[g_b^{-1}, A^{-1}]$,
    where $[g_b^{-1}, A^{-1}]$ commutes with $g_a$
    by \ref{lem:separated_nested_commutator_vanishes}.
    Replacing the underlined expression, we obtain
    \begin{equation}
    \frac{
        \bra{\vec{v}+\hat{e}_a+\hat{e}_b} g_b \ket{\vec{v}+\hat{e}_a} 
    }{
        \bra{\vec{v}+\hat{e}_b} g_b \ket{\vec{v}}
    } =
    \frac{
        \bra{\vec{w}} g_b^{\dagger (1-v_b)} B^\dagger g_a^{\dagger (1-v_a)}g_b g_a^{1-v_a}[g_b^{-1},A^{-1}] B g_b^{v_b} \ket{\vec{w}} 
    }{
        \bra{\vec{w}} g_b^{\dagger (1-v_b)} B^\dagger g_a^{\dagger v_a} g_b g_a^{v_a} [g_b^{-1}, A^{-1}] B g_b^{v_b} \ket{\vec{w}}
    }.
    \end{equation}
    Now we have $[g_b^{-1}, A^{-1}]Bg_b^{v_b} = 
    Bg_b^{v_b} \Phi(A,B,g_b)$,
    where $\Phi(A,B,g_b)$ is a nested commutator.
    Since $\Phi(A,B,g_b)$ commutes with all $\calF_i$'s,
    by \ref{cor:Majorana_LTQO_v2}
    it is a polynomial in the $\calF_i$'s,
    so $\Phi(A,B,g_b)\ket{\vec{w}}$ equals $\ket{\vec{w}}$
    up to a phase factor. This phase cancels in the numerator
    and denominator. Hence
    \begin{equation}
    \frac{
        \bra{\vec{v}+\hat{e}_a+\hat{e}_b} g_b \ket{\vec{v}+\hat{e}_a} 
    }{
        \bra{\vec{v}+\hat{e}_b} g_b \ket{\vec{v}}
    } =
    \frac{
        \bra{\vec{w}} g_b^{\dagger (1-v_b)} B^\dagger g_a^{\dagger (1-v_a)}\underline{g_b g_a^{1-v_a}} B g_b^{v_b} \ket{\vec{w}} 
    }{
        \bra{\vec{w}} g_b^{\dagger (1-v_b)} B^\dagger g_a^{\dagger v_a} \underline{g_b g_a^{v_a}} B g_b^{v_b} \ket{\vec{w}}
    }.
    \end{equation}
    Next, we note that $g_bg_a = -g_ag_b$ since $g_a$ and $g_b$
    are odd operators with disjoint support, so
    commuting the underlined $g_b$'s through $g_a^{1-v_a}$
    and $g_a^{v_a}$ will yield an overall $-1$.
    Following the same argument as above commuting
    $g_b$ through $B$, we obtain
    \begin{equation}
    \begin{aligned}
    \frac{
        \bra{\vec{v}+\hat{e}_a+\hat{e}_b} g_b \ket{\vec{v}+\hat{e}_a} 
    }{
        \bra{\vec{v}+\hat{e}_b} g_b \ket{\vec{v}}
    } &=
    - \frac{
        \bra{\vec{w}} g_b^{\dagger (1-v_b)} B^\dagger g_a^{\dagger (1-v_a)}g_a^{1-v_a}\underline{g_b B} g_b^{v_b} \ket{\vec{w}} 
    }{
        \bra{\vec{w}} g_b^{\dagger (1-v_b)} B^\dagger g_a^{\dagger v_a} g_a^{v_a} \underline{g_b B} g_b^{v_b} \ket{\vec{w}}
    } \\
    &= 
    - \frac{
        \bra{\vec{w}} g_b^{\dagger (1-v_b)} B^\dagger g_a^{\dagger (1-v_a)}g_a^{1-v_a} B g_b^{v_b+1} \Phi(B, g_b)\ket{\vec{w}} 
    }{
        \bra{\vec{w}} g_b^{\dagger (1-v_b)} B^\dagger g_a^{\dagger v_a} g_a^{v_a} B g_b^{v_b+1} \Phi(B, g_b) \ket{\vec{w}}
    } \\
    &= - \frac{
        \bra{\vec{w}} g_b^{\dagger (1-v_b)} B^\dagger g_a^{\dagger (1-v_a)}g_a^{1-v_a} B g_b^{v_b+1} \ket{\vec{w}} 
    }{
        \bra{\vec{w}} g_b^{\dagger (1-v_b)} B^\dagger g_a^{\dagger v_a} g_a^{v_a} B g_b^{v_b+1}\ket{\vec{w}}
    } = -1,
    \end{aligned}
    \end{equation}
    where $\Phi(B,g_b)$ is a group commutator which
    is some polynomial in the $\calF_i$'s.

    \medskip

    \textit{Case 2:} $a < b$. Now the signs on the right in
    \ref{eq:matrix_elements} are opposite.
    Following the previous case,
    we write $\ket{\vec{v}} = A g_b^{v_b} B 
    g_a^{v_a}\ket{\vec{w}}$,
    and start by commuting $g_b$ through $A$:
    \begin{equation}
    \begin{aligned}
    \frac{
        \bra{\vec{v}+\hat{e}_a+\hat{e}_b} g_b \ket{\vec{v}+\hat{e}_a} 
    }{
        \bra{\vec{v}+\hat{e}_b} g_b \ket{\vec{v}}
    }
    &=
    \frac{
        \bra{\vec{w}} g_a^{\dagger (1-v_a)} B^\dagger g_b^{\dagger (1-v_b)} A^\dagger \underline{g_b A} g_b^{v_b}B g_a^{1-v_a} \ket{\vec{w}} 
    }{
        \bra{\vec{w}} g_a^{\dagger v_a} B^\dagger g_b^{\dagger (1-v_b)} A^\dagger \underline{g_b A} g_b^{v_b}B g_a^{v_a} \ket{\vec{w}}
    }\\
    & = 
    \frac{
        \bra{\vec{w}} g_a^{\dagger (1-v_a)} B^\dagger g_b^{\dagger (1-v_b)} A^\dagger A g_b \underline{[g_b^{-1},A^{-1}]g_b^{v_b}B} g_a^{1-v_a} \ket{\vec{w}} 
    }{
        \bra{\vec{w}} g_a^{\dagger v_a} B^\dagger g_b^{\dagger (1-v_b)} A^\dagger A g_b \underline{[g_b^{-1},A^{-1}] g_b^{v_b}B} g_a^{v_a} \ket{\vec{w}}
    } \\
    & = \frac{
        \bra{\vec{w}} g_a^{\dagger (1-v_a)} B^\dagger g_b^{\dagger (1-v_b)} g_b^{1+v_b}B \underline{\Phi(A,B,g_b) g_a^{1-v_a}} \ket{\vec{w}} 
    }{
        \bra{\vec{w}} g_a^{\dagger v_a} B^\dagger g_b^{\dagger (1-v_b)} g_b^{1+v_b}B \underline{\Phi(A,B, g_b) g_a^{v_a}} \ket{\vec{w}}
    } \\
    & = \frac{
        \bra{\vec{w}} g_a^{\dagger (1-v_a)} B^\dagger g_b^{\dagger (1-v_b)} g_b^{1+v_b}B g_a^{1-v_a} \ket{\vec{w}} 
    }{
        \bra{\vec{w}} g_a^{\dagger v_a} B^\dagger g_b^{\dagger (1-v_b)} g_b^{1+v_b}B g_a^{v_a} \ket{\vec{w}}
    }.
    \end{aligned}
    \end{equation}
    Here $\Phi(A,B,g_b)$ is a nested commutator
    coming from commuting $[g_b^{-1},A^{-1}]$
    through $g_b^{v_b}B$.
    In the last line, we've used
    $[\Phi(A,B,g_b),g_a] = \one$, which follows from 
    \ref{lem:separated_nested_commutator_vanishes},
    and the fact that $\Phi(A,B,g_b)$ is a polynomial in $\calF_i$'s.

    If $v_b = 0$, we are already done:
    all the operators cancel and the ratio equals $+1$.
    Otherwise, we have
    \begin{equation}
    \begin{aligned}
    \frac{
        \bra{\vec{v}+\hat{e}_a+\hat{e}_b} g_b \ket{\vec{v}+\hat{e}_a} 
    }{
        \bra{\vec{v}+\hat{e}_b} g_b \ket{\vec{v}}
    } &= 
    \frac{
        \bra{\vec{w}} g_a^{\dagger (1-v_a)} B^\dagger \underline{g_b^{2}B} g_a^{1-v_a} \ket{\vec{w}} 
    }{
        \bra{\vec{w}} g_a^{\dagger v_a} B^\dagger \underline{g_b^{2}B} g_a^{v_a} \ket{\vec{w}}
    } \\
    &= \frac{
        \bra{\vec{w}} g_a^{\dagger (1-v_a)} B^\dagger B g_b^2 \underline{[g_b^{-2}, B^{-1}] g_a^{1-v_a}} \ket{\vec{w}} 
    }{
        \bra{\vec{w}} g_a^{\dagger v_a} B^\dagger B g_b^2 \underline{[g_b^{-2}, B^{-1}] g_a^{v_a}} \ket{\vec{w}}
    } \\
    &= \frac{
        \bra{\vec{w}} g_a^{\dagger (1-v_a)} \underline{g_b^2 g_a^{1-v_a}} \ket{\vec{w}} 
    }{
        \bra{\vec{w}} g_a^{\dagger v_a} \underline{g_b^2 g_a^{v_a}} \ket{\vec{w}}
    } = 1,
    \end{aligned}
    \end{equation}
    where $[g_b^{-2},B^{-1}]$ commutes with $g_a$
    by \ref{lem:separated_nested_commutator_vanishes}
    and hence produces a phase factor that cancels.
    In the last line, we note that $[g_b^2,g_a] = 1$
    since $g_a$ and $g_b$ are far separated.
    Thus, including the sign from \ref{eq:matrix_elements},
    we see that 
    $\bra{\vec{v}+\hat{e}_a+\hat{e}_b}h_ag_b\ket{\vec{v}}
    = -\bra{\vec{v}+\hat{e}_a+\hat{e}_b}g_bh_a\ket{\vec{v}}$.
\end{proof}

\begin{lemma}
    \label{lem:h_conjugation_is_automorphism}
    Conjugation by $h_b$ is an automorphism of $\rho(\calC)$.
\end{lemma}

\begin{proof}
    We already know that
    $h_b \rho(\calF_a) h_b = (-1)^{\delta_{a,b}}\rho(\calF_a)$,
    so it suffices to show that
    $h_b \rho(g_a) h_b \in \rho(\calC)$ for every $a$, $b$.
    Fix two plaquettes $P_a$ and $P_b$.
    The state $\rho(g_a^{-1})h_b\rho(g_a)h_b^{-1} \ket{\vec{v}}$
    has the same $\calF_i$ eigenvalue as $\ket{\vec{v}}$
    for all $i$, so by \ref{cor:F_eigvals_determine_state},
    \begin{equation}
        \rho(g_a^{-1})h_b\rho(g_a)h_b^{-1} \ket{\vec{v}}
        = \phi(a,b,\vec{v}) \ket{\vec{v}}
    \end{equation}
    for some phase $\phi(a,b,\vec{v})$.

    We claim that $\phi(a,b,\vec{v})$ only depends on the
    bits of $\vec{v}$ near $a$: that is, if a plaquette $P_i$
    is at least $200\ell$ away from $P_a$, then
    $\phi(a,b,\vec{v}) = \phi(a,b,\vec{v}+\hat{e}_i)$.
    If $P_a$ and $P_b$ are separated by $100\ell$, then
    $\rho(g_a)$ and $h_b$ anticommute by \ref{lem:far_g_h_anticommute},
    so $\phi(a,b,\vec{v}) = -1$ for all $\vec{v}$.
    Otherwise, $P_a$ and $P_b$ are nearby, so by triangle
    inequality $P_i$ is separated by at least $100\ell$
    from both of them. Then $\rho(g_i)$ anticommutes with both
    $\rho(g_a)$ and $h_b$, so $\rho(g_i)$ 
    commutes with $\rho(g_a^{-1})h_b\rho(g_a)h_b^{-1}$.
    Now using the fact that
    $\rho(g_i)\ket{\vec{v}} = 
    e^{\ii\theta}\ket{\vec{v}+\hat{e}_i}$
    by \ref{cor:F_eigvals_determine_state}, we have
    \begin{equation}
    \begin{aligned}
        \phi(a,b,\vec{v})\ket{\vec{v}+\hat{e}_i}
        &= \phi(a,b,\vec{v})e^{-\ii\theta}\rho(g_i) \ket{\vec{v}} 
        = e^{-\ii\theta} \rho(g_i)
        [\phi(a,b,\vec{v})\ket{\vec{v}}]\\
        &= e^{-\ii\theta} \rho(g_i) [\rho(g_a^{-1})h_b
        \rho(g_a)h_b^{-1} \ket{\vec{v}}] 
        = \rho(g_a^{-1})h_b\rho(g_a)h_b^{-1}
        [e^{-\ii\theta} \rho(g_i) \ket{\vec{v}}] \\
        &= \rho(g_a^{-1})h_b\rho(g_a)
        h_b^{-1} \ket{\vec{v}+\hat{e}_i}
        = \phi(a,b,\vec{v}+\hat{e}_i)\ket{\vec{v}+\hat{e}_i},
    \end{aligned}
    \end{equation}
    proving the claim.

    Let $I = \{i_1, \dots, i_k\}$ be the set of indices
    $i$ such that $P_i$ is within $200\ell$ of $P_a$.
    For a bit string $f\in \FF_2^{k}$, define
    the projector
    \begin{equation}
        \Pi_f = \prod_{j = 1}^k \frac{1+(-1)^{f_j} \calF_{i_j}}{2}
    \end{equation}
    and the binary vector $\vec{v}_f = \sum_j f_j \hat{e}_{i_j}$,
    which has a $1$ exactly in the indices
    $i_j$ where $f_j = 1$.
    Then by construction, we have
    \begin{equation}
        \rho(g_a^{-1})h_b\rho(g_a)h_b^{-1} \ket{\vec{v}}
        = \left[\sum_f \rho(\Pi_f) 
        \phi(a,b,\vec{v}_f)\right] \ket{\vec{v}}
    \end{equation}
    for all $\ket{\vec{v}}$.
    Hence $\rho(g_a^{-1})h_b\rho(g_a)h_b^{-1} =
    \sum_f \rho(\Pi_f) \phi(a,b,\vec{v}_f)$,
    so $h_b\rho(g_a)h_b^{-1}\in \rho(\calC)$.
\end{proof}

\begin{lemma}
    \label{lem:h_is_well_defined}
    The operator $h_b$ is an element of $\rho(\calC)$.
    The preimage $\rho^{-1}(h_b)$ is odd and supported
    within $200\ell$ of the plaquette $P_b$.
\end{lemma}

\begin{proof}
    Recall that $\rho$ is faithful since $\calC$ is simple.
    Then by \ref{lem:h_conjugation_is_automorphism},
    conjugation by $h_b$ yields an automorphism
    \begin{equation}
        \tau: \calC \xrightarrow{\;\rho\;}\rho(\calC)
        \xrightarrow{h_b(\bullet)h_b^{-1}} \rho(\calC)
        \xrightarrow{\rho^{-1}}\calC.
    \end{equation}
    Furthermore, by \cite[Lemma 4.23]{paper1},
    $\fMat(\ZZ^2, r) \cong \calC \otimes 
    \tilde{\varphi}(\psi^{-1}(\Mat(\ZZ^2,q)))$,
    so $\tilde{\tau} = \tau\otimes\id$ is an
    automorphism on the entire algebra $\fMat(\ZZ^2, r)$.

    Let $R$ be the ball of radius $200\ell$
    centered at plaquette $P_b$.
    By \ref{lem:LTQO_and_flippers_generate_all} and \ref{lem:far_g_h_anticommute},
    $\tilde{\tau}$ acts exactly
    as the fermion parity automorphism outside $R$,
    so $\tilde{\tau}$ restricts to an
    automorphism on $\fMat(R, r)$.
    Let $S = R^{+10}$ (in lattice units) be a slightly enlarged region;
    then $\tilde{\tau}$ also restricts to an automorphism
    on $\fMat(S,r)$, which is even.
    Applying Skolem-Noether and \cite[Lemma 2.29]{paper1},
    we see that $\tilde{\tau}|_S$ is conjugation by a
    homogeneous unitary $u_b\in \fMat(S,r)$.
    
    We claim that $u_b$ is odd.
    Let $\calF$ be the product of all $\calF_i$
    over all plaquettes $P_i$ on $S^{+10}$,
    which is the product of $\ii\gamma \gamma'$ on every site
    on $S^{+10}$ and qubit terms
    on the boundary of $S^{+10}$.
    (This is the same argument as in
    the odd case of \ref{lem:Majorana_LTQO}.)
    Since $u_b$ is supported on $S$,
    we just need to show that $u_b$ anticommutes
    with $\calF$.
    Conjugation by $u_b$ reproduces
    $\tilde{\tau}|_S$, so we have: 
    \begin{itemize}
        \item $u_b$ anticommutes with $\calF_b$,
        \item $u_b$ commutes with all other $\calF_a$
        supported on $S$, and
        \item $u_b$ commutes with all even operators
        supported on $S\setminus R$.
    \end{itemize}
    Furthermore, $u_b$ commutes with all even operators
    supported on $\ZZ^2\setminus S$.
    Now each $\calF_i$ comprising $\calF$ intersecting
    the boundary of $S$ is the product of
    an even operator supported on $\ZZ^2\setminus S$
    and an even operator supported on $S$
    (the fermionic part of $\calF_i$ is the on-site bilinear $\ii\gamma\gamma'$),
    so $u_b$ commutes with these $\calF_i$ too.
    Hence $u_b$ commutes with all $\calF_i$ in $\calF$
    except $\calF_b$, which implies that $u_b$ is odd.
    In particular, conjugation by $u_b$ reproduces
    the action of $\tilde{\tau}$ on the entire lattice.
    
    Finally, as $\tilde{\tau}$ acts by identity on
    $\langle \calX_s, \calZ_s\rangle$,
    $u_b$ commutes with all $\calX_s$ and $\calZ_s$,
    and hence $u_b\in \calC$.
    By construction, $h_b \rho(u_b^{-1})\in \End(V)$
    commutes with $\rho(\calC)$,
    so we must have $h_b\rho(u_b^{-1})\in \CC\one$
    by \ref{lem:Commutant_of_C_in_EndV_is_trivial}.
    Thus $h_b \in \rho(\calC)$, and $\rho^{-1}(h_b)$ equals
    $u_b$ up to a constant,
    which by definition is supported on $S$.
    It is in fact supported on $R\subseteq S$
    since $u_b$ fermionically commutes with
    $\fMat(S\setminus R, r)$.
\end{proof}

\begin{theorem}
    \label{thm:phi_H3F_disentangled}
    There is a $2\dd$ fermionic QCA
    $\alpha:\fMat(\ZZ^2,r)\to \fMat(\ZZ^2,r)$
    that disentangles $\tilde{\varphi}(H_{3F})$.
\end{theorem}

\begin{proof}
    From \ref{eq:h_commutation_relations} and
    \ref{lem:h_is_well_defined}, the algebras
    $\calD_i = \langle \calF_i, \rho^{-1}(h_i)\rangle\cong \FermionPlus{1}{1}$
    are locally supported and mutually fermionically commuting.
    We also know that the algebras
    $\langle \calX_s, \calZ_s\rangle
    \cong \FermionPlus{q(s)}{0}$
    commute with all the $\calD_i$'s.
    Furthermore, \ref{lem:LTQO_and_flippers_generate_all}
    implies that these algebras
    generate all of $\fMat(\ZZ^2,r)$, so
    \begin{equation}
        \bigotimes_i \calD_i \otimes
        \tilde{\varphi}(\psi^{-1}(\Mat(\ZZ^2,q)))
        = \fMat(\ZZ^2,r).
    \end{equation}
    Hence there is a bounded-spread isomorphism
    \begin{equation}
    \begin{aligned}
        \tau:
        &\fMat(\ZZ^2,\FermionPlus{1}{1})\otimes \Mat(\ZZ^2,q) \\
        &\qquad \qquad \xrightarrow{\; \sim \;}
        \fMat(\ZZ^2,r) = \fMat(\ZZ^2,\FermionPlus{1}{1})
        \otimes \Mat(\ZZ^2,2^2p')
    \end{aligned}
    \end{equation}
    obtained by sending each $\FermionPlus{1}{1}$
    to some $\calD_i$ and applying
    $\tilde{\varphi}\circ \psi^{-1}$ to $\Mat(\ZZ^2,q)$.
    The inverse~$\tau^{-1}$ is also bounded spread.

    We claim that there is a bounded-spread isomorphism
    $\Mat(\ZZ^2,q)\cong \Mat(\ZZ^2, 2^2p')$ with bounded-spread inverse.
    Recall that $p'$ and $q$ are translation-invariant
    on a $K\ell\times K\ell$ unit cell for some large $K > 0$.
    So, it suffices to show that the dimension~$D$ of the algebra
    on a unit cell is the same for $q$ and $2^2 p'$.
    For an $n \times n$ grid of unit cells,
    the log of the dimension is $n^2 \log D$.
    The bounded-spread isomorphism~$\tau$
    embeds this grid of~$\fMat(\ZZ^2,\FermionPlus{1}{1})\otimes \Mat(\ZZ^2,q)$ into~$\fMat(\ZZ^2,\FermionPlus{1}{1})\otimes \Mat(\ZZ^2,2^2 p')$,
    giving an inequality $n^2 \log D(q) \le n^2 \log D(2^2 p') + O(n)$
    where the constant hidden in $O(n)$ depends on the spread of~$\tau$.
    Similarly, we have $n^2 \log D(2^2 p') \le n^2 \log D(q) + O(n)$ since $\tau^{-1}$ is bounded spread.
    This must be true for all~$n$, forcing $D(q) = D(2^2 p')$.
    Thus, there is an isomorphism
    $\chi: \Mat(\ZZ^2,q)\xrightarrow{\; \sim\; }
    \Mat(\ZZ^2, 2^2p')$
    with spread at most $K\ell$ (in the $\ell^\infty$ metric)
    that rearranges the local algebras within each unit cell.

    The desired QCA is $\alpha = (\id\otimes\chi)\circ\tau^{-1}$,
    which sends
    each $\calD_i$ to a single-site $\FermionPlus{1}{1}$
    in $\fMat(\ZZ^2,r)$ and
    $\tilde{\varphi}\circ \psi^{-1}(\Mat(\ZZ^2,q))$
    to $\Mat(\ZZ^2, 2^2p')$.
    This map and its inverse have bounded spread
    since each $\calD_i$ is supported near~$P_i$ and $\chi$, $\psi^{\pm 1}$, and $\tilde\varphi$ have bounded spread,
    so $\alpha$ is a QCA with $\alpha(\calF_1^P) = \ii \gamma^P \gamma'^P$.
\end{proof}

\section{Removal of the shift QCA}
\label{sec:removingShiftQCA}

We are ready to apply the
structure theorem~\ref{thm:fQCAStructure2d}
to the fermionic QCA in~\ref{thm:phi_H3F_disentangled}.
Our goal will be to pull back the circuit part
of the QCA to the bosonic system to derive a contradiction.
First, however, we must deal with the shift
portion of the QCA. That is the focus of this section.

First, we prove a result about the structure of shift
QCAs on Majorana operators.
The next two results (\ref{lem:ObjectPermutationIsSitePermutation}, \ref{lem:MajoranaShiftOnPowerOfTwo})
are extensions of \cite[Lemma 3.24]{nta3}
to arbitrary powers of~$2$.

\begin{lemma}
    \label{lem:ObjectPermutationIsSitePermutation}
    Let $I_k = \{1,2,\ldots,2^k\}$.
    Let $\tau$ be a bounded spread permutation of $\ZZ^2 \times I_k$:
    there exists~$\ell > 0$ such that 
    for every~$v \in \ZZ^2, i \in I_k$, 
    the image $\tau(v,i)$ sits on a site (the $\ZZ^2$ component) 
    within distance $\ell$ of~$v$.
    Then, there is a finite depth circuit
    $\mathfrak{C}$ of permutations such that
    $\mathfrak{C}\circ \tau$ acts by identity on the~$I_k$ component,
    i.e.~$\mathfrak C \circ \tau = \sigma \times \id$
    for a bounded spread permutation $\sigma : \ZZ^2 \to \ZZ^2$.
\end{lemma}

\begin{proof}
    We will view $\tau$ as a permutation on a system
    with $2^k$ objects per site.
    We construct a circuit $\mathfrak{C}$
    such that $\mathfrak{C}\circ \tau$ maps the objects at
    site $v$ to the objects at a single site $\sigma(v)$;
    then one final on-site permutation will yield $\sigma \times \id$.
    The construction goes by induction on~$k$,
    so the bound on the spread will be exponential in~$k$.
    For the base case $k = 0$,
    there is only one point per site,
    so we can take $\mathfrak{C}$ to be the identity.

    Tile the plane with hexagons of side length~$100\ell$,
    and consider a simplicial complex with $0$-cells being
    hexagons, $1$-cells corresponding to neighboring
    hexagons, and $2$-cells as triples of hexagons
    meeting at a point.
    For a bounded spread permutation $\tau$, a vertex $v \in \ZZ^2$,
    and region $R \subset \ZZ^2$, let $N(\tau, v, R)$ be the
    number of $\tau(v,i)$ landing in~$R$.
    Then, $\tau$ defines a $1$-chain~$C$ with $\ZZ/2$ coefficients
    as follows: for neighboring hexagons $H$ and $H'$,
    we assign a coefficient
    \begin{equation}
        \label{eq:1_chain}
        \sum_{v \in \ZZ^2} N(\tau, v, H) N(\tau, v, H') \bmod 2,
    \end{equation}
    which equals the parity of the number of sites $v$
    for which $\tau$ sends an odd number of objects from~$v$
    to both~$H$ and~$H'$.
    The sum contains only finitely many nonzero terms.
    We claim that $C$ does not have any $0$-boundary:
    $C$ is a $1$-cycle.
    Indeed, the coefficient of a $0$-cell~$H \in \partial C$ is
    \begin{align}
        \sum_{H' \,:\, H' \neq H} \sum_v N(\tau,v,H)N(\tau,v,H')
        &=
        \sum_v N(\tau,v,H) \sum_{H' : \text{all}} N(\tau,v,H')
        - \sum_v N(\tau,v,H)^2  \nonumber \\
        &\equiv 
        \sum_v N(\tau,v,H) \abs{I_k} - \sum_v N(\tau,v,H) \pmod 2 \\
        &\equiv
        (\abs{I_k} - 1) (\abs{I_k} \abs{H})
        \equiv 0 \pmod 2 \, . \nonumber
    \end{align}
    (If the number of objects per site is uniform,
    this is always $0 \bmod 2$.)

    Consider a $2$-cell corresponding to a triple of hexagons $H_1$, $H_2$, $H_3$
    meeting at a point $P$. 
    Let $v_1$, $v_2$, $v_3$ be three
    sites near $P$ with $v_j\in H_j^{-\ell}$ such that
    $d(P, v_j) < 3\ell$,
    as shown in \autoref{fig:hexagon_cycle}.
    Since $\tau$ has spread $\ell$, $\tau(v_j,i)$
    stays within the hexagon $H_j$ for all~$i$,
    so we have $N(\tau, v_j, H_j) = 2^k$.
    Now consider the effect of a cyclic permutation
    $t : \tau(v_1,1) \mapsto \tau(v_2,1) \mapsto \tau(v_3,1) \mapsto \tau(v_1,1)$
    on the $1$-cycle~$C$.
    After this order-3 permutation,
    $N(t \circ \tau, v_1, H_1) = 2^k - 1$
    and $N( t \circ \tau, v_1, H_2) = 1$,
    so $v = v_1$ contributes~$1$ instead of~$0$
    to the coefficient of~$(H_1, H_2)$ in~\ref{eq:1_chain}.
    Similarly, the coefficients of~$(H_2, H_3)$
    and~$(H_3, H_1)$ also change by~$1$.
    Hence composing~$t$ with~$\tau$ modifies~$C$
    by the boundary of the $2$-cell.
    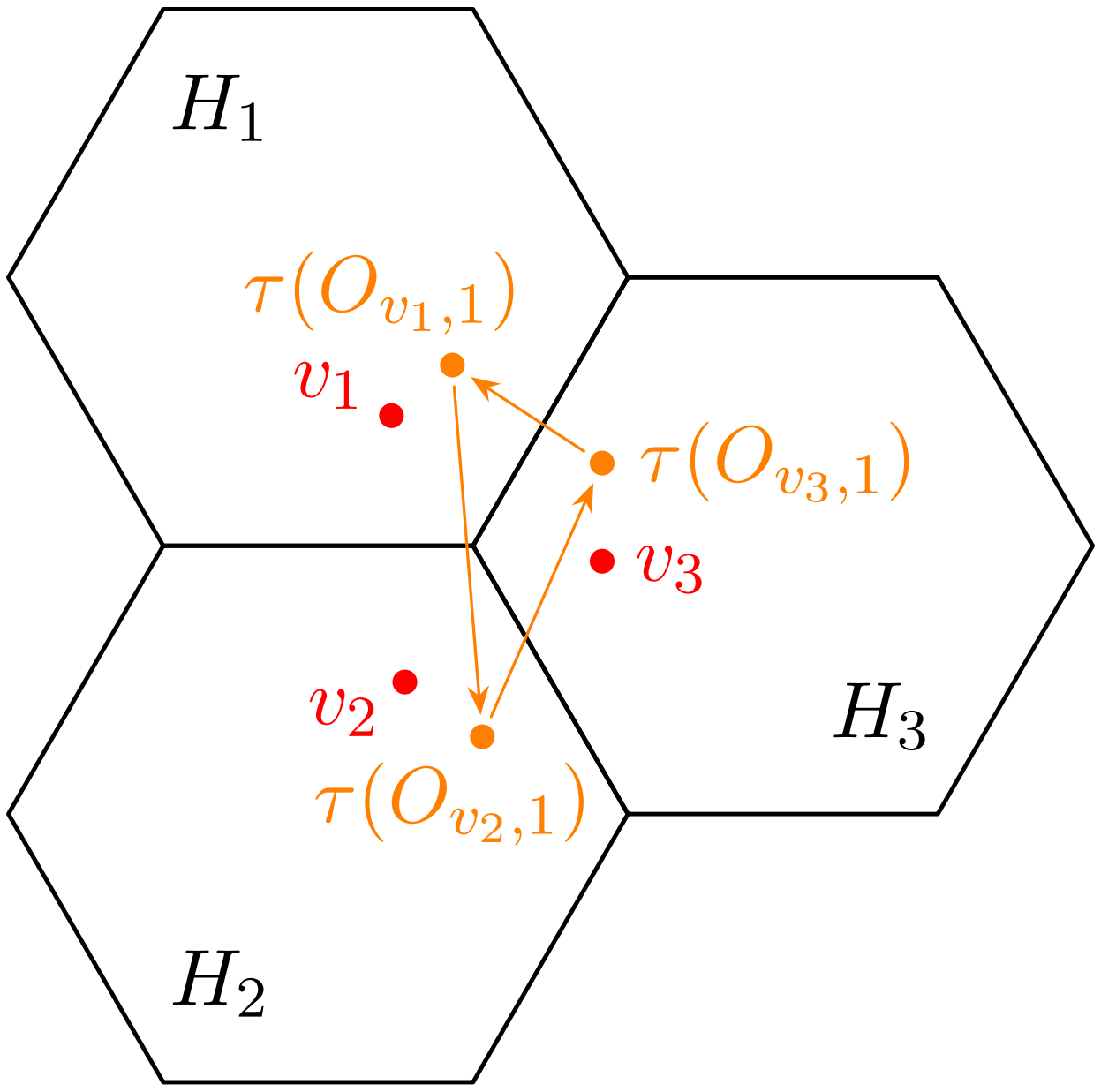
\begin{figure}
        \centering
        \begingroup
            \resizebox{0.5\linewidth}{!}{\begin{tikzpicture}[line join=round,line cap=round,
                    every node/.append style={scale=2}]

  \def\s{3}                                   
  \newcommand{\hexagon}[1]{
    \draw[very thick,shift={#1}]
      (0:\s) -- (60:\s) -- (120:\s) -- (180:\s) -- (240:\s) -- (300:\s) -- cycle;}

  \hexagon{(0, 2.598)}    
  \hexagon{(0,-2.598)}    
  \hexagon{(4.5, 0)}      

  \node at (-0.95, 4.24) {$H_1$};   
  \node at (-0.95,-4.24) {$H_2$};   
  \node at ( 5.45,-1.65) {$H_3$};   

  \coordinate (T)  at (1.500, 0.000);   
  \coordinate (v1) at (0.710, 1.260);   
  \coordinate (v2) at (0.840,-1.320);   
  \coordinate (v3) at (2.750,-0.150);   
  \coordinate (t1) at (1.300, 1.750);   
  \coordinate (t2) at (1.590,-1.850);   
  \coordinate (t3) at (2.750, 0.800);   

  \foreach \p in {v1,v2,v3}{\fill[red] (\p) circle (0.12);}

  \node[red] at ( 0.10, 1.55) {$v_1$};
  \node[red] at ( 0.25,-1.62) {$v_2$};
  \node[red] at ( 3.42,-0.23) {$v_3$};

  \foreach \p in {t1,t2,t3}{\fill[orange] (\p) circle (0.12);}

  \node[orange] at ( 0.62, 2.45) {$\tau(O_{v_1,1})$};   
  \node[orange] at ( 1.30,-2.50) {$\tau(O_{v_2,1})$};   
  \node[orange] at ( 4.45, 0.80) {$\tau(O_{v_3,1})$};   

  \begin{scope}[orange,thick,-{Stealth[length=8pt]},shorten >=6pt,shorten <=6pt]
    \draw (t3) -- (t1);
    \draw (t1) -- (t2);
    \draw (t2) -- (t3);
  \end{scope}

\end{tikzpicture}}
        \endgroup
        \caption{Modifying the $1$-cycle by a boundary
        of a $2$-cell.}
        \label{fig:hexagon_cycle}
    \end{figure}

    Since we are working on the plane~$\ZZ^2$ with $\ZZ/2$ coefficients,
    there is a $2$-chain over~$\ZZ/2$
    whose boundary is~$C = C(\tau)$
    (here $C$ may have infinitely many nonzero coefficients;
    every locally finite $1$-cycle on the plane bounds a locally finite $2$-chain).
    Hence we may compose $\tau$ with a depth-$1$
    circuit of cycles~$\mathfrak{C}_1$
    such that the $1$-cycle corresponding to
    $\mathfrak{C}_1\circ \tau$ is zero $\bmod\,\,2$.
    This is to say that
    for any two neighboring hexagons~$H$ and~$H'$,
    there must be an even number of sites,
    say $\{v_1, \dots, v_{2n}\}$,
    with $N(\mathfrak{C}_1\circ \tau, v_j, H)
    \equiv N(\mathfrak{C}_1\circ \tau, v_j, H')
    \equiv 1 \bmod 2$.
    Now pair them up $(v_1, v_2)$, \dots, $(v_{2n-1}, v_{2n})$
    and swap $(\mathfrak{C}_1\circ\tau)(v_1,i)$ in~$H$
    with $(\mathfrak{C}_1\circ\tau)(v_2,i')$ in~$H'$,
    and similarly for the other pairs.
    Performing this set of swaps for all $1$-cells $(H, H')$,
    we obtain depth-$1$ circuit $\mathfrak{C}_2$
    such that
    \begin{equation}
        N(\mathfrak{C}_2\circ \mathfrak{C}_1\circ \tau, v, H)
        \cdot N(\mathfrak{C}_2\circ \mathfrak{C}_1\circ \tau, v, H')
        \equiv 0\bmod 2 \label{eq:HHPrimeShared}
    \end{equation}
    for all~$v$ and~$(H,H')$.

    We claim that $N(\mathfrak C_2 \circ \mathfrak C_1 \circ \tau, v, H) \equiv 0 \bmod 2$ for all~$v$ and~$H$.
    Because the spread is sufficiently bounded,
    for a given $v$,
    $N(\mathfrak{C}_2\circ \mathfrak{C}_1\circ \tau, v, H)$
    can be nonzero for at most $3$ hexagons~$H$.
    Then an even number of objects on~$v$
    are distributed by $\mathfrak{C}_2\circ \mathfrak{C}_1\circ \tau$ across at most $3$ hexagons, 
    which are pairwise neighbors.
    If the objects on~$v$ are all mapped into $1$ hexagon,
    our assertion is true.
    If they are shared between exactly $2$ hexagons $H,H'$,
    which must be neighbors,
    then the shares of $H,H'$ must have the same parity, which must be even by~\ref{eq:HHPrimeShared}.
    If they are shared by exactly $3$ hexagons,
    one hexagon must receive an even share,
    and the remaining two hexagons,
    which must be neighboring,
    are destined to each have an even share
    by~\ref{eq:HHPrimeShared} again.
    
    Since there are now an even number of objects
    from each vertex in each hexagon,
    we can apply a permutation within each hexagon
    $\mathfrak{C}_3$ that pairs them up on single sites,
    so that
    $N(\mathfrak{C}_3\circ \mathfrak{C}_2\circ\mathfrak{C}_1
    \circ\tau, v, \{v'\})\equiv 0\pmod 2$ for all~$v$ and~ $v'$.
    Merge these pairs into single objects,
    yielding a system with $2^{k-1}$ objects per site.
    Each merged object comes from an original site
    supported within $200\ell$ of its current location.
    Thus we may apply the inductive hypothesis to conclude.
\end{proof}

\begin{definition}[{\cite{paper1}}]
    \label{def:primitive_shift}
    A primitive fermionic algebra is
    either $\FermionMinus{1}$
    or $\FermionPlus{p}{0}$ (the $p \times p$ ungraded matrix algebra) for an odd prime~$p$.
    A primitive shift is a bounded spread automorphism of~$\fMat(\ZZ^\dd)$ such that
    for every site there exists a graded tensor decomposition of the single-site
    algebra into primitive algebras
    such that the image of each primitive algebra is supported on a site.
\end{definition}

\begin{corollary}
    \label{lem:MajoranaShiftOnPowerOfTwo}
    Let $\alpha_S$ be a primitive shift QCA on
    $\fMat(\ZZ^2,\FermionMinus{1}^{\otimes 2^k})$,
    the algebra with $2^k$ Majorana operators per site.
    Then there is a circuit $\mathfrak{C}$ with even gates
    such that $\mathfrak{C}\circ \alpha_S$
    implements a permutation of the sites.
\end{corollary}

\begin{proof}
    By the definition of a primitive shift, we can write
    $\fMat(\{v\}) = \langle \gamma_{v,1},\dots, \gamma_{v,2^k}\rangle$,
    where $\alpha_S(\gamma_{v,i})$ is supported on
    a single site for all $v$, $i$.
    The pre-image of $\fMat(\{v\})$ must then
    be generated by $2^k$ nearby Majorana operators
    $\gamma_{v_j, i_j}$, and so
    \begin{equation}
        \langle \gamma_{v,1},\dots, \gamma_{v,2^k}\rangle
        = \fMat(\{v\})\cong \bigotimes_{j=1}^{2^k}
        \langle \alpha_S(\gamma_{v_j, i_j})\rangle.
    \end{equation}
    In particular, there is an on-site automorphism
    $\beta_v$ sending each $\alpha_S(\gamma_{v_j,i_j})$
    to $\gamma_{v,j}$.
    By \ref{thm:LocalAutoLayerIsCircuit},
    $\bigotimes_v \beta_v$ is a circuit $\mathfrak{C}_1$
    with even gates such that $\mathfrak{C}_1\circ \alpha_S$
    implements a bounded spread permutation of the
    Majorana operators $\gamma_{v,i}$.
    Our goal is to find another circuit
    $\mathfrak{C}_2$ and a bounded spread site permutation
    $\sigma: \ZZ^2\to \ZZ^2$ such that
    $(\mathfrak{C}_2\circ \mathfrak{C}_1\circ \alpha_S)(\gamma_{v,i}) = \gamma_{\sigma(v),i}$
    for all $v$, $i$. But this is exactly accomplished
    by \ref{lem:ObjectPermutationIsSitePermutation}.
    The circuit of Majorana permutations is a
    unitary circuit of even gates by
    \ref{thm:LocalAutoLayerIsCircuit}.
\end{proof}

Recall that $\fMat(\ZZ^2,r) = \fMat(\ZZ^2,\FermionPlus{1}{1})
\otimes \Mat(\ZZ^2, 2^2)\otimes \Mat(\ZZ^2,p')$
has two Majorana operators at every site $v$,
which we denote $\gamma_v$ and $\gamma_v'$.
By \ref{thm:TranslationInvariantISAHasBoundedAncillas},
we have chosen $p'$ to be uniformly bounded,
so we may add in more qubit stabilization
(i.e., increasing $p'$ where needed)
such that
each single-site algebra of~$\fMat(\ZZ^2,r)$ 
consists of $2^k$ Majorana algebras
tensored with an odd-dimensional algebra
for some $k$ (independent of the site).
This stabilization can be fixed at the outset in~\S\ref{sec:three-fermion},
periodically with the same unit cell,
before $\psi$ and $\alpha$ are constructed.

\begin{lemma}
    \label{lem:ShiftBecomesSitePermutation}
    Let $\alpha_S$ be a primitive shift QCA
    on $\fMat(\ZZ^2, r)$.
    Then there exists a circuit of even gates $\mathfrak{C}$
    such that: for every site $v$,
    $\mathfrak{C}\circ \alpha_S$ maps
    $\ii \gamma_v \gamma_v'$
    to $\ii \gamma_{v'}\gamma_{v'}'$ on some site $v'$.
\end{lemma}

\begin{proof}
    Since $\alpha_S$ is a primitive shift,
    for every site $v$ there exists an isomorphism
    \begin{equation}
        \phi_v: \fMat(\{v\}, r(v)) \to 
        \FermionMinus{1}^{\otimes 2^k}
        \otimes \Mat(3)^{\otimes k_3}
        \otimes \Mat(5)^{\otimes k_5}\otimes \cdots,
    \end{equation}
    where the image of each tensor factor under
    $\alpha_S$ is supported on a single site.
    Under $\phi_v$, the pre-image of the on-site fermion parity
    operator, the product of $2^k$ Majorana operators
    on the right side, will be $\pm \ii \gamma_v \gamma_v'$;
    choose $\phi_v$ so that this sign is $+$ for all $v$.

    By the same argument as in the proof of
    \ref{lem:MajoranaShiftOnPowerOfTwo},
    up to a circuit $\alpha_S$ decomposes
    as a Majorana shift on
    $\fMat(\ZZ^2, \FermionMinus{1}^{\otimes 2^k})$
    tensor a shift on the odd-dimensional bosonic algebras.
    Applying \ref{lem:MajoranaShiftOnPowerOfTwo},
    we can find a circuit $\mathfrak{C}$ such that
    $\mathfrak{C}\circ \alpha_S$ implements a site
    permutation on $\fMat(\ZZ^2, \FermionMinus{1}^{\otimes 2^k})$.
    Hence $\mathfrak{C}\circ \alpha_S$
    will permute the on-site fermion parity operators $\ii \gamma_v \gamma'_v$.
\end{proof}

\section{Existence of a nontrivial invertible subalgebra}
\label{sec:nontrivialISA}

Since $\fMat(\ZZ^2,r)$ has a Majorana operator
at every site, the disentangling
QCA $\alpha$ in \ref{thm:phi_H3F_disentangled}
is a circuit $\alpha_C$ of local automorphisms
composed with a primitive shift $\alpha_S$
by \ref{thm:fQCAStructure2d}:
$\alpha = \alpha_S\circ \alpha_C$.
Then by~\ref{thm:LocalAutoLayerIsCircuit}
and~\ref{rem:LocalAutoCircuitHigherD},
the circuit $\alpha_C$
corresponds to conjugation by a circuit~$\mathfrak{C}$ of
even unitary gates.
Note that $\alpha_S^{-1}$ is again a primitive shift:
the images under~$\alpha_S$ of the primitive factors that land on a site~$w$
form a primitive decomposition of the single-site algebra at~$w$,
and $\alpha_S^{-1}$ maps each of them to a single site.
Applying~\ref{lem:ShiftBecomesSitePermutation}
to the primitive shift~$\alpha_S^{-1}$,
we obtain a circuit~$\mathfrak{C}_S$ such that
$\mathfrak{C}_S\circ \alpha_S^{-1}$ permutes
the on-site fermion parity operators.
Then the modified circuit
$\mathfrak{C}_F \coloneq \mathfrak{C}_S\circ \mathfrak{C}
= (\mathfrak{C}_S\circ \alpha_S^{-1})\circ \alpha$
sends each $\calF_1^P$ to $\ii \gamma_v\gamma_v'$
for some $v$ near $P$:
$\alpha$ sends $\calF_1^P$ to $\ii\gamma^P(\gamma')^P$,
which is permuted to some nearby $\ii\gamma_v \gamma_v'$.

To finish the proof~\ref{thm:A_is_nontrivial},
we derive a contradiction
by pulling the fermionic circuit $\mathfrak{C}_F$
back to the bosonic side.

\begin{lemma}
    \label{lem:BosonicCircuitPullback}
    There is a circuit $\mathfrak{C}_B$
    acting on the bosonic algebra $\Mat(\ZZ^2, 2^4p')$
    such that
    $\mathfrak{C}_B F_0^P\mathfrak{C}_B^\dagger = F_0^P$
    for all plaquettes $P$ and 
    $\tilde{\varphi}(\mathfrak{C}_B O \mathfrak{C}_B^\dagger)
    = \mathfrak{C}_F \tilde{\varphi}(O)\mathfrak{C}_F^\dagger$
    for any operator $O$ commuting with every~$F_0^P$.
\end{lemma}

\begin{proof}
    By \ref{lem:fermion_mapping}
    and \ref{lem:preimage_of_unitary_is_unitary},
    each unitary gate $U$ in $\mathfrak{C}_F$
    has a unitary preimage $V\in \Comm(\langle F_0^P\rangle)$
    with bounded diameter such that
    $\tilde{\varphi}(V)=U$.
    These preimages may not commute;
    we only know that the commutators are in
    $\ker \tilde{\varphi}$.
    Therefore, we first split each layer
    of~$\mathfrak{C}_F$ into a bounded number of sublayers
    whose gates are far enough apart that
    the preimages within a sublayer have disjoint supports.
    Then pulling back each individual gate from $\mathfrak{C}_F$
    yields a circuit $\mathfrak{C}_B$
    such that
    $\tilde{\varphi}(\mathfrak{C}_B O \mathfrak{C}_B^\dagger)
    = \mathfrak{C}_F \tilde{\varphi}(O)\mathfrak{C}_F^\dagger$
    for all $O\in \Comm(\langle F_0^P\rangle)$.
    Since every gate commutes with $\langle F_0^P\rangle$,
    the circuit acts trivially on $F_0^P$.
\end{proof}

Since $\mathfrak{C}_F$ sends
$\calF_1^P = \tilde{\varphi}(F_1^P)$ to
$\ii \gamma_v\gamma_v'$ on some site $v$,
the bosonic circuit $\mathfrak{C}_B$ in 
\ref{lem:BosonicCircuitPullback}
sends $F_1^P$ to some operator in the pre-image
$\tilde{\varphi}^{-1}(\ii \gamma_v\gamma_v')$.
Looking at \autoref{fig:Majorana_representation},
we see that 
\begin{equation}
    \mathfrak{C}_BF_1^P\mathfrak{C}_B^{-1} =
    B_{P_v} + O_P,
\end{equation}
where $B_{P_v}$ is the product of $Z_1$ around
the plaquette $P_v$ with northwest corner $v$
and $O_P\in \ker \tilde{\varphi}$.
Hence $\mathfrak{C}_B$ sends the Hamiltonian $H_{3F}$ to
\begin{equation}
    H_{3F}' = \mathfrak{C}_B H_{3F}\mathfrak{C}_B^{-1}
    = -\sum_P (F_0^P + B_{P_v} + O_P)
    -\sum_s \mathfrak{C}_B \psi^{-1}(Z_s + Z_s^\dagger)\mathfrak{C}_B^\dagger.
\end{equation}
By \ref{lem:H_3F_LTQO} and \ref{lem:H0_homogeneous},
$H_{3F}$ satisfies the LTQO condition in $\Mat(\ZZ^2, 2^4p')$
and is homogeneous,
so the same holds for $\mathfrak{C}_B H_{3F}\mathfrak{C}_B^{-1}$.
The final contradiction will be that $H_{3F}'$
contains a boson, while we have already shown that
$H_{3F}$ only has fermions.

\begin{lemma}
    \label{lem:Z_plaquette_stabilizes_state}
    Let $\omega$ be the ground state of the
    LTQO Hamiltonian $H_{3F}'$.
    Then the $Z_1$-plaquette term $B_P$ stabilizes the state,
    i.e.~$\omega(B_P) = +1$ for all $P$.
\end{lemma}

\begin{proof}
    By the definition of a ground state, we have
    $\omega(F_0^P)=+1$ and $\omega(\mathfrak{C}_B F_1^P \mathfrak{C}_B^\dagger) = +1$ for all $P$.
    The first equation implies that
    $\omega(F_0^P - \one) = 0$
    and hence $\omega((F_0^P-\one)x) = 0$ for any operator $x$.
    The second gives $\omega(B_{P_v} + O_P) = +1$.
    Since $O_P$ is in $\ker \tilde{\varphi}$,
    which by \ref{lem:kernel_varphi} is
    the ideal generated by $F_0^P - \one$,
    we see that $\omega(O_P) = 0$.
    Thus $\omega(B_{P_v}) = +1$,
    and since $P\mapsto v$ is a bijection
    (each $\calD_i$ goes to a distinct site in~\ref{thm:phi_H3F_disentangled},
    followed by a site permutation),
    $\omega(B_P) = +1$ for every plaquette~$P$.
\end{proof}

\begin{lemma}
    \label{lem:Z1_string_operator}
    Let $\hopT$ be a string of $Z_1$ terminating
    at the origin. Then $\hopT$ is a valid string
    operator for $H_{3F}'$.
\end{lemma}

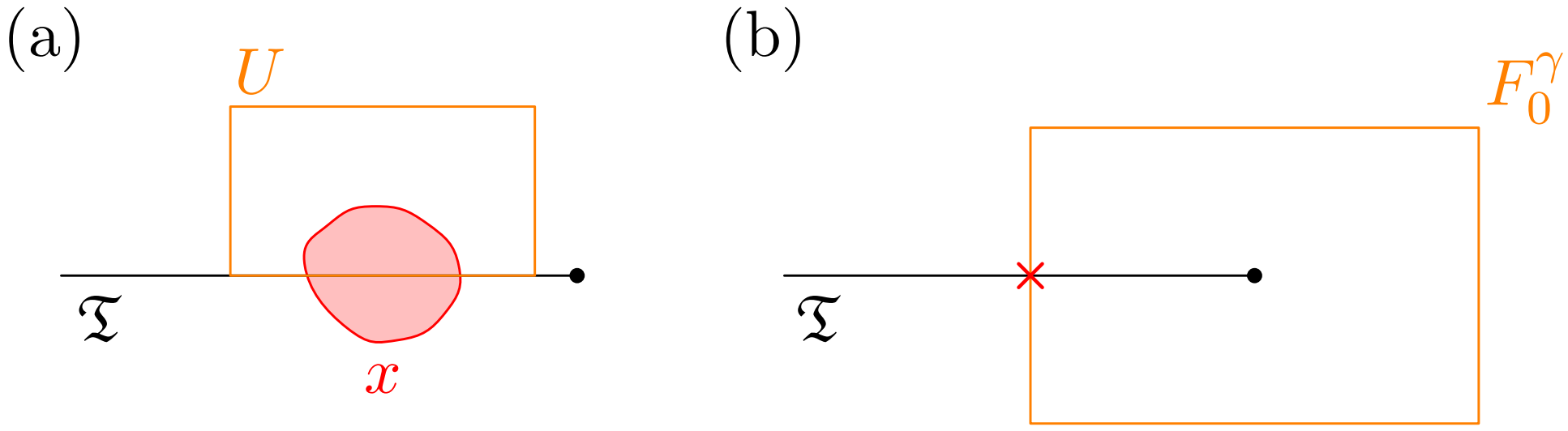
\begin{figure}
    \centering
    \begingroup
        \resizebox{0.8\linewidth}{!}{\begin{tikzpicture}[thick,line join=round,line cap=round,
                    every node/.append style={scale=2}]

\begin{scope}
  \filldraw[red,fill=red!25] plot[smooth cycle,tension=0.85]
    coordinates {(-0.32, 0.12) (-0.02, 0.62) ( 0.52, 0.82) (1.12, 0.62)
                 ( 1.50, 0.12) ( 1.34,-0.44) ( 0.80,-0.76) (0.18,-0.62)};
  \node[red] at (0.60,-1.22) {$x$};

  \draw (-3.20,0) -- (2.90,0);
  \fill (2.90,0) circle (0.09);
  \node at (-2.75,-0.50) {$\mathfrak{T}$};

  \draw[orange] (-1.20,0) rectangle (2.40,2.00);
  \node[orange] at (-0.85,2.42) {$U$};

  \node[anchor=base] at (-3.40,2.60) {(a)};
\end{scope}

\begin{scope}[xshift=8.5cm]
  \draw[orange] (-0.24,-1.75) rectangle (5.06,1.75);  
  \node[orange] at (5.62,2.22) {$F_0^{\gamma}$};

  \draw (-3.15,0) -- (2.41,0);
  \fill (2.41,0) circle (0.09);
  \node at (-2.75,-0.50) {$\mathfrak{T}$};

  \draw[red,very thick] (-0.38,-0.14) -- (-0.10, 0.14)
                        (-0.38, 0.14) -- (-0.10,-0.14);

  \node[anchor=base] at (-3.40,2.60) {(b)};
\end{scope}

\end{tikzpicture}}
    \endgroup
    \caption{Proof of \ref{lem:Z1_string_operator}.}
    \label{fig:Z1_string}
\end{figure}

\begin{proof}
    We need to verify conditions (ii) and (iii)
    in \ref{def:string_operator}.
    For (ii), let $x$ be an operator supported on a
    ball not intersecting the origin.
    Let $U$ be a closed $Z_1$ loop that coincides with
    $\hopT$ on the support of $x$,
    shown in orange in \autoref{fig:Z1_string}(a).
    Now $U$ is the product of plaquettes $B_P$
    and from \ref{lem:Z_plaquette_stabilizes_state}
    we know that $\omega(B_P) = +1$;
    then \ref{lem:unitary_operator_factorize} implies
    that $\omega(UxU^\dagger) = \omega(x)$ for all $x$.
    Hence $\omega(\hopT x \hopT^\dagger)
    =\omega(UxU^\dagger)=\omega(x)$.

    For (iii), let $\gamma$ be any large loop
    around the origin, as shown in orange
    in \autoref{fig:Z1_string}(b).
    Then $F_0^\gamma$ anti-commutes with the $Z_1$ string
    where they intersect (red),
    so $\omega(\hopT F_0^\gamma \hopT^\dagger) = -1$.
    Thus, the effect of $\hopT$ cannot be replicated
    by any finitely-supported unitary.
\end{proof}

\begin{lemma}
    $H_{3F}'$ contains a boson.
\end{lemma}

\begin{proof}
    We can make a string operator triple out of
    three $Z_1$-strings, which form a valid T-junction
    process by the same argument as 
    \ref{lem:Z1_string_operator}.
    These operators all commute,
    so the output of the T-junction process
    is trivially $+1$.
\end{proof}

Since by \ref{thm:topological_spin_definition}
the multiset of topological spins
is invariant under finite-depth circuits,
this contradicts \ref{lem:H3F_has_3_fermions}.
Together with~\ref{lem:A_is_ISA}, this completes the proof of \ref{thm:A_is_nontrivial}.

\vspace{2ex}
{\it Acknowledgments.}
JK is supported by a Stanford Q-FARM Shoucheng Zhang
graduate fellowship and an NSF graduate research fellowship.
DML is supported by a Stanford Q-FARM Bloch postdoctoral fellowship,
a Packard Fellowship in Science and Engineering (PI: Vedika Khemani),
and the US Department of Energy, Office of Science (Award No.\ DE-SC0019380).

We used Claude Opus 5.5 for drawing figures,
for the literature search
(especially for results related to~\ref{lem:Uhlmann} and the proof of it), for overall proofreading,
and for the accompanying Mathematica script.

\nocite{apsrev42Control}
\bibliographystyle{apsrev4-2}
\bibliography{refs.bib}
\end{document}